\documentclass[11pt]{article}

\usepackage[letterpaper,margin=1in,marginparwidth=0.8in,marginparsep=0.1in]{geometry}
\usepackage{lmodern}
\usepackage{microtype}
\usepackage{needspace}
\usepackage{amsmath,amssymb,amsthm,mathtools,aliascnt}
\usepackage[dvipsnames]{xcolor}
\usepackage{enumitem}
\usepackage{booktabs,array,longtable}
\usepackage{float}
\floatstyle{boxed}
\newfloat{Problem}{H}{prb}
\newfloat{Protocol}{H}{prt}
\usepackage{tikz}
\usetikzlibrary{arrows,positioning,decorations.pathreplacing}
\usepackage{tcolorbox}
\tcbuselibrary{skins,breakable}
\newtcolorbox{obstaclebox}{enhanced, breakable, frame hidden, boxrule=0pt, sharp corners,
  colback=black!5, borderline west={2pt}{0pt}{black!45},
  left=7pt, right=7pt, top=4pt, bottom=4pt, boxsep=0pt,
  before={\par\nopagebreak\addvspace{\glueexpr 4pt-\parskip\relax}\nointerlineskip\lineskip=0pt\noindent},
  after skip=8pt}
\newcommand{\obstaclelabel}[1]{\textbf{#1}}
\newcommand{\resolutionlabel}[1]{\textbf{#1}}
\usepackage[title,titletoc,page]{appendix}
\usepackage[colorlinks=true,linkcolor=blue!60!black,citecolor=green!40!black,urlcolor=blue!60!black]{hyperref}
\usepackage[capitalise,nameinlink]{cleveref}
\crefname{Protocol}{Protocol}{Protocols}
\crefname{Problem}{Problem}{Problems}
\crefname{question}{Question}{Questions}

\theoremstyle{plain}
\newtheorem{theorem}{Theorem}[section]
\newaliascnt{lemma}{theorem}
\newtheorem{lemma}[lemma]{Lemma}
\aliascntresetthe{lemma}
\crefname{lemma}{Lemma}{Lemmas}
\newaliascnt{claim}{theorem}
\newtheorem{claim}[claim]{Claim}
\aliascntresetthe{claim}
\crefname{claim}{Claim}{Claims}
\newaliascnt{corollary}{theorem}
\newtheorem{corollary}[corollary]{Corollary}
\aliascntresetthe{corollary}
\crefname{corollary}{Corollary}{Corollaries}
\newaliascnt{proposition}{theorem}

\aliascntresetthe{proposition}
\crefname{proposition}{Proposition}{Propositions}
\newaliascnt{fact}{theorem}
\newtheorem{fact}[fact]{Fact}
\aliascntresetthe{fact}
\crefname{fact}{Fact}{Facts}
\newaliascnt{question}{theorem}
\newtheorem{question}[question]{Question}
\aliascntresetthe{question}
\crefname{question}{Question}{Questions}

\theoremstyle{definition}
\newaliascnt{definition}{theorem}
\newtheorem{definition}[definition]{Definition}
\aliascntresetthe{definition}
\crefname{definition}{Definition}{Definitions}
\theoremstyle{remark}
\newaliascnt{remark}{theorem}

\aliascntresetthe{remark}
\crefname{remark}{Remark}{Remarks}
\crefname{fact}{Fact}{Facts}
\crefname{claim}{Claim}{Claims}

\newcommand{\E}{\mathop{\mathbb{E}}}
\newcommand{\abs}[1]{\left|#1\right|}
\newcommand{\cS}{\mathcal{S}}
\newcommand{\cI}{\mathcal{I}}
\providecommand{\cU}{\mathcal{U}}
\newcommand{\DISJ}{\mathrm{DISJ}}
\providecommand{\norm}[1]{\left\lVert #1\right\rVert}
\newcommand{\vS}{\vec{S}}
\newcommand{\Csam}{\widetilde{C}_i}

\usepackage{xspace}
\newcommand{\Patrascu}{P\u{a}tra\c{s}cu\xspace}
\newcommand{\cZ}{\mathcal{Z}}
\newcommand{\Atrue}{A^{\mathrm{true}}}

\title{A Tight Superlogarithmic Cell-Probe Bound \\ for a Dynamic Boolean Problem}
\author{Young Kun Ko\thanks{Department of Computer Science and Engineering, Pennsylvania State University, University Park, PA, USA. \texttt{ykko@psu.edu}}}
\date{December 23, 2026}

\begin{document}
\maketitle
\begin{abstract}
We prove the first tight superlogarithmic cell-probe bound for an explicit dynamic Boolean problem with $O(1)$-word operations. In multiphase blocked lopsided set disjointness (LSD), $N$ sets of $b$ elements each are preprocessed, elements are inserted into a set $X$, and a final query asks whether one of the sets is disjoint from $X$. For $b=\Theta((\log N/\log\log N)^2)$, we show that the optimal time per operation is $\Theta(b)$, amortized for insertions and expected for the query. The lower bound holds with constant two-sided error and word size $\Theta(\log N)$, and simply scanning the queried set matches it. For worst-case insertion time $1\le t_u=N^{o(1)}$, we also prove that the query takes time $\Omega((\log N/\log(t_u\log N))^2)$.

This is the first increase of the largest tight bound for such problems since the seminal logarithmic bound of \Patrascu and Demaine [SICOMP'06]. The proof builds on \Patrascu's multiphase problem and his LSD lower bound, via a 2.5-round verification protocol.

As applications, we obtain matching bounds for active-neighbor queries and independent-set testing at bounded arboricity, directed $3$-cycle detection at bounded out-degree, rooted $4$-cycle detection in bipartite graphs with bounded degree on one side, and wildcard matching with sparse text windows; the matching algorithms are deterministic and worst case.

All these lower bounds are formally verified in Lean~4, and the formalization is available in the author's github.\footnote{\url{https://github.com/youngkunko/lsd-lean4}}
\end{abstract}

\newpage

\section{Introduction}\label{sec:intro}

A dynamic data structure maintains information under updates and answers queries about the current state. We work in the cell-probe model~\cite{yao_should_1981}: memory consists of cells of $w$ bits, and the cost of an operation is the number of cells that it reads or writes; all computation is free. Throughout, $w=\Theta(\log n)$, and the input of every operation has $O(1)$ words. We write $t_u$ and $t_q$ for the update time and the query time, and the goal is to determine the optimal $\max\{t_u,t_q\}$. A problem is \emph{Boolean} if every query returns only one bit, which makes lower bounds harder to prove.

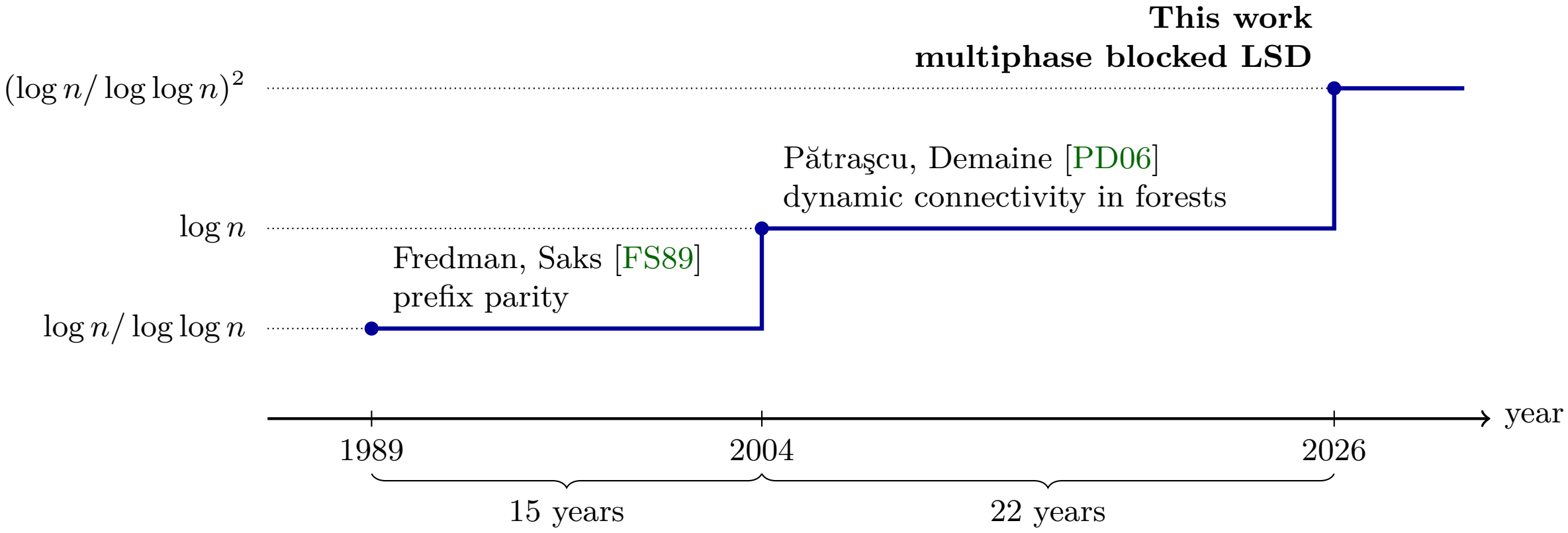
\begin{figure}[!ht]
\centering
\begin{tikzpicture}[x=0.26cm,y=1cm,font=\footnotesize]
  \draw[->,thick] (0,0) -- (47,0) node[right] {year};
  \foreach \yr/\x in {1989/4,2004/19,2026/41} {\draw (\x,0.08) -- (\x,-0.08) node[below] {\yr};}
  \draw[densely dotted] (0,0.9) -- (4,0.9);
  \draw[very thick,blue!60!black] (4,0.9) -- (19,0.9) -- (19,1.9) -- (41,1.9) -- (41,3.3) -- (46,3.3);
  \node[anchor=east] at (-0.3,0.9) {$\log n/\log\log n$};
  \node[anchor=east] at (-0.3,1.9) {$\log n$};
  \node[anchor=east] at (-0.3,3.3) {$(\log n/\log\log n)^2$};
  \draw[densely dotted] (0,1.9) -- (19,1.9);
  \draw[densely dotted] (0,3.3) -- (41,3.3);
  \fill[blue!60!black] (4,0.9) circle (2pt) (19,1.9) circle (2pt) (41,3.3) circle (2pt);
  \node[anchor=south west,align=left] at (4.3,0.92) {Fredman, Saks~\cite{fredman_cell_1989}\\prefix parity};
  \node[anchor=south west,align=left] at (19.3,1.92) {\Patrascu, Demaine~\cite{patrascu_logarithmic_2006}\\dynamic connectivity in forests};
  \node[anchor=south east,align=right,font=\footnotesize\bfseries] at (40.7,3.32) {This work\\multiphase blocked LSD};
  \draw[decorate,decoration={brace,amplitude=4pt,mirror}] (4,-0.55) -- (19,-0.55) node[midway,below=4pt] {15 years};
  \draw[decorate,decoration={brace,amplitude=4pt,mirror}] (19,-0.55) -- (41,-0.55) node[midway,below=4pt] {22 years};
\end{tikzpicture}
\caption{The largest tight cell-probe bound on $\max\{t_u,t_q\}$ for an explicit dynamic Boolean problem with $O(1)$-word updates and queries, with word size $w=\Theta(\log n)$. Each bound is matched by an upper bound: \cite{dehne_optimal_1989} for prefix parity, \cite{alstrup_maintaining_2005} for dynamic connectivity in forests, and the scan of the queried set for this work. The heights are not to scale.}\label{fig:timeline}
\end{figure}

Tight bounds, in which a lower bound matches an upper bound, were central to the work of the late Mihai \Patrascu. In 1989, Fredman and Saks~\cite{fredman_cell_1989} proved a tight $\Theta(\log n/\log\log n)$ bound for prefix parity, and in 2004, \Patrascu and Demaine~\cite{patrascu_logarithmic_2006} proved a tight $\Theta(\log n)$ bound for dynamic connectivity in forests. Before this work, $\Theta(\log n)$ was the largest tight bound for an explicit dynamic Boolean problem in this setting (\cref{fig:timeline}). Later lower bounds for Boolean problems reached the quadratic-logarithmic scale $(\log n/\log\log n)^2$~\cite{ko_omega_2026,ko_unconditional_2026,ko_amortized_2026}, but the best known upper bounds for those problems are polynomial.

\paragraph{Return of the matching bound.}
We prove the first tight superlogarithmic bound in this setting. Our problem is a sparse version of \Patrascu's multiphase problem~\cite{patrascu_mihai_towards_2010}, \emph{multiphase blocked lopsided set disjointness} (LSD): sets $S_1,\dots,S_m$ are preprocessed, elements are inserted into a set $X$, and a final query supplies an index $q$ and asks whether $S_q\cap X=\emptyset$ (\cref{sec:results}). The universe is partitioned into $b$ blocks, and every set $S_q$ has exactly one element in each block. For $b=\Theta((\log n/\log\log n)^2)$, the optimal $\max\{t_u,t_q\}$ over valid data structures for this sparse class satisfies
\[
 \max\{t_u,t_q\}=\Theta\!\left(\left(\frac{\log n}{\log\log n}\right)^2\right).
\]
The upper bound is the trivial algorithm: an insertion sets one bit, and the query scans the $b$ elements of $S_q$, in $O(b)$ time. So the bound is tight under this promise on $b$, and it depends on $b$: for $b=1$, for instance, both operations take constant time. The lower bound allows constant two-sided error and amortized insertions. The worst-case and amortized lower bounds, the trade-off, and the lower bounds for the five applications are also formally verified in Lean~4, with no unproved steps and only the standard axioms.

The difficulty is this sparsity. The earlier proofs~\cite{ko_omega_2026,ko_unconditional_2026} split the insertions into epochs and use query sets with polynomially many elements in every epoch, and they lose factors that such large sets can afford. Here a query set has only $\Theta(\log n/\log\log n)$ elements in an epoch. At this sparsity, the earlier proof meets three obstacles (\cref{sec:techniques}). Two of its losses become too large: one from conditioning on the acceptance of a verification protocol, and one from counting information separately for each epoch. Its last step for disjointness, a corruption bound, no longer holds. We remove the first loss with an equalizing coin, developed for this work and also used in~\cite[Lemma~3.4]{ko_amortized_2026}, and the second by counting the information about the query once for all epochs. We replace the corruption bound by a covering argument. Both the problem and the starting point of the covering argument come from \Patrascu's work: the multiphase problem~\cite{patrascu_mihai_towards_2010} and his lower bound for LSD~\cite{patrascu_unifying_2011} (\cref{sec:motivation}).

\subsection{Our results}\label{sec:results}

\paragraph{Main result: multiphase blocked LSD.}
We study the blocked lopsided version of \Patrascu's multiphase problem~\cite{patrascu_mihai_towards_2010}, stated in \cref{prob:lsd_multiphase}. We call the preprocessed sets \emph{indexed sets} or \emph{query sets}; preprocessing is unrestricted.
\begin{Problem}
\begin{enumerate}[leftmargin=0pt, itemindent=*]
  \item Sets $S_1,\ldots,S_m$ are preprocessed, where the universe is partitioned into $b$ blocks and each set contains exactly one element from each block.
  \item Elements are subsequently inserted into a set $X$.
  \item A final query specifies an index $q\in[m]$ and asks whether $S_q\cap X=\emptyset$.
\end{enumerate}
\caption{Multiphase blocked LSD}\label{prob:lsd_multiphase}
\end{Problem}

\noindent The problem is lopsided: every set $S_q$ has only $b$ elements, while in our hard distribution the update set $X$ is much larger. This is a feature of the hard distribution, not a restriction of the problem. Throughout, $\delta_0>0$ is a sufficiently small absolute constant. A randomized data structure has \emph{error at most $\delta_0$} if, for every fixed family of query sets, insertion sequence and final query, its answer is wrong with probability at most $\delta_0$ over its coins. Our main theorem is the following.

\Needspace{13\baselineskip}
\begin{theorem}[Worst-case insertions]\label{thm:main-result}
For every sufficiently large $n$, there is a block count
\[ b=\Theta\!\left(\left(\frac{\log n}{\log\log n}\right)^2\right), \]
and a hard distribution for multiphase blocked LSD with $n$ insertions and $m=n$ indexed sets, chosen independently of the data structure, such that every randomized cell-probe data structure with error at most $\delta_0$, word size $w=\Theta(\log n)$, worst-case insertion time $t_u$, and expected query time $t_q$ satisfies
\[ \max\{t_u,t_q\}=\Omega\!\left(\left(\frac{\log n}{\log\log n}\right)^2\right). \]
\end{theorem}

The scan described above matches this bound, with $(t_u,t_q)=(O(1),O(b))$.\footnote{The lower bound also holds for $n\le m\le n^{O(1)}$, by adding indexed sets that are never queried; a query index then still fits in $O(1)$ words.} The hard distribution and its parameters are fixed before the data structure is chosen (\cref{sec:main}), and the bound holds even for the query time averaged over that distribution and the coins.

The proof also gives a trade-off between insertion time and query time; \cref{thm:main} is the formal statement.

\begin{theorem}[Trade-off, informal]\label{thm:main-informal}
Every randomized cell-probe data structure for multiphase blocked LSD with error at most $\delta_0$, $m=n$ indexed sets, word size $w=\Theta(\log n)$, worst-case insertion time $1\le t_u=n^{o(1)}$, and expected query time $t_q$ has
\[ t_q=\Omega\!\left(\left(\frac{\log n}{\log(t_uw)}\right)^2\right), \]
already when every indexed set has $\Theta((\log n/\log(t_uw))^2)$ elements.
\end{theorem}

\noindent Scanning the selected set matches this query bound. Here the hard distribution depends on $t_uw$: the sizes of its epochs (\cref{sec:outer}) grow by a factor $(t_uw)^2$. In \cref{thm:main-result}, by contrast, the hard distribution is fixed independently of the data structure.

\Needspace{18\baselineskip}
\paragraph{Amortized insertions.}
The lower bound also holds when only the total insertion time is bounded. A data structure has \emph{amortized insertion time} $t_u$ if, for every fixed family of query sets and every fixed sequence of $u$ insertions, the insertions probe at most $ut_u$ cells in expectation over its coins, with no additional allowance depending on the input size. The final query may arrive after any insertion prefix, which is not announced in advance.

\begin{theorem}[Amortized insertions]\label{thm:amortized-informal}
For every sufficiently large $N$, there is a block count
\[ b=\Theta\!\left(\left(\frac{\log N}{\log\log N}\right)^2\right) \]
and a hard distribution for multiphase blocked LSD with $N$ indexed sets over the universe $[N]$, chosen independently of the data structure, such that every randomized cell-probe data structure with error at most $\delta_0$, word size $w=\Theta(\log N)$, amortized insertion time $t_u$, and expected final-query time $t_q$ satisfies
\[ \max\{t_u,t_q\}=\Omega\!\left(\left(\frac{\log N}{\log\log N}\right)^2\right). \]
\end{theorem}

\noindent The scanning algorithm again matches this bound. In the hard distribution, the number of insertions is polynomially smaller than $N$, and the final query arrives after a random number of them. For clarity of the argument, we defer the proof of \cref{thm:amortized-informal} to \cref{app:amortized}, which also gives the exact parameters and extends the query lower bound to amortized insertion time $(\log N)^a$ for every fixed $a$, with the constant in $b$ depending on $a$.

\paragraph{Tight applications.}
The same sparsity gives matching bounds for the five problems in \cref{tab:intro-tight}. In each of them, a parameter $k=\Theta((\log N/\log\log N)^2)$ plays the role of the block count $b$: the arboricity, a degree bound, or the number of nonwildcards in a text window. The matching algorithms only scan $O(k)$ elements and update counters, and our lower bounds show that they are optimal at this scale, even with amortized updates and randomization.

In the table, $N$ is the size of the instance and $w=\Theta(\log N)$. The lower bounds hold for infinitely many $N$, for randomized data structures with error at most $\delta_0$ on every input, amortized update time $t_u$, as defined above, and expected query time $t_q$. A lower bound on $t_q$ assumes that $t_u\le(\log N)^a$ for a fixed $a$, and the constant in $k$ may depend on $a$. A lower bound on $t_u+t_q$ is a lower bound on the maximum operation time. The upper bounds are deterministic and worst case, on a word RAM.

\begin{table}[!ht]
\centering
\small
\renewcommand{\arraystretch}{1.06}
\setlength{\tabcolsep}{4pt}
\begin{tabular}{@{}>{\raggedright\arraybackslash}p{0.50\textwidth}>{\raggedright\arraybackslash}p{0.20\textwidth}>{\raggedright\arraybackslash}p{\dimexpr0.30\textwidth-4\tabcolsep\relax}@{}}
\toprule
\textbf{Problem, task, and restriction} & \textbf{Upper bound} & \textbf{Our lower bound} \\
\midrule
\textbf{Active neighbors / Boolean matrix-vector product}. Activate vertices of a fixed graph of arboricity $\Theta(k)$; does a queried vertex have an active neighbor?
& $\boldsymbol{(k,k)}$
& $\boldsymbol{t_q=\Omega(k)}$\newline App.~\ref{sec:app-active} \\
\addlinespace[4pt]
\textbf{Independent-set testing}. Insert or delete vertices in a maintained subset of a fixed graph of arboricity at most $k$; is the subset independent?
& $\boldsymbol{(k,1)}$
& $\boldsymbol{t_u+t_q=\Omega(k)}$\newline App.~\ref{sec:app-independence} \\
\addlinespace[4pt]
\textbf{Directed $3$-cycle detection / counting}. Insert or delete arcs; does the graph contain a directed $3$-cycle? Maximum out-degree at most $k$; in-degree unrestricted.
& $\boldsymbol{(k,1)}$
& $\boldsymbol{t_u+t_q=\Omega(k)}$\newline App.~\ref{sec:app-directed-cycles} \\
\addlinespace[4pt]
\textbf{Rooted $4$-cycle detection / counting}. Insert or delete edges of a bipartite graph; is there a $4$-cycle through a fixed root? Degree at most $k$ on the side opposite the root; degrees on the root's side unrestricted.
& $\boldsymbol{(k,1)}$
& $\boldsymbol{t_u+t_q=\Omega(k)}$\newline App.~\ref{sec:app-rooted-four-cycles} \\
\addlinespace[4pt]
\textbf{Wildcard matching}. Substitute characters; does the pattern match at a queried text alignment? Each pattern-length text window has at most $k$ nonwildcards.
& $\boldsymbol{(1,k)}$\newline Both strings mutable
& $\boldsymbol{t_q=\Omega(k)}$\newline App.~\ref{sec:app-wildcards} \\
\bottomrule
\end{tabular}
\caption{Five tight applications at sparsity $k=\Theta((\log N/\log\log N)^2)$. Upper bounds are pairs $(t_u,t_q)$ with $O(\cdot)$ suppressed and hold for the full stated classes. The error and cost conventions, and the update-time hypothesis for query lower bounds, are given above.}\label{tab:intro-tight}
\end{table}

The reductions encode the query sets as a fixed sparse graph or text, and an insertion as one update. For active neighbors and wildcard matching, the final query is one query, so the amortized bounds carry over directly. For the other three problems, the final query first performs one update that selects the queried set, and \cref{lem:amortized-selector} bounds the expected cost of this update under amortization.\footnote{With amortized update time, this single update may be expensive. The proof of \cref{lem:amortized-selector} uses the random endpoint of the hard distribution, and deletions that undo the selecting updates.} With worst-case update time, these three lower bounds hold for insertions only. \cref{app:applications} gives the reductions and the matching upper bounds, and compares them with previously studied algorithms for larger classes of graphs and strings with matching parameters.

\subsection{Motivation: \Patrascu's last problems}\label{sec:motivation}

Thorup's obituary of Mihai \Patrascu~\cite{thorup_mihai_2013} records five challenges that \Patrascu discussed in the last weeks of his life. Each is a concrete problem that stands for a type of lower bound that had not been proved. Two of them, Problems~2 and~4, lead to this work.

\paragraph{Problem 2: the multiphase problem.}
\Patrascu proposed the Multiphase Conjecture as a route to polynomial lower bounds for dynamic problems~\cite{patrascu_mihai_towards_2010}: by his reductions, a lower bound for the multiphase problem with set disjointness implies lower bounds for many natural dynamic problems. The same work showed that the 3SUM conjecture implies a polynomial lower bound for the multiphase problem, which gave polynomial conditional lower bounds; later reductions start from APSP and SETH~\cite{abboud_popular_2014} and from OMv~\cite{henzinger_unifying_2015}.

Several of these hypotheses have since been refuted. In October 2026, Alman and Vassilevska Williams~\cite{alman_truly_2026} refuted the 3SUM and APSP hypotheses and, through known reductions, the three rectangular hinted Online Matrix--Vector conjectures of van den Brand, Nanongkai and Saranurak~\cite{van_den_brand_dynamic_2019}. Two recent manuscripts give $2^{o(n)}$-time algorithms for 3-SAT, refuting ETH and hence SETH.\footnote{OpenAI, \emph{The Exponential Time Hypothesis is False}, OpenAI Math Release preprint, October 25, 2026, \href{https://github.com/openai/math/blob/main/preprints/The-Exponential-Time-Hypothesis-is-False-October-25-2026/paper.pdf}{\texttt{github.com/openai/math}}; and Claude (Anthropic), \emph{A $2^{o(n)}$ Time Algorithm for 3-SAT}, Hexagon preprint \href{https://hexagonmath.org/2610.00577v1}{\texttt{hexagon:2610.00577v1}}, 2026.} Conditional lower bounds whose reductions rely on these refuted hypotheses no longer have a basis; those that rely only on the original OMv conjecture remain conditional. The Multiphase Conjecture is a statement about the multiphase problem itself and is not affected, and unconditional bounds such as ours depend on no hypothesis.

One feature of \Patrascu's communication game for the multiphase problem~\cite[Section~1.4]{patrascu_mihai_towards_2010} has an analogue in our proof. In that game, the adviser, who sends one private message at the start, is blind to the query index; Bob, who receives this message, sees the index and can then communicate with Carmen. In our simulation, the choice of the simulated queries is public, and Bob's message serves the entire batch of simulated queries because its construction does not use the current index (\cref{def:game}). Our covering argument uses exactly this property of the simulation.

\paragraph{Problem 4: dynamic range parity.}
The fourth challenge asks for a quadratic-logarithmic lower bound for dynamic two-dimensional range counting, even when a query returns only the parity of the count.
\begin{question}[A formulation of Problem~4 in~\cite{thorup_mihai_2013}]\label{question:problem4}
Maintain a set of at most $n$ points in $[n]^2$ under insertions and deletions. A query specifies an axis-parallel rectangle and asks whether it contains an odd number of points. Prove a lower bound on $\max\{t_u,t_q\}$ that matches the upper bound of $O((\log n/\log\log n)^2)$ amortized update time and worst-case query time~\cite{brodal_towards_2011}.
\end{question}
This question asks for two features at once: a Boolean answer and a matching upper bound. Larsen's lower bound for weighted range counting~\cite{larsen_cell_2012}, which was known before \Patrascu's passing, is at the quadratic-logarithmic scale, but its proof uses that the weights and the answers have $\Theta(\log n)$ bits. Range parity asks for the same scale with a one-bit answer.

Our theorem has both features, for multiphase blocked LSD, but \cref{question:problem4} itself remains open.\footnote{The bottleneck is entropy: our proof needs the queried set to have much more entropy than the $O(t_qw)$ bits of a query transcript. In the multiphase problem, the queried set is one of the preprocessed sets, which are independent and random, and the query only supplies its index. A range-parity query is a rectangle, which is described by $O(\log n)$ bits, so the proof has no such source of entropy.}

\paragraph{LSD and the proof.}
The last step of our proof also starts from \Patrascu's work. In~\cite{patrascu_unifying_2011}, building on~\cite{miltersen_data_1998}, he derived many static cell-probe lower bounds from one communication problem, LSD, and proved a randomized lower bound for it. That proof treats each transcript of a two-party protocol separately. Our covering argument modifies it to treat together all the transcripts that contain the same message of Bob. In short, the multiphase problem gives the problem, our simulation gives the property that one message of Bob serves all the simulated queries, and the LSD argument gives the starting point of the covering argument. \cref{sec:idea} explains the modification with pictures.

\subsection{Previous work}\label{sec:previous}

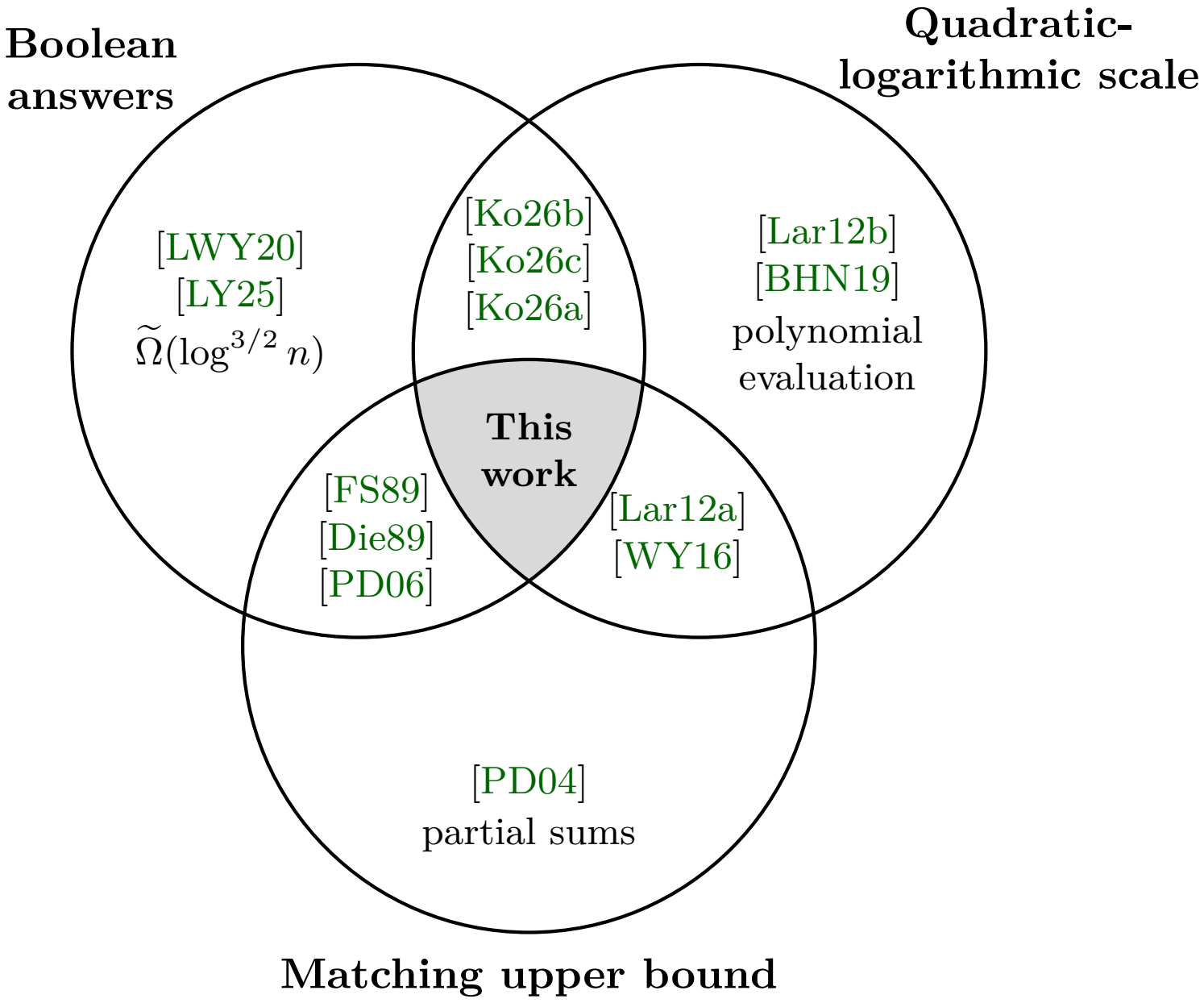
\begin{figure}[!ht]
\centering
\begin{tikzpicture}[x=1cm,y=1cm,
  set/.style={draw, thick},
  lab/.style={font=\footnotesize, align=center},
  head/.style={font=\small\bfseries, align=center}]
  \def\r{2.35}
  \coordinate (A) at (0,0);
  \coordinate (B) at (2.8,0);
  \coordinate (C) at (1.4,-2.42);
  \begin{scope}
    \clip (A) circle (\r);
    \clip (B) circle (\r);
    \fill[black!15] (C) circle (\r);
  \end{scope}
  \draw[set] (A) circle (\r);
  \draw[set] (B) circle (\r);
  \draw[set] (C) circle (\r);
  \node[head, anchor=south east] at (-1.35,1.85) {Boolean\\answers};
  \node[head, anchor=south west] at (3.8,1.95) {Quadratic-\\logarithmic scale};
  \node[head, anchor=north] at (1.4,-4.85) {Matching upper bound};
  \node[lab] at (-1.05,0.4) {\cite{larsen_crossing_2020}\\\cite{larsen_super-logarithmic_2025}\\[1pt]$\widetilde\Omega(\log^{3/2}n)$};
  \node[lab] at (2.62,-1.51) {\cite{larsen_cell_2012}\\\cite{weinstein_amortized_2016}};
  \node[lab] at (3.85,0.4) {\cite{larsen_higher_2012}\\\cite{bhattacharya_new_2019}\\[1pt]polynomial\\evaluation};
  \node[lab] at (1.4,-3.75) {\cite{patrascu_tight_2004}\\[1pt]partial sums};
  \node[lab] at (1.4,0.72) {\cite{ko_omega_2026}\\\cite{ko_unconditional_2026}\\\cite{ko_amortized_2026}};
  \node[lab] at (0.15,-1.55) {\cite{fredman_cell_1989}\\\cite{dehne_optimal_1989}\\\cite{patrascu_logarithmic_2006}};
  \node[lab, font=\footnotesize\bfseries] at (1.4,-0.81) {This\\work};
\end{tikzpicture}
\caption{Previous lower bounds for dynamic problems with $O(1)$-word updates and queries, by three features: Boolean answers, the quadratic-logarithmic scale, and a matching upper bound. \cite{fredman_cell_1989,dehne_optimal_1989}: prefix parity, $\Theta(\log n/\log\log n)$. \cite{patrascu_logarithmic_2006}: $\Theta(\log n)$ for dynamic connectivity in forests. \cite{patrascu_tight_2004}: tight bounds for partial sums. \cite{larsen_cell_2012,weinstein_amortized_2016}: weighted two-dimensional range counting, with worst-case and amortized updates. \cite{larsen_higher_2012,bhattacharya_new_2019}: dynamic polynomial evaluation, with worst-case and amortized updates. \cite{larsen_crossing_2020,larsen_super-logarithmic_2025}: $\widetilde\Omega(\log^{3/2}n)$ for range parity and dynamic graph problems. \cite{ko_omega_2026,ko_unconditional_2026,ko_amortized_2026}: multiphase Inner Product and Disjointness, with worst-case and amortized updates. Only this work has all three features.}
\label{fig:venn}
\end{figure}

We compare the previous bounds by three features: Boolean answers, the quadratic-logarithmic scale, and a matching upper bound. Each previous bound has at most two of them, and this work has all three (\cref{fig:venn}).

The earlier tight Boolean bounds in \cref{fig:timeline} are matched by Dietz's subset-rank structure~\cite{dehne_optimal_1989} and by dynamic trees~\cite{alstrup_maintaining_2005}. \Patrascu and Demaine also proved tight bounds for partial sums~\cite{patrascu_tight_2004}, whose answers are not Boolean. At the quadratic-logarithmic scale, Larsen's query lower bound for weighted range counting~\cite{larsen_cell_2012} matches an upper bound in the relevant update regime, and Weinstein and Yu~\cite{weinstein_amortized_2016} extended it to amortized updates. Related bounds for dynamic polynomial evaluation~\cite{larsen_higher_2012,bhattacharya_new_2019} are not known to be tight.

For Boolean problems, Larsen, Weinstein, and Yu~\cite{larsen_crossing_2020} first broke the logarithmic barrier, proving a $\widetilde{\Omega}(\log^{3/2}n)$ bound for range parity; Larsen and Yu~\cite{larsen_super-logarithmic_2025} obtained this scale for dynamic graph problems. The 2.5-round verification framework of~\cite{ko_omega_2026} reached the quadratic-logarithmic scale for multiphase Inner Product over $\mathbb F_2$. Its extension to Disjointness~\cite{ko_unconditional_2026} uses one-sided corruption and obtains bounds for many natural dynamic problems through \Patrascu's reductions together with several new reductions. The amortized extension~\cite{ko_amortized_2026} allows bounded error and gives both an expected average-cost bound for interleaved operations and a final-query trade-off with an unannounced insertion prefix. None of these superlogarithmic Boolean bounds is known to be tight. The contribution here is to retain the quadratic-logarithmic scale with sparse query sets, so that a trivial scan matches the lower bound.

The polynomial lower bound sought by the Multiphase Conjecture remains open. Progress toward it includes bounds for non-adaptive data structures~\cite{brody_adapt_2015}, trade-offs in which very fast queries force polynomial updates~\cite{clifford_new_2015}, semi-adaptive bounds~\cite{ko_adaptive_2020,dvorak_lower_2020}, and bounds for a $1.5$-round communication game~\cite{chattopadhyay_upper_2016}. Our restriction to blocked LSD preserves quadratic-logarithmic hardness while making optimality attainable.

\subsection{Proof overview}\label{sec:overview}

We describe the proof for worst-case insertion time; \cref{app:amortized} extends it to amortized insertions. The proof has two layers: the Chronogram method splits the insertions into epochs (\cref{sec:outer}), and the 2.5-round protocol of~\cite{ko_omega_2026,ko_unconditional_2026} turns a fast query into a short verification protocol (\cref{sec:inner}). What is new is the sparsity. A query set has only $\ell$ elements in each of the $\ell=\Theta(\log n/\log(t_uw))$ epochs, so it has $\ell^2$ elements in total, and the scan takes $O(\ell^2)$ time. To match it, the proof must show $\Omega(\ell^2)$ probes in total, and it may lose only constant factors. Assume, for contradiction, that $t_q\le c\ell^2$ for a small constant $c$. Averaging over the epochs then gives a suitable middle epoch, into whose cells the query makes only $O(t_q/\ell)$ probes in expectation, and the proof derives a contradiction at that epoch.

\subsubsection{The outer layer: the Chronogram method}\label{sec:outer}

The insertions are split into $\ell$ epochs, which occur in the order $\ell,\ell-1,\dots,1$. For a parameter $g\ge t_uw$, epoch $i$ has $s_i:=g^{2i}$ insertions, so each epoch is a factor $g^2$ smaller than the one before it, and $\ell=\Theta(\log n/\log g)$. Write $C_i$ for the cells last written in epoch $i$. These sets are disjoint, so for most epochs a query probes only $O(t_q/\ell)$ cells of $C_i$ in expectation. This is the Chronogram method of Fredman and Saks~\cite{fredman_cell_1989}. We combine its probe bound with an information bound to select a suitable epoch.

\paragraph{The hard distribution.}
In epoch $i$, the inserted set $X^{(i)}$ is a uniformly random $s_i$-subset of $\Omega_i:=[\ell]\times[\ell s_i]$, which consists of $\ell$ blocks of $\ell s_i$ elements each. Each of the $m=n$ query sets is sampled independently and has one uniformly random element in each block of every epoch, so it has $\ell^2$ elements in total. The writes after epoch $i$ can be recorded using $O(s_i/g)$ bits: there are $O(t_us_i/g^2)$ of them, each takes $O(w)$ bits, and $t_uw\le g$. So the part of Bob's message in \cref{sec:inner} that describes these writes is short. A query set meets $X^{(i)}$ with probability at most $1/\ell$, so it is disjoint from the whole update set with probability at least $(1-1/\ell)^\ell\ge1/4$.

A query transcript has $O(t_qw)$ bits. The part of a query set in a middle epoch has only $\ell$ elements, so its entropy is $\Theta(\ell w)$. The proof can afford $O(t_qw/\ell)=O(c\ell w)$ bits of information about each part, a small fraction of its entropy, but not $O(t_qw)$ bits. So these $O(t_qw)$ bits must be counted once for all the epochs, not once for each epoch.

\subsubsection{The inner layer: a 2.5-round verification protocol}\label{sec:inner}

For a fixed epoch $i$, the inner layer turns a fast query into a communication protocol with three players. Alice holds $S_1,\dots,S_m$, Bob holds $X$, and Merlin holds both. Merlin gives Bob a record $U$ of the relevant writes. Bob sends Alice the insertions $X^{(\ne i)}$ of the other epochs, the cells written after epoch $i$, and a random sample of $C_i$ that contains each cell with probability $p:=g^{-2}$. This message does not depend on the query, and apart from $X^{(\ne i)}$ it has $O(s_i/g)$ bits. Alice simulates $m':=n^{9/10}$ randomly selected queries, and Bob verifies the transcript of a random one, the \emph{current} query, against $U$. Merlin's record is long, but since it is shared by all the simulated queries, it reveals little about the current one. Acceptance certifies that Alice simulated faithfully; the data structure's answer may still be wrong.

Suppose that the data structure is too good to be true, that is, $t_q\le c\ell^2$. Then a suitable epoch $i$ satisfies the small-probe assumption: the query makes only $O(t_q/\ell)$ probes into $C_i$ in expectation. At this epoch, the protocol accepts with probability $\rho_i\ge p^K/64=n^{-O(c)}$, where $K=O(t_q/\ell)$ caps the number of distinct cells of $C_i$ that an accepted run may probe. Conditioning on its messages and on acceptance gives, for each accepted transcript $z$, a distribution $\mu_z$ on the current query set and $X^{(i)}$. For a constant fraction of accepted transcripts $z$, the distribution $\mu_z$ satisfies three properties simultaneously:
\begin{itemize}[leftmargin=0pt, itemindent=*, itemsep=0pt, topsep=4pt]
  \item the query side has small entropy deficit, that is, its entropy is close to that of a uniformly random query set;
  \item the two sides are nearly independent; and
  \item their expected intersection is $O(\delta_0/\ell)$.
\end{itemize}
The final argument shows that such a $\mu_z$ cannot arise from the protocol, which gives the contradiction. Compared with the previous work~\cite{ko_omega_2026,ko_unconditional_2026}, there are three obstacles at this sparsity, which we describe next.

\subsubsection{Three obstacles at this sparsity}\label{sec:techniques}

In the first two obstacles, the earlier argument loses a factor that sparse query sets cannot afford; in the third, its last step fails.

\begin{enumerate}[leftmargin=0pt, itemindent=*, label=\textbf{\arabic*.}, itemsep=\bigskipamount, parsep=\parskip, listparindent=0pt]
\item \textbf{Removing the loss from rare acceptance.}

\begin{obstaclebox}
\obstaclelabel{The obstacle.} Acceptance is rare, since Bob samples each cell only with probability $p$. So a direct information bound conditioned on acceptance loses a factor $1/\rho_i$. This is affordable for polynomially large query sets, but not for $\ell$ elements, where the proof may lose only constant factors.
\end{obstaclebox}

\resolutionlabel{The resolution.} If we simply take the distribution of the accepted runs, it depends on the number $k$ of distinct cells of $C_i$ that a run probes: a run is accepted only if all $k$ of these cells are sampled, so the runs are reweighted by $p^k$. We add one more random variable to undo this reweighting, an equalizing coin, developed for this work and also used in~\cite[Lemma~3.4]{ko_amortized_2026}. For $k\le K$, Bob accepts a verified run only if this coin, of bias $p^{K-k}$, succeeds, so sampling and the coin together contribute the same factor $p^k\cdot p^{K-k}=p^K$ for every such run. As a result, accepted runs have exactly the distribution of runs in which the needed cells are \emph{forced} into Bob's sample, conditioned on a good event $\Gamma_i$ (\cref{clm:forced}); we use this identity again across the epochs in Obstacle~2. When $\rho_i\ge p^K/64$, the event $\Gamma_i$ has probability at least $1/64$, so the query-side deficit loses only a constant factor instead of $1/\rho_i$ (\cref{lem:one-epoch}).\footnote{On the other hand, the correlation estimate (\cref{lem:corr}) keeps its factor $1/\rho_i$, which is affordable there because Merlin's record is shared by $m'$ queries.}

\item \textbf{A direct sum over the epochs.}

\begin{obstaclebox}
\obstaclelabel{The obstacle.} As noted in \cref{sec:outer}, the $O(t_qw)$ bits of the current transcript must be counted once for all the epochs, not once for each epoch. For a single random variable $\Lambda$, this is a direct sum: the parts $S^{(1)},\ldots,S^{(\ell)}$ of the query set in the epochs are independent, so
\[ \sum_iI\big(S^{(i)};\Lambda\big)\;\le\;I\big(S^{(1)},\ldots,S^{(\ell)};\Lambda\big). \]
But here there is no single $\Lambda$. The protocol for epoch $i$ depends on $i$: Bob sends a sample of the cells of epoch $i$, so Alice's transcripts differ from epoch to epoch. After the resolution of Obstacle~1, the runs that we analyze also use the forced sample, which depends on the current query. So epoch $i$ has its own variable $\Lambda^+_i$, and the sum $\sum_iI(S^{(i)};\Lambda^+_i)$ is not a direct sum. Bounding each term separately gives $O(t_qw)$ for each epoch, which loses a factor $\ell$.
\end{obstaclebox}

\resolutionlabel{The resolution.} We construct one random variable $\Lambda'$ that does not depend on $i$ and determines $\Lambda^+_i$ for every $i$ (\cref{clm:Lambda-prime}). Then $I(S^{(i)};\Lambda^+_i)\le I(S^{(i)};\Lambda')$, and the direct sum applies to $\Lambda'$. The variable $\Lambda'$ has two parts.
\begin{itemize}[leftmargin=0pt, itemindent=*, itemsep=0pt, topsep=4pt]
  \item \emph{The true transcript of the current query.} It is the run on the final memory, so it is the same for all epochs. It has $O(t_qw)$ bits, and it is counted once.
  \item \emph{The transcripts of the earlier queries, for every epoch and for every possible forced set.} As the forced set ranges over all sets of at most $K$ cells, the transcript of an earlier query takes at most $(9t_q)^K$ values, since it is determined by the positions where the run first reads a forced cell (\cref{clm:forced-transcripts}). We list all these values, without marking the actual forced set. So the lists do not depend on the current query, and their information about it is diluted over the query sets that are not used.
\end{itemize}
The true transcript and $U$ determine the forced set of every epoch, which selects the actual transcripts from the lists. So $\Lambda'$ determines every $\Lambda^+_i$, and it has only $O(t_qw)$ bits of information about the current query set. Hence the epochs together receive $O(t_qw)$ bits, that is, $O(t_qw/\ell)$ bits per epoch on average (\cref{lem:direct-sum}).

\item \textbf{A covering argument for disjointness.}

\begin{obstaclebox}
\obstaclelabel{The obstacle.} After the first two obstacles, for a constant fraction of accepted transcripts $z$, which we call \emph{good}, the distribution $\mu_z$ has the three properties of \cref{sec:inner}: the query set has small deficit, the two sets are nearly independent, and they have few common elements in expectation. What is left is a communication lower bound, which shows that such a $\mu_z$ cannot arise from the protocol; the contradiction must use this origin. In~\cite{ko_unconditional_2026}, this is a corruption bound, which uses only the deficits of the two sides. Here, however, the simulation allows a large budget on Bob's side: his message has $O(s_i/g)$ bits, so the update set may have a large deficit, and at this sparsity we cannot expect a corruption bound. Indeed, a distribution with the three properties alone does exist:
\begin{itemize}[leftmargin=0pt, itemindent=*, itemsep=0pt, topsep=4pt]
  \item Let $t_q=\Theta(c\ell^2)$ and $g=\operatorname{polylog}n$, and let $H\subseteq\Omega_i$ be a region that contains an $\alpha:=n^{-\Theta(c)}$ fraction of each block.
  \item The query set is uniformly random inside $H$. Its deficit is $\ell\log(1/\alpha)=O(c\ell\log n)$, which is within the budget $O(t_qw/\ell)$.
  \item The update set $X^{(i)}$ is a uniformly random set of $s_i$ elements outside $H$. Its deficit is $O(\alpha s_i)$, which is much smaller than the length $O(s_i/g)$ of Bob's message.
\end{itemize}
The two sets are independent and never intersect. So the deficits of the two sides of one transcript cannot give a contradiction.
\end{obstaclebox}

\resolutionlabel{The resolution.} The example involves a single query. Our simulation has a property that it ignores: Bob's message is shared by all the simulated queries of a batch, since the choice of the simulated queries is public and Bob computes his message without the current index (Round~0.5 of \cref{def:game}). So the update set must have few elements where the query set is likely to be, not just for one query, but simultaneously for all the \emph{candidate} transcripts, that is, all the possible transcripts that share Bob's message.\footnote{Similarly, one cell sample serves all the queries in cell-sampling arguments~\cite{larsen_cell_2012}.} The argument has three steps.
\begin{itemize}[leftmargin=0pt, itemindent=*, itemsep=0pt, topsep=4pt]
  \item \emph{The candidates' query sets are concentrated on a small set.} Fix the prefix of the transcript, which contains Bob's message, and a set $X$. Consider the good candidate transcripts with this prefix for which $X$ has few elements where the query set is likely to be. If their query sets were spread over many elements, a uniformly random update set would achieve this for all of them only with very small probability, small enough to survive a union bound over the possible prefixes, whose number is controlled by the $O(s_i/g)$ bits of Bob's message. So, except with probability $1/n$, their query sets are concentrated on a small set $P$, the \emph{cover} (\cref{lem:cover}); formally, $P$ is where a sum of their clipped histograms, the \emph{stack}, is high.
  \item \emph{An accepted query set has many elements in the cover.} On an accepted run, the current query set has many elements in $P$ with constant probability (\cref{lem:accepted}).
  \item \emph{A uniformly random query set does not.} Before conditioning on acceptance, and on average over the prefix and the update set, the current query set is nearly uniformly random given them, and a uniformly random set rarely has many elements in a small set (\cref{lem:rarity}).
\end{itemize}
Since the protocol accepts with noticeable probability, the last two steps contradict each other. This covering argument modifies \Patrascu's argument for LSD~\cite[Section~6]{patrascu_unifying_2011}. His argument treats one transcript of a standard two-party protocol, where Bob's side has small deficit; here, the fact that one message serves all the queries takes the place of this deficit bound. As in his argument, only the expected intersection enters, so two-sided error is allowed. \cref{sec:idea} explains the argument with pictures and compares it with \Patrascu's argument step by step.
\end{enumerate}

The first two resolutions do not depend on the function that a query computes: they use only that the query sets, and their parts in the epochs, are independent, and that a true run gives a qualifying output (here, ``disjoint'') with constant probability. So they can be reused for another predicate whose qualifying output has the required probability. Only the third, a communication lower bound, is specific to disjointness.

\paragraph{Organization.}
\cref{sec:prelim} fixes the model and information-theoretic notation, and \cref{sec:proof} proves the worst-case-update theorem. For clarity of the main argument, the amortized extension and the applications are deferred to the appendices: \cref{app:amortized} extends the proof to amortized insertions, and \cref{app:applications} derives the five tight applications.

\section{Preliminaries}\label{sec:prelim}

\paragraph{Notation.}
$[n]=\{1,\dots,n\}$. Logarithms are base $2$ unless written $\ln$. For a random variable $A$ and an event $E$, $A|_E$ denotes the distribution of $A$ conditioned on $E$, and a random variable in place of a distribution stands for its distribution. For a finite set $\cS$, $\cU_{\cS}$ is the uniform distribution on $\cS$. The length $\abs{A}$ of a message $A$ is its number of bits, padded to a fixed length, so that $A$ takes at most $2^{\abs A}$ values.

\subsection{Information theory}\label{sec:prelim-it}

We use the following standard notions and facts from information theory; see, e.g.,~\cite{cover_elements_2006}.

\begin{definition}
The entropy of a random variable $A$ is $H(A):=\sum_a\Pr[A=a]\log\frac{1}{\Pr[A=a]}$, and $H(A|B):=\E_{b\sim B}\left[H(A|_{B=b})\right]$. The mutual information between $A$ and $B$, conditioned on $C$, is $I(A;B|C):=H(A|C)-H(A|B,C)$. The KL divergence between two distributions $P$ and $Q$ is $D(P\,\|\,Q):=\sum_xP(x)\log\frac{P(x)}{Q(x)}$, and their total variation distance is $\norm{P-Q}_{TV}:=\frac12\sum_x\abs{P(x)-Q(x)}$.
\end{definition}

\noindent For a distribution $\mu$ on a finite set $\cS$, $D(\mu\,\|\,\cU_{\cS})=\log\abs{\cS}-H(\mu)$; we call this the \emph{deficit} of $\mu$. It measures how far $\mu$ is from uniform: a distribution with small deficit has nearly the entropy of the uniform distribution on $\cS$.

\begin{fact}[Basic properties]\label{fact:basic}
For any random variables $A$, $B$ and $C$:
\begin{enumerate}[leftmargin=0pt, itemindent=*, label=(\alph*)]
  \item If $A$ takes at most $2^\lambda$ values, then $H(A)\le\lambda$.
  \item $I(A;B|C)\ge0$, and $I(A;B|C)=0$ if $A$ and $B$ are independent given $C$, for instance if $A$ is a function of $C$.
  \item If $A'$ is a function of $(A,C)$, then $I(A';B|C)\le I(A;B|C)$.
  \item $D(P\,\|\,Q)\ge0$, and $D(P\,\|\,Q)$ is convex in $P$. If $P'$ and $Q'$ are the distributions of $f(Y)$ for $Y\sim P$ and $Y\sim Q$, for a function $f$, then $D(P'\,\|\,Q')\le D(P\,\|\,Q)$.
\end{enumerate}
\end{fact}

\begin{fact}[Chain rule]\label{fact:chain}
For any random variables $A,B,C$ and $D$, $I(AD;B|C)=I(D;B|C)+I(A;B|CD)$.
\end{fact}

\begin{fact}\label{fact:chain-indep}
For any random variables $A,B,C$ and $D$, if $I(B;D|C)=0$, then $I(A;B|C)\le I(A;B|CD)$. In particular, if $A_1,\dots,A_k$ are independent given $C$, then $\sum_jI(A_j;B|C)\le I(A_1\cdots A_k;B|C)\le H(B|C)$.
\end{fact}
\begin{proof}
By the chain rule and nonnegativity, $I(A;B|C)\le I(AD;B|C)=I(D;B|C)+I(A;B|CD)=I(A;B|CD)$. For the second statement, the chain rule gives $I(A_1\cdots A_k;B|C)=\sum_jI(A_j;B|C,A_{<j})$, and the first statement, applied with the roles of $A$ and $B$ exchanged and with $D:=A_{<j}$, gives $I(A_j;B|C)\le I(A_j;B|C,A_{<j})$, since $I(A_j;A_{<j}|C)=0$.
\end{proof}

\begin{fact}[KL divergence and mutual information]\label{fact:kl-mi}
For any random variables $A$ and $B$, and every distribution $\nu$ on the range of $A$,
\[ \E_{b\sim B}\left[D(A|_{B=b}\,\|\,\nu)\right]\;=\;I(A;B)+D(A\,\|\,\nu). \]
In particular, $I(A;B)=\E_{b\sim B}\left[D(A|_{B=b}\,\|\,A)\right]$.
\end{fact}

\begin{fact}[Chain rule for KL divergence]\label{fact:kl-chain}
For any random variables $(A,B)$ and $(A',B')$,
\[ D(AB\,\|\,A'B')\;=\;D(A\,\|\,A')+\E_{a\sim A}\left[D(B|_{A=a}\,\|\,B'|_{A'=a})\right]. \]
In particular, if $A'$ and $B'$ are independent, then $D(AB\,\|\,A'B')\ge D(A\,\|\,A')+D(B\,\|\,B')$, by convexity (\cref{fact:basic}(d)).
\end{fact}

\begin{fact}[Pinsker's inequality]\label{fact:pinsker}
For any two distributions $P$ and $Q$, we have $\norm{P-Q}_{TV}\le\sqrt{(\ln2/2)\,D(P\,\|\,Q)}$. In particular, for jointly distributed $(A,B)$, the distribution of $(A,B)$ is within total variation distance $\sqrt{(\ln2/2)\,I(A;B)}$ of the product of its marginals.
\end{fact}

\begin{fact}[Chernoff bound]\label{fact:chernoff}
Let $Y$ be a sum of independent $\{0,1\}$-valued random variables, and let $\mu\ge\E\left[Y\right]$. Then $\Pr[Y\ge2\mu]\le e^{-\mu/3}$, and $\Pr[Y\ge t]\le(e\mu/t)^t$ for every $t>\mu$.
\end{fact}

\subsection{The problem}\label{sec:problem}

This subsection fixes the model for \cref{sec:proof}. \cref{app:amortized,app:applications} use the same model, except that the update time is amortized, as defined there.

\paragraph{Cell-probe model.}
Memory is an array of cells of $w$ bits, and an address fits in one cell. All persistent information is stored in these cells: an operation has no free private state carried over from earlier operations. Computation and temporary local memory within an operation are free, and preprocessing is unrestricted. A data structure may be randomized. It has \emph{error at most $\delta_0$} if, for every fixed family of query sets, update sequence and final query, its answer is wrong with probability at most $\delta_0$ over its coins. Throughout, $\delta_0$ is a sufficiently small absolute constant; $\delta_0=2^{-30}$ suffices. In \cref{sec:proof}, the update time $t_u$ is worst case: every insertion probes at most $t_u$ cells, for every input and every outcome of the coins. The query time $t_q$ is expected: for every input, the query probes at most $t_q$ cells in expectation over the coins. Since the query is the last operation, we may assume that it only reads cells: a write can be replaced by remembering the written value.

\begin{definition}[Multiphase blocked LSD]\label{def:problem}
The universe is partitioned into blocks. The data structure maintains a set $X$, initially empty.
\begin{enumerate}[leftmargin=0pt, itemindent=*, label=(\roman*)]
  \item \emph{Phase I.} Query sets $S_1,\dots,S_m$, each with exactly one element in each block, arrive and are preprocessed arbitrarily.
  \item \emph{Phase II.} Elements are inserted into $X$ one at a time. Each insertion probes at most $t_u$ cells.
  \item \emph{Phase III.} An index $q\in[m]$ arrives. The data structure outputs $\DISJ(S_q,X):=\mathbf 1[S_q\cap X=\emptyset]$, probing at most $t_q$ cells in expectation.
\end{enumerate}
\end{definition}

\section{Main proof}\label{sec:proof}

In this section, we prove our main theorem, the formal version of \cref{thm:main-informal}, and derive \cref{thm:main-result} from it. Let $g$ and $\ell$ be integers with $g\ge w$, and let
\[ n=m:=\sum_{i\in[\ell]}g^{2i}. \]
These parameters specify the hard distribution of \cref{sec:dist}, which therefore does not depend on the data structure. Throughout, $w=\Theta(\log n)$.

\begin{theorem}[Main theorem]\label{thm:main}
Every randomized cell-probe data structure for multiphase blocked LSD with error at most $\delta_0$ and worst-case insertion time $t_u\le g/w$ has expected query time $\Omega(\ell^2)$ on the hard distribution of \cref{sec:dist}, where the expectation is over the input, the query index and the coins of the data structure.
\end{theorem}

\noindent Choosing $g=t_uw$ gives \cref{thm:main-informal}, with $\ell=\Theta(\log n/\log(t_uw))$ by \cref{clm:params}(a). For \cref{thm:main-result}, we choose $g=\ell^5$ independently of the data structure (\cref{sec:main}).

We first recall the outline from \cref{sec:overview}. After defining the hard distribution (\cref{sec:dist}), suppose, for contradiction, that we have a too-good-to-be-true data structure.
\begin{enumerate}[leftmargin=0pt, itemindent=*, label=\arabic*.]
  \item \emph{A too-good protocol} (\cref{sec:step1}). The data structure yields a 2.5-round protocol in which Bob verifies Alice's simulation of the query, and, at every epoch satisfying the small-probe assumption, accepts a run answering ``disjoint'' with noticeable probability (\cref{clm:step1}).
  \item \emph{Small information and small intersection} (\cref{sec:step2}). If $t_q\le c\ell^2$, averaging over the epochs gives a suitable middle epoch. Conditioning on an accepted transcript of this epoch gives a distribution on the pair of the current query set and the update set of the epoch. For a constant fraction of accepted transcripts, three properties hold together: the query side of this distribution has small deficit, its two sides are nearly independent, and the two sets have few common elements in expectation (\cref{lem:S-side,lem:corr,lem:step2}).
  \item \emph{A product distribution} (\cref{sec:step3}). Replacing this distribution by the product of its marginals keeps the expected intersection small (\cref{lem:step3}).
  \item \emph{A covering argument} (\cref{sec:step4}). For a good accepted transcript $z\in\cZ$, the query set puts much of its mass on elements that the update set rarely contains. Bob's message does not depend on the current index, and its short component $\Psi^i$ has few bits. Together, these give a cover $P(v,X)$ with two separate guarantees (\cref{lem:cover}; the terms are defined in \cref{sec:step4}). First, for fixed $(v,X)$, every good candidate $z$ with prefix $v$ that is eligible for $X$ satisfies $f_z(P(v,X))>1/2$. Second, the realized cover is small with probability at least $1-1/n$. But a uniformly random query set rarely meets a small set in many elements, which gives the contradiction (\cref{lem:accepted,lem:rarity}).
\end{enumerate}

\subsection{The hard distribution}\label{sec:dist}

We now define the hard distribution sketched in \cref{sec:outer}. Let $\ell$ be the number of epochs, and let
\[ s_i:=g^{2i},\qquad\Omega_i:=[\ell]\times[\ell s_i]\qquad\text{for }i\in[\ell]. \]
We view $\Omega_i$ as $\ell$ blocks $\{j\}\times[\ell s_i]$, $j\in[\ell]$, of $\ell s_i$ elements each. The universe is the disjoint union of $\Omega_1,\dots,\Omega_\ell$, so it has $\ell^2n$ elements in $\ell^2$ blocks. A \emph{blocked set} in $\Omega_i$ is a set with exactly one element in each block; for a blocked set $S$, $S[j]$ denotes its element in block $j$. Let $\cU_i$ be the uniform distribution on the $(\ell s_i)^\ell$ blocked sets in $\Omega_i$. Epochs are indexed backward in time: epoch $\ell$ comes first and epoch $1$ comes last. Under the hard distribution, independently:
\begin{itemize}[leftmargin=0pt, itemindent=*]
  \item for every $q\in[m]$ and $i\in[\ell]$, the part $S^{(i)}_q$ of the query set $S_q$ in $\Omega_i$ is distributed as $\cU_i$; write $S_q:=\bigcup_iS^{(i)}_q$, and let $\vS:=(S_1,\dots,S_m)$ be the family of the query sets;
  \item in epoch $i$, a uniformly random set $X^{(i)}$ of $s_i$ elements of $\Omega_i$ is inserted into $X$, in increasing order; write $X:=\bigcup_iX^{(i)}$, and let $X^{(>i)}$ and $X^{(\ne i)}$ be the unions of the parts of the epochs before epoch $i$ and of the epochs other than $i$.
\end{itemize}
Every query set has $\ell^2$ elements. We analyze the epochs in $\cI:=\{i\in[\ell]:n^{1/8}\le s_i\le n^{1/4}\}$. These middle epochs are large enough for the concentration bounds below, and small enough that the messages of the protocol in \cref{sec:step1} are short.

\paragraph{Assumptions.}
As usual, we assume that $t_q\ge1$ and that $\ell$ is larger than a suitable constant, since otherwise the bound is trivial. In particular, $g\le n^{1/100}$, since $g^{2\ell}\le n$. Since $t_u$ only bounds the number of probes of an insertion from above, we may also assume that $t_uw=g$. We will use the following properties of the hard distribution.

\begin{claim}[Parameters]\label{clm:params}
\begin{enumerate}[leftmargin=0pt, itemindent=*, label=(\alph*)]
  \item $g^{2\ell}\le n\le2g^{2\ell}$, so $\ell=\Theta(\log n/\log g)$.
  \item $\abs{\cI}\ge\ell/10$.
  \item $\sum_{j<i}s_j\le2s_i/g^2$ for every $i\in[\ell]$.
  \item For every $q\in[m]$ and $i\in[\ell]$, $\E\left[\abs{S^{(i)}_q\cap X^{(i)}}\right]=1/\ell$, and $\Pr[S_q\cap X=\emptyset]\ge1/4$.
\end{enumerate}
\end{claim}
\begin{proof}
(a) and (c) hold since $s_i/s_{i-1}=g^2\ge4$. For (b), by (a), $\cI$ contains every $i$ with $\ell/8+1\le i\le\ell/4$. For (d), each element of $\Omega_i$ lies in $X^{(i)}$ with probability $s_i/\abs{\Omega_i}=1/\ell^2$, and $S^{(i)}_q$, which is independent of $X^{(i)}$, has $\ell$ elements. By Markov's inequality, $S^{(i)}_q\cap X^{(i)}=\emptyset$ with probability at least $1-1/\ell$, independently for the epochs, and $(1-1/\ell)^\ell\ge1/4$.
\end{proof}

\paragraph{The error.}
Let the query index $q$ be uniform in $[m]$ and independent of the input. Let $T(q)$ be the number of cells that the query probes, let $\mathsf D$ be the event that it answers ``disjoint'', and let $J_i:=\abs{S^{(i)}_q\cap X^{(i)}}$. On every fixed input with $J_i>0$, the answer ``disjoint'' is wrong, so the query gives it with probability at most $\delta_0$ over the coins. Hence $\E\left[J_i\mathbf1_{\mathsf D}\right]\le\delta_0\E\left[J_i\right]=\delta_0/\ell$ by \cref{clm:params}(d): the error bound limits not only the probability of a wrong answer, but also the expected intersection when the answer is ``disjoint''. Fixing the coins of the data structure by averaging, at the cost of a factor $3$ in $t_q$, we may assume that it is deterministic and that, with $\delta:=3\delta_0$,
\begin{equation}\label{eq:det}
\E\left[T(q)\right]\le t_q,\qquad\Pr\big[S_q\cap X=\emptyset,\ \neg\mathsf D\big]\le\delta,\qquad\sum_{i\in\cI}\E\left[J_i\mathbf1_{\mathsf D}\right]\le\frac{\delta\abs{\cI}}\ell,
\end{equation}
where the probability and the expectations are over the input and $q$.

\paragraph{Parameters.}
Suppose, for contradiction, that $t_q\le c\ell^2$ for a sufficiently small constant $c>0$, and let
\[ p:=g^{-2},\qquad K:=\frac{48t_q}{\abs{\cI}},\qquad m':=n^{9/10}. \]
Here $p$ is the probability with which Bob samples a cell, $K$ caps the number of distinct cells of the epoch that an accepted run may probe, and $m'$ is the number of simulated queries (\cref{sec:step1}). By \cref{clm:params}(b), $K\le480c\ell$. Also $9t_q\le g^3$, since $\ell\le\log n$ and $g\ge w=\Omega(\log n)$. Hence, by \cref{clm:params}(a),
\begin{equation}\label{eq:pK}
p^K=g^{-2K}\ge n^{-1/100}\qquad\text{and}\qquad(9t_q)^K\le g^{3K}\le n^{1/100},
\end{equation}
and $t_qw=O(\log^3n)$.

\subsection{Step 1: a 2.5-round verification protocol}\label{sec:step1}

We use the simulation protocol of \cite{ko_omega_2026,ko_unconditional_2026}, in which Bob verifies Alice's simulation of the query, with the following modifications. Alice simulates only $m'$ queries, chosen by a random injection $\sigma:[m']\to[m]$. Merlin's write record $U$ is shared by all the epochs $i\in\cI$: it lists the writes of the epochs $\max\cI,\dots,1$ together with the base contents of the written cells in the memory $M_{>\max\cI}$ (defined below), so it does not depend on $i$. Bob also tosses an extra coin $\theta$, the equalizing coin (also used in~\cite[Lemma~3.4]{ko_amortized_2026}): for every true run that answers ``disjoint'' and probes $k\le K$ distinct cells of the epoch, sampling and verification together contribute $p^k\cdot p^{K-k}=p^K$. The other new ingredients are the exact distribution of the forced transcripts (\cref{clm:forced}) and its use across the epochs (\cref{lem:direct-sum}).

\paragraph{Epochs.}
As in all Chronogram-based proofs, the updates are processed in reverse order of the epoch index, so the larger epochs come first. Let $M_{>i}$ be the memory after Phase~I and epochs $\ell,\dots,i+1$; it is a function of $(\vS,X^{(>i)})$. Let $C_j$ be the set of cells whose last write happens during epoch $j$, and let $C_{<i}:=\bigcup_{j<i}C_j$; the sets $C_1,\dots,C_\ell$ are pairwise disjoint. Let $\tau_j$ be the expected number of probes of the query $q$ into $C_j$, so that $\sum_j\tau_j\le t_q$.

\paragraph{Randomness.}
The injection $\sigma:[m']\to[m]$ is uniformly random, and the index $Q$ is uniform in $[m']$ and drawn independently of $\sigma$; the current query is $\sigma(Q)$, which is uniform in $[m]$. Bob's private randomness consists of independent bits $R=(R_a)_a$, one for each cell $a$, with $\Pr[R_a=1]=p$, and a coin $\theta$ uniform in $[0,1]$. The input $(\vS,X)$, the injection $\sigma$, the index $Q$, the bits $R$ and the coin $\theta$ are mutually independent, and $\sigma$ and $Q$ are public. Unless stated otherwise, probabilities and expectations are over all of them.

\begin{Protocol}
Alice holds $\vS$, Bob holds $X$, and Merlin holds both.
\begin{itemize}[leftmargin=0pt, itemindent=*]
  \item \emph{Round 0 (Merlin $\to$ Bob).} Merlin sends $U$: every write of epochs $\max\cI,\dots,1$, in order, with its address, its epoch and the content written, and the content in $M_{>\max\cI}$ of every cell written in these epochs. So $U$ determines $C_j$ for $j\le\max\cI$, and the final content and the content in $M_{>i}$ of each of their cells.
  \item \emph{Round 0.5 (Bob $\to$ Alice).} Bob lets $\Csam:=\{a\in C_i:R_a=1\}$. If $\abs{\Csam}>2pt_us_i$, he aborts and lets $\Psi^i:=\bot$. Otherwise $\Psi^i$ lists the addresses and final contents of the cells of $C_{<i}\cup\Csam$. He sends $\Phi^i:=(X^{(\ne i)},\Psi^i)$. This message does not depend on the query.
  \item \emph{Round 1 (Alice $\to$ Bob).} Alice computes $M_{>i}$ from $\vS$ and $X^{(>i)}$. For every $j\in[m']$, she runs the query algorithm on $\sigma(j)$, answering a probe to a listed cell with its listed content and any other probe with its content in $M_{>i}$, and she stops the run after $8t_q$ probes. She sends the transcripts $A^i_{\sigma(1)},\dots,A^i_{\sigma(m')}$, where
  \[ A^i_q:=\big((a_1,\kappa_1),\dots,(a_r,\kappa_r),z_{out}\big),\qquad r\le8t_q, \]
  records the probed addresses $a_1,\dots,a_r$, the contents $\kappa_1,\dots,\kappa_r$ she used, and the output $z_{out}$, or a mark that the run was stopped. If Bob aborted, $A^i_q:=\bot$.
  \item \emph{Round 2 (Bob).} Let $k$ be the number of distinct cells of $C_i$ that $A^i_{\sigma(Q)}$ probes. Bob \emph{accepts}, and sets $B^i:=1$, if he did not abort, the run recorded in $A^i_{\sigma(Q)}$ finished and outputs ``disjoint'', every cell of $C_i$ that it probes lies in $\Csam$, $k\le K$, and $\theta\le p^{K-k}$. Otherwise $B^i:=0$.
\end{itemize}
\caption{Modified Simulation protocol $G_i$ (cf.~\cite{ko_omega_2026,ko_unconditional_2026}).}\label{def:game}
\end{Protocol}

\noindent \cref{def:game} describes the protocol $G_i$. For analysis, define $A^i_q$ by the same simulation for every $q\in[m]$, although Alice sends only the selected transcripts. Stopping the runs after $8t_q$ probes and aborting on a large sample keep the transcripts and Bob's message short (\cref{clm:step1}(c)). Let $\Atrue_q$ be the true run of query $q$ on the final memory, stopped after $8t_q$ probes, and let $F^i_q$ be the set of cells of $C_i$ that it probes. We write $\Atrue_Q:=\Atrue_{\sigma(Q)}$ and $F^i_Q:=F^i_{\sigma(Q)}$. Also, $\sigma(<Q)$ and $\sigma(\le Q)$ denote the sequences $(\sigma(1),\dots,\sigma(Q-1))$ and $(\sigma(1),\dots,\sigma(Q))$, and $S_{\sigma(<Q)}$ and $A^i_{\sigma(\le Q)}$ denote the corresponding sequences of query sets and transcripts. The analysis conditions on
\[ Z^i:=\big(\Phi^i,\,Q,\,\sigma(\le Q),\,S_{\sigma(<Q)},\,A^i_{\sigma(\le Q)}\big)\qquad\text{and on}\qquad B^i=1, \]
and we let $\rho_i:=\Pr[B^i=1]$. We call a value $z$ of $Z^i$ in the support of $Z^i|_{B^i=1}$ an \emph{accepted transcript}. We now show that $G_i$ is too good to be true. First, $U$, the short component $\Psi^i$ of Bob's message, and each individual query transcript satisfy the length bounds in \cref{clm:step1}(c). Second, every accepted simulation is faithful. Third, under the small-probe assumption of \cref{clm:step1}(d), Bob accepts with noticeable probability.

\begin{claim}[Step 1]\label{clm:step1}
Fix $i\in\cI$.
\begin{enumerate}[leftmargin=0pt, itemindent=*, label=(\alph*)]
  \item \emph{(Faithful simulation.)} If Bob does not abort, then for every $q\in[m]$, either $F^i_q\subseteq\Csam$ and $A^i_q=\Atrue_q$, or the runs of both $A^i_q$ and $\Atrue_q$ probe a cell of $C_i\setminus\Csam$. In particular, $B^i=1$ if and only if Bob does not abort, $\Atrue_Q$ finishes and outputs ``disjoint'', $F^i_Q\subseteq\Csam$, $\abs{F^i_Q}\le K$ and $\theta\le p^{K-\abs{F^i_Q}}$; and then $A^i_{\sigma(Q)}=\Atrue_Q$.
  \item \emph{(Bob's decision.)} $B^i$ is a function of $(Z^i,U,\theta)$.
  \item \emph{(The messages are short.)} $|\Psi^i|\le9s_i/g$, each transcript has at most $17t_qw$ bits, and $\abs U\le n^{3/10}$.
  \item \emph{(Too good.)} If $\tau_i\le3t_q/\abs{\cI}$, then $\rho_i\ge p^K/64$.
\end{enumerate}
\end{claim}
\begin{proof}
(a) A listed cell is answered with its final content, and a cell outside $C_i\cup C_{<i}$ is not written after epoch $i$, so its content in $M_{>i}$ is its final content. Hence Alice's memory agrees with the final memory outside $C_i\setminus\Csam$, and the two runs agree up to their first probe to a cell of $C_i\setminus\Csam$, which they make at the same step, if at all. This proves the first statement, and the second follows from the definition of acceptance.

(b) From $U$, Bob knows $C_i$, and from $\Psi^i$, which is part of $Z^i$, he knows whether he aborted and $\Csam$. Everything else that he checks is read off $A^i_{\sigma(Q)}$, which is part of $Z^i$.

(c) By \cref{clm:params}(c), $\abs{C_{<i}}\le t_u\sum_{j<i}s_j\le2t_us_i/g^2$, and if Bob does not abort, at most $2pt_us_i=2t_us_i/g^2$ cells are sampled. Each listed cell takes $2w$ bits, and $t_uw=g$, so $|\Psi^i|\le8s_i/g+1$, including the abort symbol. A transcript records at most $8t_q$ probes of $2w$ bits each, and the output. The record $U$ lists at most $t_u\sum_{j\le\max\cI}s_j\le2t_un^{1/4}$ writes, and as many contents in $M_{>\max\cI}$, of $O(w)$ bits each, and $t_uw=g\le n^{1/100}$.

(d) Let $\mathsf{Good}$ be the event that the true run of the query $\sigma(Q)$ makes at most $8t_q$ probes, answers ``disjoint'', and makes at most $K$ probes into $C_i$. By \cref{clm:params}(d), \eqref{eq:det} and Markov's inequality,
\[ \Pr[\mathsf{Good}]\ge\frac14-\delta-\frac18-\frac1{16}\ge\frac1{32}, \]
since the expected number of probes of $\sigma(Q)$ into $C_i$ is $\tau_i\le K/16$. Fix the input and $(\sigma,Q)$ so that $\mathsf{Good}$ holds; then $\Atrue_Q$ finishes, outputs ``disjoint'', and $\abs{F^i_Q}\le K$. Since $\abs{C_i}\le t_us_i$, the Chernoff bound (\cref{fact:chernoff}) shows that Bob aborts with probability at most $e^{-pt_us_i/3}$, where $pt_us_i=s_i/(gw)\ge n^{1/10}$. So by (a) and \eqref{eq:pK},
\[ \Pr\big[B^i=1\bigm|\vS,X,\sigma,Q\big]\ge p^{K-\abs{F^i_Q}}\big(p^{\abs{F^i_Q}}-e^{-n^{1/10}/3}\big)\ge p^K-e^{-n^{1/10}/3}\ge p^K/2. \]
Averaging over the input and $(\sigma,Q)$ with $\mathsf{Good}$ gives $\rho_i\ge p^K/64$.
\end{proof}

\subsection{Steps 2 and 3: small information, small intersection, and a product distribution}\label{sec:step2}

In this step, we show that for a suitable epoch $i$ and for most accepted transcripts, the distribution of the current query set and $X^{(i)}$ has three properties: its query side has small deficit (\cref{sec:S-side}), its two sides are nearly independent (\cref{sec:corr}), and the two sets have few common elements in expectation (\cref{sec:near-rect}). This is Step~2. The first two properties do not depend on the function that a query computes. The third uses the error guarantee for disjointness, weighted by the size of the intersection: accepted runs answer ``disjoint'', but they need not answer correctly, since the data structure may err. Step~3 then replaces this distribution by the product of its marginals (\cref{sec:step3}).

The following table lists the bounds that the argument combines, for the epoch $i$ that \cref{lem:S-side} selects.
\begin{center}
\small
\begin{tabular}{@{}lll@{}}
\toprule
\textbf{Quantity} & \textbf{Bound} & \textbf{Where} \\
\midrule
Expected number of probes of the query into $C_i$ & $3t_q/\abs{\cI}=O(t_q/\ell)$ & \cref{lem:S-side} \\
Query-side deficit loss from acceptance, if $\rho_i\ge p^K/64$ & a factor $64$ & \cref{clm:forced,lem:one-epoch} \\
Information about the query set, summed over the epochs & $18t_qw$ & \cref{lem:direct-sum} \\
Deficit of the query side, for most accepted transcripts & $d_0=O(t_qw/\ell)$ & \cref{lem:S-side} \\
\bottomrule
\end{tabular}
\end{center}

\subsubsection{Small information on the query set}\label{sec:S-side}

First, we show that the query side has small deficit on accepted runs. Bounding what $Z^i$ reveals about $S^{(i)}_{\sigma(Q)}$ and then conditioning on $B^i=1$ would lose a factor $1/\rho_i$. We avoid this loss in two steps.

In the first step, we compare the accepted runs with runs in which the cells $F^i_Q$ that the current query needs are \emph{forced} into Bob's sample. By the coin $\theta$, sampling and verification contribute the same factor $p^K$ for every true run that answers ``disjoint'' and probes at most $K$ cells of $C_i$. So accepted runs have exactly the distribution of forced runs conditioned on an event, and when $\rho_i\ge p^K/64$, the comparison loses only a constant factor in the query-side deficit (\cref{clm:forced,lem:one-epoch}). In a forced run, Alice simulates the current query with the true contents of its cells, so she learns at most the current true transcript $\Atrue_Q$, which has $O(t_qw)$ bits; the earlier forced simulations are accounted for separately, through a random variable $W$ defined below (\cref{clm:Lambda-prime,lem:direct-sum}).

In the second step, we sum over the epochs. The sample is shared by all the simulations, so forcing $F^i_Q$ also changes the transcripts of the earlier queries, in a way that depends on the current query and on the epoch. We describe the forced runs of all the epochs by one random variable, so that the $O(t_qw)$ bits are counted once for all the epochs (\cref{clm:forced-transcripts,clm:Lambda-prime,lem:direct-sum}).

The argument uses three random variables: $\Lambda_i$ describes the run of $G_i$, $\Lambda^+_i$ describes the forced run, and $\Lambda'$ determines $\Lambda^+_i$ for every $i$. For $i\in\cI$, let
\[ \Lambda_i:=\big(Q,\,\sigma,\,S_{\sigma(<Q)},\,X,\,U,\,R,\,\Atrue_Q,\,A^i_{\sigma(<Q)}\big). \]
This random variable is used only in the analysis. The pair $(U,R)$ determines $\Psi^i$, and $(U,\Atrue_Q)$ determines $F^i_Q$. So by \cref{clm:step1}(a), $B^i$ is a function of $(\Lambda_i,\theta)$, and on the event $B^i=1$, $Z^i$ is a function of $\Lambda_i$, since then $A^i_{\sigma(Q)}=\Atrue_Q$.

\paragraph{The forced sample.}
If $\abs{F^i_Q}\le K$, let $R^{+i}$ be $R$ with $R_a$ set to $1$ for every $a\in F^i_Q$; otherwise let $R^{+i}:=R$. Let $\Lambda^+_i$ be $\Lambda_i$ computed with $R^{+i}$ in place of $R$: its part $R$ becomes $R^{+i}$, and its transcripts of the earlier queries are those of $G_i$ with the sample $\{a\in C_i:R^{+i}_a=1\}$.

Let $\Gamma_i$ be the event that
\begin{itemize}[leftmargin=0pt, itemindent=*, itemsep=0pt, topsep=4pt]
    \item $\Atrue_Q$ finishes and outputs ``disjoint'',
    \item $\abs{F^i_Q}\le K$, and
    \item Bob does not abort with the sample of $R^{+i}$.
\end{itemize}
This event is determined by $\Lambda^+_i$. The coin $\theta$ equalizes the factor of the acceptance probability that depends on the run. Consider a true run that answers ``disjoint'' and has $k:=\abs{F^i_Q}\le K$. The cells of $F^i_Q$ are all sampled with probability $p^k$, and the coin succeeds with probability $p^{K-k}$, so sampling and verification contribute $p^K$, whatever $F^i_Q$ is. The abort is not equalized: with $d:=\abs{C_i}$ and the sample cap $L:=2pt_us_i$, such a run is accepted with probability $p^K\Pr[\operatorname{Bin}(d-k,p)\le L-k]$ over $R$ and $\theta$. The next claim turns this into an exact identity for the joint distribution.

\begin{claim}[Forced sampling]\label{clm:forced}
For every $i\in\cI$ and all values $\vec s$ and $\lambda$,
\[ \Pr\big[\vS=\vec s,\ \Lambda_i=\lambda,\ B^i=1\big]\;=\;p^K\Pr\big[\vS=\vec s,\ \Lambda^+_i=\lambda,\ \Gamma_i\big]. \]
In particular, $\rho_i=p^K\Pr[\Gamma_i]$ for every $i\in\cI$. If $\rho_i>0$, then $(\vS,\Lambda_i)$ conditioned on $B^i=1$ has the same distribution as $(\vS,\Lambda^+_i)$ conditioned on $\Gamma_i$.
\end{claim}
\begin{proof}
Fix the input and $(\sigma,Q)$. This fixes $U$, $\Atrue_Q$ and $F:=F^i_Q$. If $\Atrue_Q$ does not finish with output ``disjoint'', or $\abs F>K$, then $B^i=0$ and $\Gamma_i$ fails. Otherwise, split $R$ into the bits $R_F$ on $F$ and the other bits $R_{-F}$; then $R^{+i}$, $\Lambda^+_i$ and $\Gamma_i$ are functions of $R_{-F}$. By \cref{clm:step1}(a), $B^i=1$ if and only if $R_a=1$ for every $a\in F$, $\Gamma_i$ holds, and $\theta\le p^{K-\abs F}$; and if $R_a=1$ for every $a\in F$, then $R=R^{+i}$ and $\Lambda_i=\Lambda^+_i$. Since $R_F$, $R_{-F}$ and $\theta$ are independent, and $p^{\abs F}\cdot p^{K-\abs F}=p^K$, in both cases, for every value $\lambda$,
\[ \Pr\big[\Lambda_i=\lambda,\ B^i=1\bigm|\vS,X,\sigma,Q\big]\;=\;p^K\Pr\big[\Lambda^+_i=\lambda,\ \Gamma_i\bigm|\vS,X,\sigma,Q\big]. \]
Averaging over the input and $(\sigma,Q)$ gives the unnormalized identity of the claim, for all values $\vec s$ and $\lambda$. Summing over $\vec s$ and $\lambda$ gives $\rho_i=p^K\Pr[\Gamma_i]$, for every epoch $i\in\cI$. The two conditional distributions are defined only when $\rho_i>0$. In that case $\Pr[\Gamma_i]=\rho_i/p^K>0$ as well, and dividing the identity by $\rho_i=p^K\Pr[\Gamma_i]$ proves the last statement.
\end{proof}

\noindent So conditioning on acceptance amounts to conditioning the forced runs on $\Gamma_i$. When $\rho_i\ge p^K/64$, this event has probability at least $1/64$, and we lose only a factor $64$.

\begin{lemma}[One epoch]\label{lem:one-epoch}
Let $i\in\cI$ with $\rho_i\ge p^K/64$. Then
\[ \E_{z\sim Z^i|_{B^i=1}}\left[D\big(S^{(i)}_{\sigma(Q)}|_{Z^i=z,\,B^i=1}\,\big\|\,\cU_i\big)\right]\;\le\;64\,I\big(S^{(i)}_{\sigma(Q)};\Lambda^+_i\big). \]
\end{lemma}
\begin{proof}
Write $S:=S^{(i)}_{\sigma(Q)}$; it is a function of $\vS$ and of $(\sigma,Q)$, which is part of both $\Lambda_i$ and $\Lambda^+_i$. Since $\rho_i\ge p^K/64>0$, the last statement of \cref{clm:forced} applies, so $(S,\Lambda_i)$ conditioned on $B^i=1$ has the same distribution as $(S,\Lambda^+_i)$ conditioned on $\Gamma_i$. On the event $B^i=1$, $Z^i$ is a function of $\Lambda_i$, so $S|_{Z^i=z,B^i=1}$ is the average of $S|_{\Lambda_i=\lambda,B^i=1}$ over $\lambda\sim\Lambda_i|_{Z^i=z,B^i=1}$. By convexity of $D$ (\cref{fact:basic}(d)) and \cref{clm:forced},
\[ \E_{z\sim Z^i|_{B^i=1}}\left[D\big(S|_{Z^i=z,B^i=1}\,\big\|\,\cU_i\big)\right]\;\le\;\E_{\lambda\sim\Lambda_i|_{B^i=1}}\left[D\big(S|_{\Lambda_i=\lambda,B^i=1}\,\big\|\,\cU_i\big)\right]\;=\;\E_{\lambda\sim\Lambda^+_i|_{\Gamma_i}}\left[D\big(S|_{\Lambda^+_i=\lambda}\,\big\|\,\cU_i\big)\right], \]
where the last step also uses that $\Gamma_i$ is determined by $\Lambda^+_i$. Since $\Pr[\Gamma_i]=\rho_i/p^K\ge1/64$, the right side is at most $64\,\E_{\lambda\sim\Lambda^+_i}\left[D(S|_{\Lambda^+_i=\lambda}\,\|\,\cU_i)\right]$, which is $64\,I(S;\Lambda^+_i)$ by \cref{fact:kl-mi}, since $S$ is distributed as $\cU_i$.
\end{proof}

\noindent To sum \cref{lem:one-epoch} over the epochs, we describe all the transcripts of the earlier queries with a forced sample at once. For a query $q$, an epoch $i\in\cI$ and a set $F\subseteq C_i$, let $A^i_q(F)$ be Alice's transcript of $q$ when the sample is $\Csam\cup F$, ignoring the abort.

\begin{claim}[Few forced transcripts]\label{clm:forced-transcripts}
Fix the input, $R$, a query $q$ and an epoch $i\in\cI$. As $F$ ranges over the subsets of $C_i$ with $\abs F\le K$, the transcript $A^i_q(F)$ takes at most $(9t_q)^K$ values. Moreover, given the list of these values, $U$, $R$ and such a set $F$, one can determine $A^i_q(F)$.
\end{claim}
\begin{proof}
For $F$, let $\mathrm{pos}(F)$ be the set of positions at which the run of $A^i_q(F)$ probes, for the first time, a cell of $F\setminus\Csam$; so $\abs{\mathrm{pos}(F)}\le\abs F\le K$. Suppose that $A^i_q(F)\ne A^i_q(F')$, and let $r$ be the first position at which the two runs read different contents. At position $r$, both runs probe the same cell $a$, which is answered differently in the two runs; so $a$ lies in exactly one of $F\setminus\Csam$ and $F'\setminus\Csam$, say in $F$, and neither run probed $a$ before position $r$. Hence $r\in\mathrm{pos}(F)$, while $r\notin\mathrm{pos}(F')$, since $a\notin F'$. So $A^i_q(F)$ is a function of $\mathrm{pos}(F)$, which takes at most $\sum_{k\le K}(8t_q)^k\le(9t_q)^K$ values.

For the second part, call a transcript \emph{consistent with $F$} if each of its probes to a cell of $C_i\setminus\Csam$ reads the final content of the cell if the cell lies in $F$, and its content in $M_{>i}$ otherwise. Using $U$ and $R$, one can check consistency, and $A^i_q(F)$ is consistent with $F$. If a listed transcript differs from $A^i_q(F)$, then at the first position where the two runs read different contents, they probe the same cell $a$ of $C_i\setminus\Csam$, and exactly one of them reads the content prescribed by $F$, namely $A^i_q(F)$. So $A^i_q(F)$ is the only listed transcript consistent with $F$.
\end{proof}

\noindent We collect these values, for all the earlier queries and all the epochs, in a single random variable. Let
\[
 W:=\big(W_{j,i}\big)_{j<Q,\ i\in\cI},\qquad\text{where}\qquad
 W_{j,i}:=\big\{A^i_{\sigma(j)}(F)\ :\ F\subseteq C_i,\ \abs F\le K\big\}.
\]
So $W_{j,i}$ is the set of the transcripts of the earlier query $\sigma(j)$ in epoch $i$, over all ways to force at most $K$ cells of $C_i$ into the sample. By \cref{clm:forced-transcripts}, it has at most $(9t_q)^K$ elements, each of at most $17t_qw$ bits (\cref{clm:step1}(c)). We write $W_{j,i}$ as the list of its elements in lexicographic order, padded to $17(9t_q)^Kt_qw$ bits, so by \eqref{eq:pK},
\begin{equation}\label{eq:W}
\abs W\;\le\;17m'\abs{\cI}(9t_q)^Kt_qw\;\le\;n^{19/20}.
\end{equation}
The set $W_{j,i}$ is a function of $(\vS,X,R)$ and $\sigma(j)$: it ranges over all such $F$, and does not mark the actual forced set $F^i_Q$. So $W$ is a function of $(\vS,X,R,Q,\sigma(<Q))$, and once $Q$ and $\sigma(<Q)$ are fixed, it does not depend on $\sigma(Q)$. This is why $W$, although long, reveals little about the current query set (\cref{lem:direct-sum}). Let
\[ \Lambda':=\big(Q,\,\sigma,\,S_{\sigma(<Q)},\,X,\,U,\,R,\,W,\,\Atrue_Q\big). \]

\begin{claim}[One description of all forced runs]\label{clm:Lambda-prime}
$\Lambda'$ determines $\Lambda^+_i$ for every $i\in\cI$.
\end{claim}
\begin{proof}
Fix $i\in\cI$, and recall that
\[ \Lambda^+_i=\big(Q,\,\sigma,\,S_{\sigma(<Q)},\,X,\,U,\,R^{+i},\,\Atrue_Q,\,A^{+i}_{\sigma(<Q)}\big), \]
where $A^{+i}_{\sigma(<Q)}$ denotes the transcripts of the earlier queries $\sigma(1),\dots,\sigma(Q-1)$ in $G_i$ with the sample of $R^{+i}$. The parts $Q$, $\sigma$, $S_{\sigma(<Q)}$, $X$, $U$ and $\Atrue_Q$ are parts of $\Lambda'$. We determine the remaining two parts from $\Lambda'$ in four steps.
\begin{enumerate}[leftmargin=0pt, itemindent=*, label=(\roman*), itemsep=0pt, topsep=4pt]
  \item \emph{The forced set.} The record $U$ determines $C_i$, and $\Atrue_Q$ lists the cells that the true run probes. So $(\Atrue_Q,U)$ determines $F^i_Q$. Let $F:=F^i_Q$ if $\abs{F^i_Q}\le K$, and $F:=\emptyset$ otherwise; in both cases $F\subseteq C_i$ and $\abs F\le K$.
  \item \emph{The forced coins.} By definition, $R^{+i}$ is $R$ with $R_a$ set to $1$ for every $a\in F$. So $(R,F)$ determines $R^{+i}$.
  \item \emph{The forced sample.} The sample of $R^{+i}$ is $\{a\in C_i:R^{+i}_a=1\}=\Csam\cup F$, which is determined by $(U,R,F)$, and it aborts if and only if it has more than $2pt_us_i$ cells.
  \item \emph{The earlier transcripts.} If the forced sample aborts, then every transcript in $A^{+i}_{\sigma(<Q)}$ is $\bot$. Otherwise, for $j<Q$, the transcript of $\sigma(j)$ with the sample $\Csam\cup F$ is $A^i_{\sigma(j)}(F)$, by the definition of $A^i_q(F)$. Since $F\subseteq C_i$ and $\abs F\le K$, this transcript is an element of $W_{j,i}$, and by the second part of \cref{clm:forced-transcripts}, it is determined by $W_{j,i}$, $U$, $R$ and $F$.
\end{enumerate}
In these steps, $W$ is used only through the sets $W_{j,i}$, which do not mark $F$; the set $F$ comes from $(\Atrue_Q,U)$ alone.
\end{proof}

\noindent We can now sum the information over the epochs.

\begin{lemma}[Direct sum over epochs]\label{lem:direct-sum}
\[ \sum_{i\in\cI}I\big(S^{(i)}_{\sigma(Q)};\Lambda^+_i\big)\;\le\;18t_qw. \]
\end{lemma}
\begin{proof}
By \cref{clm:Lambda-prime} and \cref{fact:basic}(c),
\[ I\big(S^{(i)}_{\sigma(Q)};\Lambda^+_i\big)\;\le\;I\big(S^{(i)}_{\sigma(Q)};\Lambda'\big)\qquad\text{for every }i\in\cI, \]
and the right-hand argument $\Lambda'$ of the mutual information no longer depends on $i$.

So we can apply a direct sum over the epochs. The parts $S^{(1)}_{\sigma(Q)},\dots,S^{(\ell)}_{\sigma(Q)}$ of the current query set are independent, so by \cref{fact:chain-indep},
\[ \sum_{i\in\cI}I\big(S^{(i)}_{\sigma(Q)};\Lambda^+_i\big)\;\le\;\sum_{i\in\cI}I\big(S^{(i)}_{\sigma(Q)};\Lambda'\big)\;\le\;I\big(S_{\sigma(Q)};\Lambda'\big). \]
We now separate the transcript of the current query. Since $S_{\sigma(Q)}$ is independent of $(Q,\sigma,S_{\sigma(<Q)},X,R)$, and $\Atrue_Q$ has at most $17t_qw$ bits, the chain rule gives
\[ I\big(S_{\sigma(Q)};\Lambda'\big)\;\le\;I\big(S_{\sigma(Q)};U,W\bigm|Q,\sigma,S_{\sigma(<Q)},X,R\big)+17t_qw. \]
Finally, we dilute the information of $(U,W)$ over the unused query sets. Fix $Q$ and $\sigma(<Q)$; conditioning on $\sigma(>Q)$ does not change the information, since $\sigma(>Q)$ is independent of everything else given $\sigma(\le Q)$. The index $\sigma(Q)$ is uniform among the at least $m/2$ indices $r\notin\sigma(<Q)$, and independent of $(\vS,X,R)$, whereas $(U,W)$ does not depend on it. The sets $S_r$ with $r\notin\sigma(<Q)$ are independent given $(S_{\sigma(<Q)},X,R)$. So by \cref{fact:chain-indep}, the information on the right side is at most
\[ \frac2m\sum_{r\notin\sigma(<Q)}I\big(S_r;U,W\bigm|S_{\sigma(<Q)},X,R\big)\;\le\;\frac{2(\abs U+\abs W)}m\;\le\;t_qw, \]
by the bound $\abs U\le n^{3/10}$ of \cref{clm:step1}(c) and the bound $\abs W\le n^{19/20}$ of \eqref{eq:W}.
\end{proof}

\noindent Combining \cref{lem:one-epoch,lem:direct-sum}, we can choose the epoch.

\begin{lemma}[The small information epoch]\label{lem:S-side}
There is an epoch $i\in\cI$ with the following three properties.
\begin{enumerate}[leftmargin=0pt, itemindent=*, label=(\alph*)]
  \item \emph{(Acceptance.)} $\rho_i\ge p^K/64$, where $\rho_i=\Pr[B^i=1]$ is over the input, $(\sigma,Q)$, $R$ and $\theta$.
  \item \emph{(Intersection.)} $\E\left[J_i\mathbf1_{\mathsf D}\right]\le8\delta/\ell$. Here, as in \cref{sec:dist}, $J_i=\abs{S^{(i)}_{\sigma(Q)}\cap X^{(i)}}$, $\mathsf D$ is the event that the data structure answers ``disjoint'' on the query $\sigma(Q)$, and the expectation is over the input and $(\sigma,Q)$; the data structure is deterministic, and $\sigma(Q)$ is uniform in $[m]$ and independent of the input, as in \eqref{eq:det}.
  \item \emph{(Deficit.)} With probability at least $7/8$ over $z\sim Z^i|_{B^i=1}$,
  \[ D\big(S^{(i)}_{\sigma(Q)}|_{Z^i=z,\,B^i=1}\,\big\|\,\cU_i\big)\;\le\;d_0:=\frac{2^{15}t_qw}{\abs{\cI}}. \]
\end{enumerate}
\end{lemma}
\begin{proof}
We discard three sets of epochs of $\cI$ and show that some epoch remains.

First, recall that $\tau_i$ is the expected number of probes of the query into $C_i$, over the input and the query, and that $\sum_i\tau_i\le t_q$. So fewer than $\abs{\cI}/3$ epochs $i\in\cI$ have $\tau_i>3t_q/\abs{\cI}$. Let $\cI_1$ be the set of the other epochs of $\cI$. Every $i\in\cI_1$ satisfies (a), by \cref{clm:step1}(d).

Second, for $i\in\cI_1$, let
\[ \Delta_i:=\E_{z\sim Z^i|_{B^i=1}}\left[D\big(S^{(i)}_{\sigma(Q)}|_{Z^i=z,\,B^i=1}\,\big\|\,\cU_i\big)\right]. \]
Since $\rho_i\ge p^K/64$, \cref{lem:one-epoch} gives $\Delta_i\le64\,I(S^{(i)}_{\sigma(Q)};\Lambda^+_i)$. Mutual information is nonnegative, so by \cref{lem:direct-sum},
\[ \sum_{i\in\cI_1}\Delta_i\;\le\;64\sum_{i\in\cI}I\big(S^{(i)}_{\sigma(Q)};\Lambda^+_i\big)\;\le\;64\cdot18\,t_qw\;\le\;2^{11}t_qw. \]
So fewer than $\abs{\cI}/2$ epochs $i\in\cI_1$ have $\Delta_i>2^{12}t_qw/\abs{\cI}$.

Third, by \eqref{eq:det}, $\sum_{i\in\cI}\E\left[J_i\mathbf1_{\mathsf D}\right]\le\delta\abs{\cI}/\ell$, so at most $\abs{\cI}/8$ epochs $i\in\cI$ violate (b).

Altogether, fewer than $\abs{\cI}/3+\abs{\cI}/2+\abs{\cI}/8<\abs{\cI}$ epochs are discarded. So there is an epoch $i\in\cI_1$ with $\Delta_i\le2^{12}t_qw/\abs{\cI}$ that satisfies (b); it satisfies (a) since $i\in\cI_1$. For this epoch, by Markov's inequality over $z\sim Z^i|_{B^i=1}$, the divergence in (c) exceeds $8\Delta_i$ with probability at most $1/8$, and $8\Delta_i\le2^{15}t_qw/\abs{\cI}=d_0$.
\end{proof}

\subsubsection{Small correlation between the query set and the update set}\label{sec:corr}

Next, we show that on accepted runs, the current query set and the update set are nearly independent. Merlin's message $U$ is long, but it is shared by the $m'$ simulated queries, so it reveals little about the current query set. This is by now a standard argument, starting from~\cite{ko_adaptive_2020}.

\begin{lemma}[Correlation on accepted runs]\label{lem:corr}
For every $i\in\cI$ with $\rho_i>0$,
\[ \E_{z\sim Z^i|_{B^i=1}}\left[I\big(S^{(i)}_{\sigma(Q)};X^{(i)}\bigm|Z^i=z,\,B^i=1\big)\right]\;\le\;\frac{\abs U}{m'\rho_i}. \]
\end{lemma}
\begin{proof}
We first bound the correlation before conditioning on acceptance. The variable $Z^i$ is a function of $(\vS,X,R,Q,\sigma(\le Q))$, and given $(Q,\sigma(\le Q))$, the rest of $\sigma$ is independent of $(\vS,X,R)$. So conditioning also on the rest of $\sigma$ does not change the information:
\[ I\big(S_{\sigma(Q)};X^{(i)},U\bigm|Z^i\big)\;=\;I\big(S_{\sigma(Q)};X^{(i)},U\bigm|Z^i,\sigma\big)\;=\;\E_{s\sim\sigma}\Big[I\big(S_{\sigma(Q)};X^{(i)},U\bigm|Z^i,\,\sigma=s\big)\Big]. \]
Fix an injection $s$. Since $Q$ is uniform and independent of $(\sigma,\vS,X,R)$, the identity below holds with the conditioning on $\sigma=s$ on both sides:
\[ I\big(S_{\sigma(Q)};X^{(i)},U\bigm|Z^i,\,\sigma=s\big)\;=\;\frac1{m'}\sum_{j\in[m']}I\big(S_{s(j)};X^{(i)},U\bigm|\Phi^i,S_{s(<j)},A^i_{s(\le j)},\,\sigma=s\big). \]
Since $\sigma$ is independent of $(\vS,X,R)$, the condition $\sigma=s$ does not change the joint distribution of $(\vS,X,R)$. By the chain rule applied to the sequence $A^i_{s(1)},S_{s(1)},\dots,A^i_{s(m')},S_{s(m')}$, the sum is at most the information that this sequence carries about $(X^{(i)},U)$ given $\Phi^i$. For the fixed $s$, the sequence is a function of $(\vS,\Phi^i)$, so by \cref{fact:basic}(c) the sum is at most $I(\vS;X^{(i)},U|\Phi^i)$. Since $\Phi^i=(X^{(\ne i)},\Psi^i)$, $\Psi^i$ is a function of $(U,R)$, and $\vS$ is independent of $(X,R)$,
\[ I\big(\vS;X^{(i)},U\bigm|X^{(\ne i)},\Psi^i\big)\;\le\;I\big(\vS;X^{(i)},U,R\bigm|X^{(\ne i)}\big)\;=\;I\big(\vS;U\bigm|X,R\big)\;\le\;\abs U. \]
So $I(S_{\sigma(Q)};X^{(i)},U|Z^i,\sigma=s)\le\abs U/m'$ for every $s$, and averaging over $s\sim\sigma$ gives $I(S_{\sigma(Q)};X^{(i)},U|Z^i)\le\abs U/m'$.

Next, we condition on acceptance. By \cref{clm:step1}(b), $B^i$ is a function of $(Z^i,U,\theta)$, and $\theta$ is independent of everything else. So by \cref{fact:basic}(c) and the chain rule,
\[ I\big(S^{(i)}_{\sigma(Q)};X^{(i)}\bigm|Z^i,B^i\big)\;\le\;I\big(S_{\sigma(Q)};X^{(i)},U,B^i\bigm|Z^i\big)\;=\;I\big(S_{\sigma(Q)};X^{(i)},U\bigm|Z^i\big)\;\le\;\frac{\abs U}{m'}. \]
The left side is at least $\rho_i$ times the expectation in the lemma, since mutual information is nonnegative.
\end{proof}

\subsubsection{Small intersection and the good transcripts}\label{sec:near-rect}

We now bound the expected intersection on accepted runs and combine it with \cref{lem:S-side,lem:corr}. From now on, we fix the epoch $i$ of \cref{lem:S-side} and write $S:=S^{(i)}_{\sigma(Q)}$; the query in the definitions of $J_i$ and $\mathsf D$ is the current query $\sigma(Q)$. For $z$ in the support of $Z^i|_{B^i=1}$, let $\mu_z$ be the distribution of $(S,X^{(i)})$ given $Z^i=z$ and $B^i=1$, and let $\mu^S_z$ and $\mu^X_z$ be its marginals.

On accepted runs, the two sets have few common elements in expectation. Indeed, fix the input and $(\sigma,Q)$. By \cref{clm:step1}(a), Bob accepts only if the data structure answers ``disjoint'' on $\sigma(Q)$, and then with probability at most $p^K$ over $R$ and $\theta$. Hence $\E\left[J_i\mathbf1_{B^i=1}\right]\le p^K\E\left[J_i\mathbf1_{\mathsf D}\right]\le8\delta p^K/\ell$, and since $\rho_i\ge p^K/64$,
\begin{equation}\label{eq:accepted-weighted-error}
\E\left[\abs{S\cap X^{(i)}}\bigm|B^i=1\right]\;\le\;\frac{2^9\delta}\ell.
\end{equation}
Let $\cZ$ be the set of such $z$ with
\[ D(\mu^S_z\,\|\,\cU_i)\le d_0,\qquad I_{\mu_z}\big(S;X^{(i)}\big)\le n^{-1/2},\qquad\E_{\mu_z}\left[\abs{S\cap X^{(i)}}\right]\le\frac{2^{12}\delta}\ell. \]
We call the transcripts in $\cZ$ \emph{good}.

\begin{lemma}[Step 2]\label{lem:step2}
$\Pr[Z^i\in\cZ\,|\,B^i=1]\ge1/2$.
\end{lemma}
\begin{proof}
Over $z\sim Z^i|_{B^i=1}$, the bound on the deficit fails with probability at most $1/8$ by the choice of $i$. Since $\abs U\le n^{3/10}$, $m'=n^{9/10}$ and $\rho_i\ge p^K/64\ge n^{-1/50}$ by \eqref{eq:pK}, \cref{lem:corr} and Markov's inequality show that the bound on the correlation fails with probability at most $1/8$. By \eqref{eq:accepted-weighted-error} and Markov's inequality, the bound on the expected intersection fails with probability at most $1/8$.
\end{proof}

\subsubsection{Step 3: the product distribution}\label{sec:step3}

Finally, as in \cite{ko_omega_2026,ko_unconditional_2026}, we replace $\mu_z$ by the product of its two marginals. By Pinsker's inequality, this moves little mass, so the expected intersection remains small.

\begin{lemma}[Step 3]\label{lem:step3}
For every $z\in\cZ$, $\norm{\mu_z-\mu^S_z\otimes\mu^X_z}_{TV}\le n^{-1/4}$, and
\[ \E_{(S,X)\sim\mu^S_z\otimes\mu^X_z}\left[\abs{S\cap X}\right]\;\le\;\frac{2^{13}\delta}\ell. \]
\end{lemma}
\begin{proof}
The first bound is \cref{fact:pinsker}, since $I_{\mu_z}(S;X^{(i)})\le n^{-1/2}$. The intersection has at most $\ell$ elements, so moving to the product changes its expectation by at most $\ell n^{-1/4}\le2^{12}\delta/\ell$.
\end{proof}

\subsection{Step 4: a covering argument}\label{sec:step4}

For every $z\in\cZ$, Steps 2 and 3 give a query side $\mu_z^S$ of deficit at most $d_0$ and an update side $\mu_z^X$ such that independent sets $S\sim\mu_z^S$ and $X\sim\mu_z^X$ have at most $2^{13}\delta/\ell$ common elements in expectation. The counterexample in Obstacle~3 of \cref{sec:techniques} shows why these properties alone do not contradict each other. To obtain a contradiction, we use all the transcripts that share Bob's message, not just one. \cref{sec:idea} explains the covering argument and its relation to \Patrascu's LSD proof; \cref{sec:region,sec:tail,sec:cover,sec:actual} give the details.

\paragraph{Notation.}
Throughout this subsection, $\Omega:=\Omega_i$, so that $\abs\Omega=\ell^2s_i$, and $X$ denotes a subset of $\Omega$; the update set of epoch $i$ is always written $X^{(i)}$. A \emph{histogram} is a function $f:\Omega\to[0,\infty)$. We call $f(y)$ its \emph{height} at $y$, $f(X):=\sum_{y\in X}f(y)$ its \emph{mass} on $X$, and $\norm f_1:=f(\Omega)$ its total mass. We write $X'$ for a uniformly random set of $s_i$ elements of $\Omega$. It contains every element with probability $s_i/\abs\Omega=1/\ell^2$, so for every fixed histogram $f$,
\[ \E_{X'}\left[f(X')\right]=\frac{\norm f_1}{\ell^2}. \]
We say that a set $X$ \emph{under-samples} $f$ if $f(X)\le\norm f_1/(2\ell^2)$, that is, if the mass of $f$ on $X$ is at most half of its expected mass on $X'$. For a set $P\subseteq\Omega$, the \emph{part of $f$ outside $P$} is the histogram that equals $f$ outside $P$ and $0$ on $P$. Finally, let
\[ h:=\frac{2n^{1/100}}{\abs\Omega}. \]
This is a threshold on heights: $h/2$ is $n^{1/100}$ times the height $1/\abs\Omega$ of the uniform distribution on $\Omega$, the light part of a query histogram has heights at most $h/2$ (\cref{sec:region}), and the tail bound applies to histograms with heights at most $h$ (\cref{sec:tail}).

\subsubsection{The high-level idea}\label{sec:idea}

In brief, the argument is as follows. For a good accepted transcript $z\in\cZ$, the update set contains few of the elements that the query set is likely to contain, on average weighted by how likely they are. A bound on the length of the short component $\Psi^i$ of Bob's message alone cannot rule out that this happens for one query. But the message is the same for all the candidate transcripts with the same prefix, which consists of Bob's message and the earlier queries. The message can achieve this for many candidates only if their query sets are likely to have many elements in one small set. A uniformly random query set rarely has many elements in a small set. We now explain this with two pictures and without proofs; the proofs are in \cref{sec:region,sec:tail,sec:cover,sec:actual}.

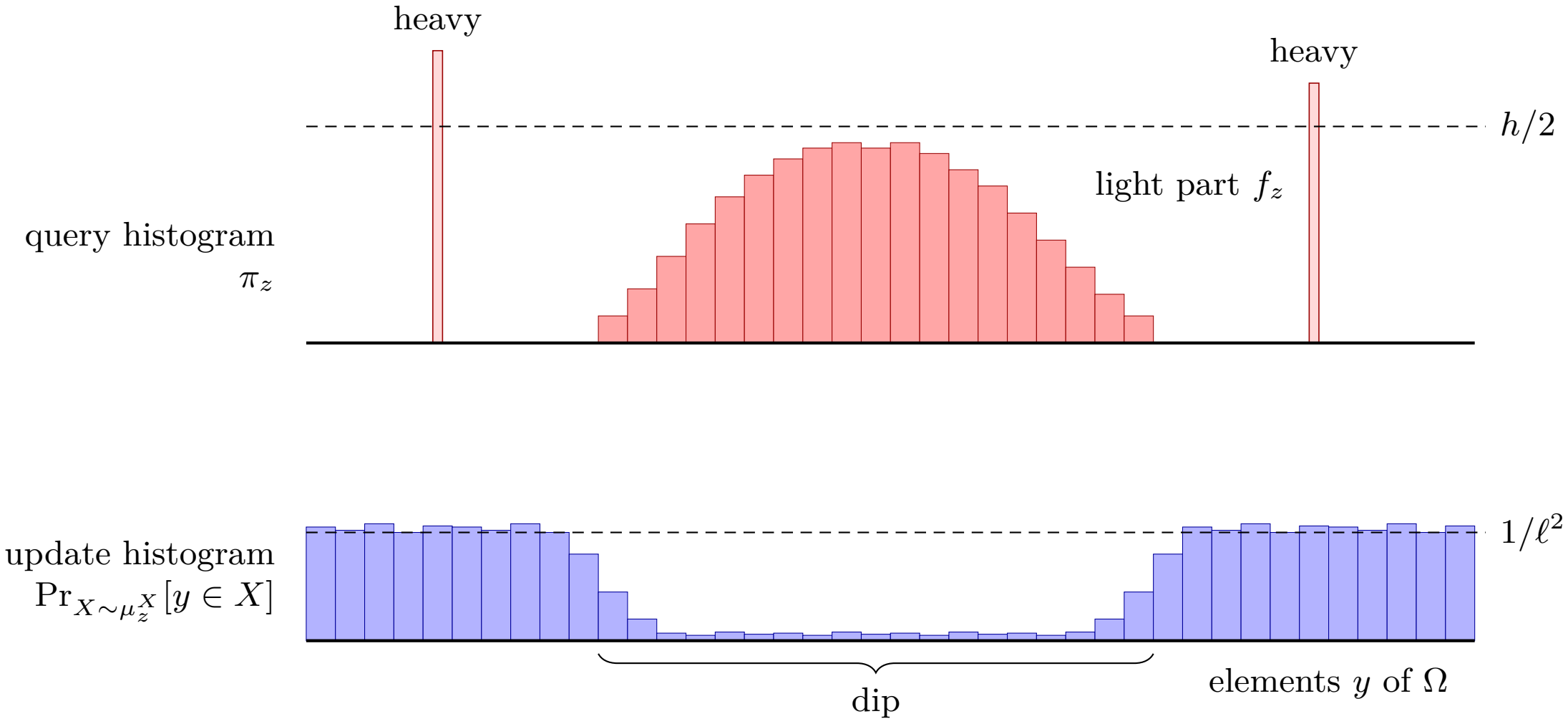
\begin{figure}[!ht]
\centering
\begin{tikzpicture}[x=1cm,y=1cm,font=\footnotesize]
  \filldraw[fill=red!35,draw=red!60!black,line width=0.2pt] (2.7,2.75) rectangle (2.97,3);
  \filldraw[fill=red!35,draw=red!60!black,line width=0.2pt] (2.97,2.75) rectangle (3.24,3.25);
  \filldraw[fill=red!35,draw=red!60!black,line width=0.2pt] (3.24,2.75) rectangle (3.51,3.55);
  \filldraw[fill=red!35,draw=red!60!black,line width=0.2pt] (3.51,2.75) rectangle (3.78,3.85);
  \filldraw[fill=red!35,draw=red!60!black,line width=0.2pt] (3.78,2.75) rectangle (4.05,4.1);
  \filldraw[fill=red!35,draw=red!60!black,line width=0.2pt] (4.05,2.75) rectangle (4.32,4.3);
  \filldraw[fill=red!35,draw=red!60!black,line width=0.2pt] (4.32,2.75) rectangle (4.59,4.45);
  \filldraw[fill=red!35,draw=red!60!black,line width=0.2pt] (4.59,2.75) rectangle (4.86,4.55);
  \filldraw[fill=red!35,draw=red!60!black,line width=0.2pt] (4.86,2.75) rectangle (5.13,4.6);
  \filldraw[fill=red!35,draw=red!60!black,line width=0.2pt] (5.13,2.75) rectangle (5.4,4.55);
  \filldraw[fill=red!35,draw=red!60!black,line width=0.2pt] (5.4,2.75) rectangle (5.67,4.6);
  \filldraw[fill=red!35,draw=red!60!black,line width=0.2pt] (5.67,2.75) rectangle (5.94,4.5);
  \filldraw[fill=red!35,draw=red!60!black,line width=0.2pt] (5.94,2.75) rectangle (6.21,4.35);
  \filldraw[fill=red!35,draw=red!60!black,line width=0.2pt] (6.21,2.75) rectangle (6.48,4.2);
  \filldraw[fill=red!35,draw=red!60!black,line width=0.2pt] (6.48,2.75) rectangle (6.75,3.95);
  \filldraw[fill=red!35,draw=red!60!black,line width=0.2pt] (6.75,2.75) rectangle (7.02,3.7);
  \filldraw[fill=red!35,draw=red!60!black,line width=0.2pt] (7.02,2.75) rectangle (7.29,3.45);
  \filldraw[fill=red!35,draw=red!60!black,line width=0.2pt] (7.29,2.75) rectangle (7.56,3.2);
  \filldraw[fill=red!35,draw=red!60!black,line width=0.2pt] (7.56,2.75) rectangle (7.83,3);
  \filldraw[fill=red!15,draw=red!60!black,line width=0.3pt] (1.17,2.75) rectangle (1.26,5.45);
  \node[anchor=south] at (1.215,5.45) {heavy};
  \filldraw[fill=red!15,draw=red!60!black,line width=0.3pt] (9.27,2.75) rectangle (9.36,5.15);
  \node[anchor=south] at (9.315,5.15) {heavy};
  \draw[thick] (0,2.75) -- (10.8,2.75);
  \draw[densely dashed] (0,4.75) -- (10.9,4.75) node[right] {$h/2$};
  \node[anchor=east,align=right] at (-0.15,3.55) {query histogram\\$\pi_z$};
  \node[anchor=west] at (7.155,4.2) {light part $f_z$};
  \filldraw[fill=blue!30,draw=blue!60!black,line width=0.2pt] (0,0) rectangle (0.27,1.05);
  \filldraw[fill=blue!30,draw=blue!60!black,line width=0.2pt] (0.27,0) rectangle (0.54,1.02);
  \filldraw[fill=blue!30,draw=blue!60!black,line width=0.2pt] (0.54,0) rectangle (0.81,1.08);
  \filldraw[fill=blue!30,draw=blue!60!black,line width=0.2pt] (0.81,0) rectangle (1.08,1);
  \filldraw[fill=blue!30,draw=blue!60!black,line width=0.2pt] (1.08,0) rectangle (1.35,1.06);
  \filldraw[fill=blue!30,draw=blue!60!black,line width=0.2pt] (1.35,0) rectangle (1.62,1.05);
  \filldraw[fill=blue!30,draw=blue!60!black,line width=0.2pt] (1.62,0) rectangle (1.89,1.02);
  \filldraw[fill=blue!30,draw=blue!60!black,line width=0.2pt] (1.89,0) rectangle (2.16,1.08);
  \filldraw[fill=blue!30,draw=blue!60!black,line width=0.2pt] (2.16,0) rectangle (2.43,1);
  \filldraw[fill=blue!30,draw=blue!60!black,line width=0.2pt] (2.43,0) rectangle (2.7,0.8);
  \filldraw[fill=blue!30,draw=blue!60!black,line width=0.2pt] (2.7,0) rectangle (2.97,0.45);
  \filldraw[fill=blue!30,draw=blue!60!black,line width=0.2pt] (2.97,0) rectangle (3.24,0.2);
  \filldraw[fill=blue!30,draw=blue!60!black,line width=0.2pt] (3.24,0) rectangle (3.51,0.07);
  \filldraw[fill=blue!30,draw=blue!60!black,line width=0.2pt] (3.51,0) rectangle (3.78,0.05);
  \filldraw[fill=blue!30,draw=blue!60!black,line width=0.2pt] (3.78,0) rectangle (4.05,0.08);
  \filldraw[fill=blue!30,draw=blue!60!black,line width=0.2pt] (4.05,0) rectangle (4.32,0.06);
  \filldraw[fill=blue!30,draw=blue!60!black,line width=0.2pt] (4.32,0) rectangle (4.59,0.07);
  \filldraw[fill=blue!30,draw=blue!60!black,line width=0.2pt] (4.59,0) rectangle (4.86,0.05);
  \filldraw[fill=blue!30,draw=blue!60!black,line width=0.2pt] (4.86,0) rectangle (5.13,0.08);
  \filldraw[fill=blue!30,draw=blue!60!black,line width=0.2pt] (5.13,0) rectangle (5.4,0.06);
  \filldraw[fill=blue!30,draw=blue!60!black,line width=0.2pt] (5.4,0) rectangle (5.67,0.07);
  \filldraw[fill=blue!30,draw=blue!60!black,line width=0.2pt] (5.67,0) rectangle (5.94,0.05);
  \filldraw[fill=blue!30,draw=blue!60!black,line width=0.2pt] (5.94,0) rectangle (6.21,0.08);
  \filldraw[fill=blue!30,draw=blue!60!black,line width=0.2pt] (6.21,0) rectangle (6.48,0.06);
  \filldraw[fill=blue!30,draw=blue!60!black,line width=0.2pt] (6.48,0) rectangle (6.75,0.07);
  \filldraw[fill=blue!30,draw=blue!60!black,line width=0.2pt] (6.75,0) rectangle (7.02,0.05);
  \filldraw[fill=blue!30,draw=blue!60!black,line width=0.2pt] (7.02,0) rectangle (7.29,0.08);
  \filldraw[fill=blue!30,draw=blue!60!black,line width=0.2pt] (7.29,0) rectangle (7.56,0.2);
  \filldraw[fill=blue!30,draw=blue!60!black,line width=0.2pt] (7.56,0) rectangle (7.83,0.45);
  \filldraw[fill=blue!30,draw=blue!60!black,line width=0.2pt] (7.83,0) rectangle (8.1,0.8);
  \filldraw[fill=blue!30,draw=blue!60!black,line width=0.2pt] (8.1,0) rectangle (8.37,1.05);
  \filldraw[fill=blue!30,draw=blue!60!black,line width=0.2pt] (8.37,0) rectangle (8.64,1.02);
  \filldraw[fill=blue!30,draw=blue!60!black,line width=0.2pt] (8.64,0) rectangle (8.91,1.08);
  \filldraw[fill=blue!30,draw=blue!60!black,line width=0.2pt] (8.91,0) rectangle (9.18,1);
  \filldraw[fill=blue!30,draw=blue!60!black,line width=0.2pt] (9.18,0) rectangle (9.45,1.06);
  \filldraw[fill=blue!30,draw=blue!60!black,line width=0.2pt] (9.45,0) rectangle (9.72,1.05);
  \filldraw[fill=blue!30,draw=blue!60!black,line width=0.2pt] (9.72,0) rectangle (9.99,1.02);
  \filldraw[fill=blue!30,draw=blue!60!black,line width=0.2pt] (9.99,0) rectangle (10.26,1.08);
  \filldraw[fill=blue!30,draw=blue!60!black,line width=0.2pt] (10.26,0) rectangle (10.53,1);
  \filldraw[fill=blue!30,draw=blue!60!black,line width=0.2pt] (10.53,0) rectangle (10.8,1.06);
  \draw[thick] (0,0) -- (10.8,0);
  \draw[densely dashed] (0,1.0) -- (10.9,1.0) node[right] {$1/\ell^2$};
  \node[anchor=east,align=right] at (-0.15,0.55) {update histogram\\$\Pr_{X\sim\mu^X_z}[y\in X]$};
  \draw[decorate,decoration={brace,amplitude=5pt,mirror}] (2.7,-0.12) -- (7.83,-0.12) node[midway,below=5pt] {dip};
  \node[anchor=north] at (9.45,-0.12) {elements $y$ of $\Omega$};
\end{tikzpicture}
\caption{The two histograms of a transcript $z\in\cZ$ (schematic). Top: the query histogram. At most a quarter of its mass is on heavy elements, of height more than $h/2$ (\cref{lem:weight-truncation}); the rest is the light part $f_z$. Bottom: the update histogram. Its $\pi_z$-weighted average is far below $1/\ell^2$ (\cref{lem:step3}); this is the dip.}\label{fig:hist}
\end{figure}

\paragraph{What Steps 2 and 3 give: a dip (\cref{lem:step3}).}
Fix a transcript $z\in\cZ$. It has two histograms on $\Omega$ (\cref{fig:hist}).
\begin{itemize}[leftmargin=0pt, itemindent=*, itemsep=0pt, topsep=4pt]
  \item The \emph{query histogram} $\pi_z$ shows where the query set is. Its height $\pi_z(y):=\Pr_{S\sim\mu^S_z}[y\in S]/\ell$ is the probability that a uniformly random element of the query set $S\sim\mu^S_z$ equals $y$, so its total mass is $1$.
  \item The \emph{update histogram} shows where the update set is. Its height at $y$ is $\Pr_{X\sim\mu^X_z}[y\in X]$. If the update set were uniformly random, every height would be $1/\ell^2$.
\end{itemize}
By \cref{lem:step3}, independent sets $S\sim\mu^S_z$ and $X\sim\mu^X_z$ have very few common elements. In the picture, the update histogram is far below $1/\ell^2$ where the query histogram has its mass. We say that it has a \emph{dip} under the query histogram. The dip is a statement about the $\pi_z$-weighted average $\sum_y\pi_z(y)\Pr_{X\sim\mu^X_z}[y\in X]$ of the update histogram, not about each height. In terms of sets, the update set has much less of the mass of the query histogram than a uniformly random set $X'$ has (see \eqref{eq:f-small}):
\[ \E_{X\sim\mu^X_z}\left[\pi_z(X)\right]\;\le\;\frac{2^{13}\delta}{\ell^2},\qquad\text{whereas}\qquad\E_{X'}\left[\pi_z(X')\right]\;=\;\frac1{\ell^2}. \]

\paragraph{A uniformly random set has no dip (\cref{clm:tail}).}
If the heights of a histogram are small, a uniformly random set $X'$ rarely has much less than its expected mass of the histogram. Precisely, let $f$ be a histogram with heights at most $h$. By the tail bound (\cref{clm:tail}),
\[ \Pr_{X'}\big[X'\text{ under-samples }f\big]\;\le\;\exp\Big(-\frac{\norm f_1}{8\ell^2h}\Big). \]
We call $\norm f_1/(8\ell^2h)$ the \emph{exponent} of $f$. It is large if $f$ has a large mass and small heights, that is, if the mass of $f$ is spread over many elements.

\paragraph{\Patrascu's argument: one transcript of a standard two-party protocol.}
The randomized lower bound for LSD~\cite[Sections~6.3--6.4]{patrascu_unifying_2011} can be described with the same two histograms. There, Alice holds the small set, which corresponds to our query set, and Bob holds the large set, which corresponds to our update set. They run a standard two-party protocol: every message depends only on the input of its sender and on the earlier messages. So the pairs of inputs with a given transcript form a rectangle. For independent inputs, averaged over transcripts, each side loses at most as many bits of entropy as its player sends. If both players send few bits, some transcript therefore has small deficit on both sides. \Patrascu shows that such a transcript has no dip, although the error bound requires a dip. His argument is as follows.
\begin{enumerate}[leftmargin=0pt, itemindent=*, label=(\roman*), itemsep=0pt, topsep=4pt]
  \item Alice's side has small deficit. So a constant fraction of the mass of the query histogram is on \emph{light} elements, that is, on elements of small height. Let $f$ be the query histogram restricted to the light elements.
  \item A uniformly random set rarely under-samples $f$, by the tail bound. Bob's side has deficit much smaller than the exponent of $f$. So Bob's set also rarely under-samples $f$.
  \item Hence Bob's set has, in expectation, a constant fraction of the mass of the query histogram that a uniformly random set has. So there is no dip.
\end{enumerate}

\paragraph{Here: one transcript is not enough (\cref{lem:weight-truncation}, \cref{clm:step1}(c)).}
For $z\in\cZ$, Step~3 replaces $\mu_z$ by the product of its marginals, which is supported on a rectangle. But this is not the rectangle of a transcript of a standard two-party protocol: its two sides are the query set and the update set given an accepted transcript of the 2.5-round protocol. It has a dip, so the argument above must fail for it. It fails in (ii).
\begin{itemize}[leftmargin=0pt, itemindent=*, itemsep=0pt, topsep=4pt]
  \item \emph{(i) holds.} Let $f_z$ be the \emph{light part} of the query histogram, in which the heights larger than $h/2$ are replaced by $0$. Since the query side has small deficit, $f_z$ has mass at least $3/4$ (\cref{lem:weight-truncation}).
  \item \emph{(ii) fails.} The update side is conditioned on Bob's message. Apart from $X^{(\ne i)}$, which is independent of $X^{(i)}$, this message is $\Psi^i$, which has at most $9s_i/g$ bits (\cref{clm:step1}(c)). A message-length bound controls the information only on average over the messages: on average the update side has deficit at most about $9s_i/g$, but a particular rare message can reveal much more. The exponent of $f_z$ is at most $1/(8\ell^2h)=s_i/(16n^{1/100})$, which is smaller than $9s_i/g$, since $g\le n^{1/100}$. So a message-length bound alone cannot rule out that the update set under-samples $f_z$.
\end{itemize}
After conditioning on a message with more bits than the exponent of $f_z$, the tail bound no longer shows that under-sampling $f_z$ is unlikely. So Bob's message is long enough to produce a dip under one query histogram. The example of Obstacle~3 in \cref{sec:techniques} is of this kind: there the update set contains no element on which the query histogram has mass, and the deficit of the update side is even much smaller than $9s_i/g$.

\paragraph{What we use instead: all the queries share Bob's message.}
Our simulation guarantees one query-independent message for the whole batch: $(\sigma,Q)$ is public, and Bob computes his message without the current index. Ordinary two-party protocols can also send query-independent messages; what we use is that this one message is shared by all the simulated queries of the batch. The same property underlies cell sampling~\cite{panigrahy_lower_2010,larsen_cell_2012}, where one sample of cells is used for all the queries. In \Patrascu's setting, by contrast, every transcript is treated separately.

Fix the \emph{prefix} $v$ of the transcript, which consists of Bob's message and of the earlier queries with their query sets and transcripts, and fix a set $X\subseteq\Omega$. (We write $V$ for the prefix of the current transcript, defined formally in \cref{sec:cover}, and $v$ for its values.) All the good candidate transcripts $z=(v,q,\alpha)\in\cZ$ with this prefix contain the same message of Bob. Each of them has its own light part $f_z$, and we test each of these light parts against the same set $X$. A candidate need not be jointly realizable with $X$: the test only compares the histogram $f_z$ with $X$.

Consider the good candidate transcripts with prefix $v$ whose light parts are under-sampled by $X$. These are the relevant ones: conditioned on a good accepted transcript $z\in\cZ$, the dip and Markov's inequality show that, with probability at least $7/8$, the actual update set makes $z$ eligible (defined below), which implies that it under-samples $f_z$. There are two cases.
\begin{itemize}[leftmargin=0pt, itemindent=*, itemsep=0pt, topsep=4pt]
  \item \emph{These light parts lie on many different elements.} Then the sum of their clipped layers (the stack, defined below) is a histogram with a large mass, and $X$ under-samples it. Its exponent is larger than the upper bound on $|\Psi^i|$. After summing over possible prefixes, the probability that the realized cover (the set where the stack is high) is large is at most $1/n$ (\cref{lem:cover}(b)).
  \item \emph{These light parts lie mostly in one small set $P$.} Then, on an accepted run, the current query set is likely to have many elements in $P$. But, on average over $(V,X^{(i)})$ and before conditioning on acceptance, the current query set is nearly uniformly random given them, and a uniformly random set rarely has many elements in a small set (\cref{lem:accepted,lem:rarity}).
\end{itemize}
So the first case has small probability, and the second case contradicts the fact that the protocol accepts with probability $\rho_i$. The rest of this part makes the two cases precise.

\begin{figure}[!ht]
\centering
\begin{tikzpicture}[x=1cm,y=1cm,font=\footnotesize]
  \filldraw[fill=red!40,draw=black!60,line width=0.2pt] (1.62,0) rectangle (1.89,0.4);
  \filldraw[fill=red!40,draw=black!60,line width=0.2pt] (1.89,0) rectangle (2.16,0.7);
  \filldraw[fill=red!40,draw=black!60,line width=0.2pt] (2.16,0) rectangle (2.43,1);
  \filldraw[fill=red!40,draw=black!60,line width=0.2pt] (2.43,0) rectangle (2.7,1.2);
  \filldraw[fill=red!40,draw=black!60,line width=0.2pt] (2.7,0) rectangle (2.97,1.2);
  \filldraw[fill=red!40,draw=black!60,line width=0.2pt] (2.97,0) rectangle (3.24,1.2);
  \filldraw[fill=red!40,draw=black!60,line width=0.2pt] (3.24,0) rectangle (3.51,1.2);
  \filldraw[fill=red!40,draw=black!60,line width=0.2pt] (3.51,0) rectangle (3.78,1.2);
  \filldraw[fill=red!40,draw=black!60,line width=0.2pt] (3.78,0) rectangle (4.05,1);
  \filldraw[fill=red!40,draw=black!60,line width=0.2pt] (4.05,0) rectangle (4.32,0.7);
  \filldraw[fill=red!40,draw=black!60,line width=0.2pt] (4.32,0) rectangle (4.59,0.4);
  \filldraw[fill=red!40,draw=black!60,line width=0.2pt] (4.59,0) rectangle (4.86,0.2);
  \filldraw[fill=orange!55,draw=black!60,line width=0.2pt] (3.78,1) rectangle (4.05,1.5);
  \filldraw[fill=orange!55,draw=black!60,line width=0.2pt] (4.05,0.7) rectangle (4.32,1.5);
  \filldraw[fill=orange!55,draw=black!60,line width=0.2pt] (4.32,0.4) rectangle (4.59,1.3);
  \filldraw[fill=orange!55,draw=black!60,line width=0.2pt] (4.59,0.2) rectangle (4.86,1.2);
  \filldraw[fill=orange!55,draw=black!60,line width=0.2pt] (4.86,0) rectangle (5.13,1.2);
  \filldraw[fill=orange!55,draw=black!60,line width=0.2pt] (5.13,0) rectangle (5.4,1.2);
  \filldraw[fill=orange!55,draw=black!60,line width=0.2pt] (5.4,0) rectangle (5.67,1.2);
  \filldraw[fill=orange!55,draw=black!60,line width=0.2pt] (5.67,0) rectangle (5.94,1.2);
  \filldraw[fill=orange!55,draw=black!60,line width=0.2pt] (5.94,0) rectangle (6.21,1.2);
  \filldraw[fill=orange!55,draw=black!60,line width=0.2pt] (6.21,0) rectangle (6.48,1.2);
  \filldraw[fill=orange!55,draw=black!60,line width=0.2pt] (6.48,0) rectangle (6.75,0.9);
  \filldraw[fill=orange!55,draw=black!60,line width=0.2pt] (6.75,0) rectangle (7.02,0.6);
  \filldraw[fill=orange!55,draw=black!60,line width=0.2pt] (7.02,0) rectangle (7.29,0.3);
  \filldraw[fill=yellow!60,draw=black!60,line width=0.2pt] (6.48,0.9) rectangle (6.75,1.5);
  \filldraw[fill=yellow!60,draw=black!60,line width=0.2pt] (6.75,0.6) rectangle (7.02,1.4);
  \filldraw[fill=yellow!60,draw=black!60,line width=0.2pt] (7.02,0.3) rectangle (7.29,1.3);
  \filldraw[fill=yellow!60,draw=black!60,line width=0.2pt] (7.29,0) rectangle (7.56,1.2);
  \filldraw[fill=yellow!60,draw=black!60,line width=0.2pt] (7.56,0) rectangle (7.83,1.2);
  \filldraw[fill=yellow!60,draw=black!60,line width=0.2pt] (7.83,0) rectangle (8.1,1.2);
  \filldraw[fill=yellow!60,draw=black!60,line width=0.2pt] (8.1,0) rectangle (8.37,1.2);
  \filldraw[fill=yellow!60,draw=black!60,line width=0.2pt] (8.37,0) rectangle (8.64,1.2);
  \filldraw[fill=yellow!60,draw=black!60,line width=0.2pt] (8.64,0) rectangle (8.91,0.8);
  \filldraw[fill=yellow!60,draw=black!60,line width=0.2pt] (8.91,0) rectangle (9.18,0.5);
  \filldraw[fill=yellow!60,draw=black!60,line width=0.2pt] (9.18,0) rectangle (9.45,0.3);
  \draw[densely dashed,line width=0.5pt,orange!80!black] (2.99,1.23) rectangle (3.22,1.43);
  \draw[densely dashed,line width=0.5pt,orange!80!black] (3.26,1.23) rectangle (3.49,1.53);
  \draw[densely dashed,line width=0.5pt,orange!80!black] (3.53,1.23) rectangle (3.76,1.63);
  \draw[densely dashed,line width=0.5pt,yellow!55!black] (5.69,1.23) rectangle (5.92,1.43);
  \draw[densely dashed,line width=0.5pt,yellow!55!black] (5.96,1.23) rectangle (6.19,1.53);
  \draw[densely dashed,line width=0.5pt,yellow!55!black] (6.23,1.23) rectangle (6.46,1.68);
  \draw[thick] (0,0) -- (10.8,0);
  \draw[densely dashed] (0,1.2) -- (10.9,1.2) node[right] {$h/2$};
  \draw[densely dashed] (0,2.4) -- (10.9,2.4) node[right] {$h$};
  \fill[blue!70!black] (0.405,-0.12) circle (1.7pt);
  \fill[blue!70!black] (1.755,-0.12) circle (1.7pt);
  \fill[blue!70!black] (9.315,-0.12) circle (1.7pt);
  \fill[blue!70!black] (10.125,-0.12) circle (1.7pt);
  \fill[blue!70!black] (10.665,-0.12) circle (1.7pt);
  \draw[line width=2.2pt,green!45!black] (2.43,-0.32) -- (8.64,-0.32);
  \node[anchor=north,green!35!black] at (5.535,-0.36) {the cover $P$};
  \node[anchor=north,blue!70!black] at (9.855,-0.36) {elements of $X$};
  \node[anchor=east,align=right] at (-0.15,0.6) {the stack $F$};
  \filldraw[fill=red!40,draw=black!60,line width=0.2pt] (-2.05,2.15) rectangle (-1.77,2.35);
  \node[anchor=west] at (-1.75,2.25) {part of $f_{z_1}$};
  \filldraw[fill=orange!55,draw=black!60,line width=0.2pt] (-2.05,1.85) rectangle (-1.77,2.05);
  \node[anchor=west] at (-1.75,1.95) {part of $f_{z_2}$};
  \filldraw[fill=yellow!60,draw=black!60,line width=0.2pt] (-2.05,1.55) rectangle (-1.77,1.75);
  \node[anchor=west] at (-1.75,1.65) {part of $f_{z_3}$};
  \draw[densely dashed,line width=0.5pt,black!70] (-2.05,1.25) rectangle (-1.77,1.45);
  \node[anchor=west] at (-1.75,1.35) {not added};
\end{tikzpicture}
\caption{The stack and the cover for a fixed prefix $v$ and a fixed set $X$ (schematic). The dots are the elements of $X$. First the light part of $z_1$ is added. After that, $P$ is the set of the elements where the stack has height at least $h/2$, so of the light part of $z_2$ only the part outside $P$ is added; the part on $P$ (dashed) is not. The same happens for $z_3$. Each added part is under-sampled by $X$. The cover is the final set $P$.}\label{fig:cover}
\end{figure}
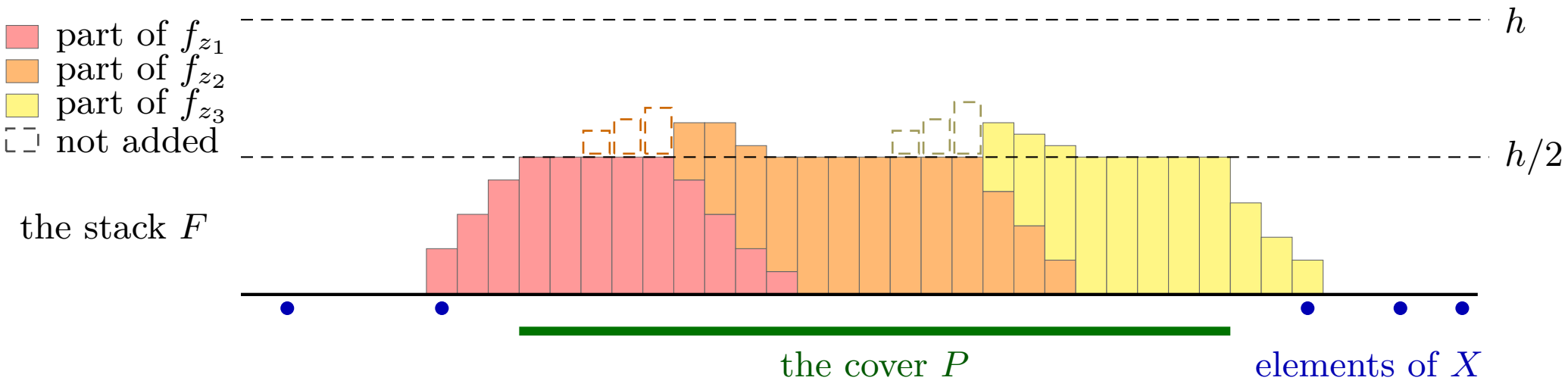

\paragraph{The stack and the cover (\cref{lem:cover}(a)).}
Fix $v$ and $X$. We build the stack as a sum of clipped layers, added on top of each other (\cref{fig:cover}). We maintain a histogram $F$, which is $0$ at the start, and the set $P$ of the elements where the current $F$ has height at least $h/2$. The tail bound needs heights at most $h$, so we never add mass on $P$. We repeat the following step as long as possible: take a good candidate transcript $z\in\cZ$ with prefix $v$ such that the part of $f_z$ outside $P$ has mass at least $1/4$ and is under-sampled by $X$, and add this part, a \emph{clipped layer}, to $F$. We call the final $F$ the \emph{stack} and the final $P$ the \emph{cover}. They have three properties; the first two are shown at the start of the proof of \cref{lem:cover}, and the third is \cref{lem:cover}(a).
\begin{itemize}[leftmargin=0pt, itemindent=*, itemsep=0pt, topsep=4pt]
  \item \emph{The stack has heights at most $h$.} A step adds at most $h/2$ to a height, and only to heights below $h/2$.
  \item \emph{The set $X$ under-samples the stack}, because it under-samples every part that is added.
  \item \emph{The cover $P$ satisfies $f_z(P)>1/2$, for every eligible good candidate $z\in\cZ$ with prefix $v$.} Here $z$ is \emph{eligible} for $X$ if $f_z(X)\le1/(8\ell^2)$, which is at most a sixth of the expected mass of $f_z$ on a uniformly random set. Indeed, if $f_z(P)\le1/2$, then the part of $f_z$ outside the cover would have mass at least $3/4-1/2=1/4$ and would be under-sampled by $X$. So one more step would be possible.
\end{itemize}

\paragraph{The cover is small (\cref{lem:cover}(b)).}
The stack has mass at least $h/2$ times the number of elements of the cover. So if the cover has at least $2^9\abs\Omega/g$ elements, then the exponent of the stack is at least $32s_i/g$. This gives the comparison that the argument uses:
\[ \underbrace{\frac{s_i}{16n^{1/100}}}_{\substack{\text{largest exponent}\\\text{of one light part}}}\quad<\quad\underbrace{\frac{9s_i}g}_{\substack{\text{upper bound}\\\text{on $|\Psi^i|$}}}\quad<\quad\underbrace{\frac{32s_i}g}_{\substack{\text{smallest exponent of a stack whose}\\\text{cover has $2^9\abs\Omega/g$ elements}}} \]
The first inequality is why (ii) fails for one transcript. The second inequality allows a union bound. A fixed stack whose cover has at least $2^9\abs\Omega/g$ elements is under-sampled by a uniformly random update set with probability at most $e^{-32s_i/g}$. Fix the set family $\vS$, $X^{(\ne i)}$, $\sigma$ and $Q$, as in the proof of \cref{lem:cover}(b). Then the prefix is determined by $\Psi^i$, so there are at most $2^{9s_i/g}$ possible prefixes. For each prefix, there are few possible stacks, because a stack is determined by the list of the transcripts that are used in the steps, and there are few steps, as every step adds mass at least $1/4$. The actual prefix depends on $X^{(i)}$, so it cannot be fixed first; instead, we sum the bound for a fixed prefix over all the possible prefixes. So, except with probability $1/n$, the update set $X^{(i)}$ under-samples no possible stack, of any possible prefix, with such a cover. But it always under-samples the stack of the actual prefix $V$. Hence the cover $P(V,X^{(i)})$ of the actual prefix and the actual update set has fewer than $2^9\abs\Omega/g$ elements, except with probability $1/n$.

In short, where \Patrascu compares the deficit of Bob's side with the exponent of one light part, we compare the number of bits of Bob's message with the exponent of the stack.

\paragraph{The contradiction (\cref{lem:accepted,lem:rarity}).}
Let $\mathcal E$ be the event that at least $\ell/4$ of the $\ell$ elements of the current query set in $\Omega$ lie in the cover $P(V,X^{(i)})$. We bound its probability from both sides.
\begin{itemize}[leftmargin=0pt, itemindent=*, itemsep=0pt, topsep=4pt]
  \item \emph{Lower bound.} Conditioned on a good accepted transcript $z\in\cZ$, the dip makes $z$ eligible for the update set with probability at least $7/8$. Then $f_z(P(v,X))>1/2$. For fixed $X$ for which $z$ is eligible, drawing $S\sim\mu_z^S$ gives $\E_{S\sim\mu_z^S}\left[\abs{S\cap P(v,X)}\right]>\ell/2$, so $S$ has at least $\ell/4$ elements in the cover with constant probability; the formal proof then transfers this event-probability bound from the product of the marginals to the actual joint distribution. Hence $\Pr[\mathcal E]\ge\rho_i/8$ (\cref{lem:accepted}).
  \item \emph{Upper bound.} The cover is a function of the prefix and the update set. These reveal little about the current query set: on average over $(V,X^{(i)})$, it is nearly uniformly random given them, and hence given the cover. A uniformly random query set has $\ell/4$ elements in a set of fewer than $2^9\abs\Omega/g$ elements with probability at most $(2^{11}e/g)^{\ell/4}$ (\cref{lem:rarity}).
\end{itemize}
The upper bound is much smaller than the lower bound, since $\rho_i\ge p^K/64$. This is the contradiction; the calculation is in \cref{sec:main}.

\subsubsection{The light part of the query histogram}\label{sec:region}

Fix $z\in\cZ$. Recall that $\pi_z(y)=\Pr_{S\sim\mu^S_z}[y\in S]/\ell$, so $\pi_z$ is the distribution of a uniformly random element of $S\sim\mu^S_z$. Call an element $y$ \emph{heavy} if $\pi_z(y)>h/2$. The \emph{light part} of $\pi_z$ is the histogram
\[ f_z(y):=\pi_z(y)\cdot\mathbf1\big[\pi_z(y)\le h/2\big]. \]
Since the query side has small deficit, the heavy elements have little mass.

\begin{lemma}[Truncation]\label{lem:weight-truncation}
For every $z\in\cZ$, $\norm{f_z}_1\ge3/4$.
\end{lemma}
\begin{proof}
The heavy elements have mass $1-\norm{f_z}_1$ in $\pi_z$. Since $\pi_z$ has total mass $1$, there are fewer than $2/h=n^{-1/100}\abs\Omega$ of them; we may assume that there is at least one. Let $S\sim\mu^S_z$ and $S'\sim\cU_i$, and let $j$ be uniform in $[\ell]$ and independent of them. Then $S[j]$, which determines $j$, is distributed as $\pi_z$, and $S'[j]$ is uniform in $\Omega$. By the chain rule for KL divergence (\cref{fact:kl-chain}),
\[ D\big(\pi_z\,\|\,\cU_\Omega\big)\;=\;\frac1\ell\sum_{j\in[\ell]}D\big(S[j]\,\|\,S'[j]\big)\;\le\;\frac{D(\mu^S_z\,\|\,\cU_i)}\ell\;\le\;\frac{d_0}\ell. \]
Applying \cref{fact:basic}(d) to the indicator that an element is heavy gives $(1-\norm{f_z}_1)\log(n^{1/100})-1\le d_0/\ell$. So $1-\norm{f_z}_1\le100(d_0/\ell+1)/\log n\le1/4$, since $d_0=O(t_qw/\ell)$, $t_q\le c\ell^2$ and $c$ is sufficiently small.
\end{proof}

\noindent On the update set, $f_z$ has little mass in expectation. Indeed, since $f_z\le\pi_z$, \cref{lem:step3} gives, for every $z\in\cZ$,
\begin{equation}\label{eq:f-small}
\E_{X\sim\mu^X_z}\left[f_z(X)\right]\;\le\;\sum_{y\in\Omega}\pi_z(y)\Pr_{X\sim\mu^X_z}[y\in X]\;\le\;\frac{2^{13}\delta}{\ell^2}\;\le\;\frac1{64\ell^2},
\end{equation}
whereas $\E_{X'}\left[f_z(X')\right]=\norm{f_z}_1/\ell^2\ge3/(4\ell^2)$ for the uniformly random set $X'$.

\subsubsection{The tail bound}\label{sec:tail}

The uniformly random set $X'$ rarely under-samples a fixed histogram with small heights.

\begin{claim}[Under-sampling is unlikely]\label{clm:tail}
For every fixed histogram $f$ with $f(y)\le h$ for every $y\in\Omega$,
\[ \Pr_{X'}\Big[f(X')\le\frac{\norm f_1}{2\ell^2}\Big]\;\le\;\exp\Big(-\frac{\norm f_1}{8\ell^2h}\Big). \]
\end{claim}
\begin{proof}
Let $a_y:=2^{-f(y)/h}\in[1/2,1]$, so that $\prod_{y\in X'}a_y=2^{-f(X')/h}$. By Maclaurin's inequality, which generalizes the AM-GM inequality, the average of $\prod_{y\in X}a_y$ over all the sets $X$ of $s_i$ elements is at most $(\sum_{y\in\Omega}a_y/\abs\Omega)^{s_i}$. Since $2^{-x}\le1-x/2$ for $x\in[0,1]$, we have $a_y\le1-f(y)/(2h)$. So, using $\abs\Omega=\ell^2s_i$,
\[ \E_{X'}\left[2^{-f(X')/h}\right]\;\le\;\Big(1-\frac{\norm f_1}{2h\abs\Omega}\Big)^{s_i}\;\le\;\exp\Big(-\frac{\norm f_1}{2\ell^2h}\Big). \]
By Markov's inequality, the probability in the claim is at most $2^{\norm f_1/(2\ell^2h)}\exp(-\norm f_1/(2\ell^2h))=\exp(-(1-\ln2)\norm f_1/(2\ell^2h))$, and $(1-\ln2)/2\ge1/8$.
\end{proof}

\subsubsection{The cover}\label{sec:cover}

We now construct the stack and the cover of \cref{sec:idea} formally. Let
\[ V:=\big(\Phi^i,Q,\sigma(<Q),S_{\sigma(<Q)},A^i_{\sigma(<Q)}\big) \]
be the \emph{prefix} of the current transcript, so that $Z^i=(V,\sigma(Q),A^i_{\sigma(Q)})$. For a value $v$ of $V$ and a set $X\subseteq\Omega$, a transcript $z=(v,q,\alpha)\in\cZ$ is \emph{eligible} for $X$ if $f_z(X)\le1/(8\ell^2)$.

\begin{lemma}[The cover]\label{lem:cover}
For every value $v$ of $V$ and every $X\subseteq\Omega$, there are a histogram $F_{v,X}$ with heights at most $h$ and the set
\[ P(v,X):=\big\{y\in\Omega:\ F_{v,X}(y)\ge h/2\big\} \]
with the following two properties.
\begin{enumerate}[leftmargin=0pt, itemindent=*, label=(\alph*)]
  \item For every $z=(v,q,\alpha)\in\cZ$ that is eligible for $X$, we have $f_z(P(v,X))>1/2$, and hence $\E_{S\sim\mu^S_z}\left[\abs{S\cap P(v,X)}\right]>\ell/2$.
  \item $\Pr\big[\abs{P(V,X^{(i)})}\ge2^9\abs\Omega/g\big]\le1/n$.
\end{enumerate}
\end{lemma}
\begin{proof}
Fix $v$ and $X$. Start with the histogram $F=0$, and throughout let $P:=\{y\in\Omega:F(y)\ge h/2\}$. As long as there is a transcript $z=(v,q,\alpha)\in\cZ$ such that the part $f'$ of $f_z$ outside $P$ satisfies
\begin{equation}\label{eq:add}
\norm{f'}_1\ge\frac14\qquad\text{and}\qquad f'(X)\le\frac{\norm{f'}_1}{2\ell^2},
\end{equation}
take the first such $z$ in a fixed order of the transcripts, and replace $F$ by $F+f'$. Outside $P$, the heights of $F$ are below $h/2$ and the heights of $f'$ are at most $h/2$, and $f'$ is $0$ on $P$. So $F$ always has heights at most $h$, and its mass is at most $h\abs\Omega$. Every step adds mass at least $1/4$, so there are at most $4h\abs\Omega=8n^{1/100}$ steps. Let $F_{v,X}$ be the final histogram; then $P(v,X)$ is the final set $P$. The histogram $F_{v,X}$ is the sum of the added parts, and $X$ under-samples each of them. So $X$ under-samples $F_{v,X}$:
\begin{equation}\label{eq:set-cover-under-sampled}
F_{v,X}(X)\;\le\;\frac{\norm{F_{v,X}}_1}{2\ell^2}.
\end{equation}

\smallskip\noindent\emph{Proof of (a).} Write $P:=P(v,X)$, and suppose that some eligible $z$ has $f_z(P)\le1/2$. Let $f'$ be the part of $f_z$ outside $P$. Then $\norm{f'}_1\ge3/4-1/2=1/4$ by \cref{lem:weight-truncation}, and $f'(X)\le f_z(X)\le1/(8\ell^2)\le\norm{f'}_1/(2\ell^2)$. So $z$ satisfies both conditions of \eqref{eq:add}, and the construction does not stop at $F_{v,X}$, a contradiction. Hence $f_z(P)>1/2$, and $\E_{S\sim\mu^S_z}\left[\abs{S\cap P}\right]=\ell\pi_z(P)\ge\ell f_z(P)>\ell/2$.

\smallskip\noindent\emph{Proof of (b).} First, fix $v$. For every $X$, the histogram $F_{v,X}$ is determined by the list of the transcripts $z=(v,q,\alpha)$ whose parts are added, in the order of the steps. There are at most $8n^{1/100}$ steps, $m$ queries $q$, and at most $2^{17t_qw}$ transcripts $\alpha$ of each query by \cref{clm:step1}(c). So the number of possible values of $F_{v,X}$ is at most
\[ 2\big(m2^{17t_qw}\big)^{8n^{1/100}}\;=\;2^{o(s_i/g)}, \]
since $s_i/g\ge n^{1/9}$, $t_qw=O(\log^3n)$ and $\log m=O(\log n)$. If $\abs{P(v,X)}\ge2^9\abs\Omega/g$, then $\norm{F_{v,X}}_1\ge(h/2)\abs{P(v,X)}\ge2^8h\abs\Omega/g$, and $X$ under-samples $F_{v,X}$ by \eqref{eq:set-cover-under-sampled}. For a fixed histogram $F$ with heights at most $h$ and $\norm F_1\ge2^8h\abs\Omega/g$, the uniformly random set $X'$ under-samples $F$ with probability at most $\exp(-\norm F_1/(8\ell^2h))\le e^{-32s_i/g}$ by \cref{clm:tail}. By a union bound over the possible values,
\begin{equation}\label{eq:single_v_bound}
\Pr_{X'}\big[\abs{P(v,X')}\ge2^9\abs\Omega/g\big]\;\le\;2^{o(s_i/g)}e^{-32s_i/g}.
\end{equation}

Now consider the protocol, and fix $\vS,X^{(\ne i)},\sigma,Q$. Then $X^{(i)}$ is still distributed as $X'$. Alice computes the transcripts of the earlier queries from $\vS$, $X^{(>i)}$, $\sigma$ and $\Psi^i$, so $V$ is determined by $\Psi^i$. Let $\mathcal V$ be its set of possible values under this conditioning; by \cref{clm:step1}(c), $|\mathcal V|\le2^{9s_i/g}$. The bound \eqref{eq:single_v_bound} holds uniformly for every fixed prefix. Hence a union bound gives
\begin{align*}
 &\Pr\big[\abs{P(V,X^{(i)})}\ge2^9\abs\Omega/g\bigm|\vS,X^{(\ne i)},\sigma,Q\big]\\
 &\quad\le\sum_{v\in\mathcal V}\Pr_{X'}\big[\abs{P(v,X')}\ge2^9\abs\Omega/g\big]\\
 &\quad\le2^{9s_i/g}\,2^{o(s_i/g)}e^{-32s_i/g}\le n^{-1}.
\end{align*}
Averaging over $\vS,X^{(\ne i)},\sigma,Q$ proves (b).
\end{proof}

\subsubsection{The current query}\label{sec:actual}

Let $\mathcal E$ be the event that $\abs{S\cap P(V,X^{(i)})}\ge\ell/4$, where $S=S^{(i)}_{\sigma(Q)}$. We derive a contradiction by bounding $\Pr[\mathcal E]$ from both sides. For the upper bound, a uniformly random query set rarely has $\ell/4$ elements in a small set, and, on average over $(V,X^{(i)})$, the current query set is nearly uniformly random given the prefix and the update set.

\begin{lemma}[The cover and a uniformly random query set]\label{lem:rarity}
\[ \Pr[\mathcal E]\;\le\;\Big(\frac{2^{11}e}g\Big)^{\ell/4}+\frac1n+\sqrt{\frac{|\Psi^i|+17m't_qw}m}. \]
\end{lemma}
\begin{proof}
First, let $S'\sim\cU_i$ be independent of everything else. Fix values $v$ of $V$ and $X$ of $X^{(i)}$ with $\abs{P(v,X)}<2^9\abs\Omega/g$. The $\ell$ elements of $S'$ are independent and uniform in their blocks, which have $\ell s_i$ elements each, so $S'$ has $\abs{P(v,X)}/(\ell s_i)<2^9\ell/g$ elements in $P(v,X)$ in expectation. By the Chernoff bound (\cref{fact:chernoff}), it has at least $\ell/4$ elements in $P(v,X)$ with probability at most $(2^{11}e/g)^{\ell/4}$. Together with \cref{lem:cover}(b),
\[ \Pr\big[\abs{S'\cap P(V,X^{(i)})}\ge\ell/4\big]\;\le\;\Big(\frac{2^{11}e}g\Big)^{\ell/4}+\frac1n. \]
Next, we compare $S$ with $S'$. Given $V=v$ and $X^{(i)}=X$, the probability of $\mathcal E$ exceeds the probability that $\abs{S'\cap P(v,X)}\ge\ell/4$ by at most $\norm{S|_{V=v,X^{(i)}=X}-\cU_i}_{TV}$. By Pinsker's inequality (\cref{fact:pinsker}), Jensen's inequality and \cref{fact:kl-mi}, since $S$ is distributed as $\cU_i$,
\[ \E_{(v,X)\sim(V,X^{(i)})}\left[\norm{S|_{V=v,X^{(i)}=X}-\cU_i}_{TV}\right]\;\le\;\sqrt{(\ln2/2)\,I\big(S;V,X^{(i)}\big)}. \]
It remains to show that $I(S;V,X^{(i)})\le2(|\Psi^i|+17m't_qw)/m$, which follows from the dilution in \cref{lem:direct-sum}. Let $Y:=(\Psi^i,A^i_{\sigma(<Q)})$. The prefix $V$ contains $\Phi^i=(X^{(\ne i)},\Psi^i)$, which $X^{(i)}$ alone does not determine, so we use the full update input $X_{\mathrm{all}}:=(X^{(i)},X^{(\ne i)})$. Then $(V,X^{(i)})$ is a function of $(Q,\sigma,S_{\sigma(<Q)},X_{\mathrm{all}},Y)$, and $S_{\sigma(Q)}$ is independent of $(Q,\sigma,S_{\sigma(<Q)},X_{\mathrm{all}},R)$, so by \cref{fact:basic}(c) and the chain rule,
\[ I\big(S;V,X^{(i)}\big)\;\le\;I\big(S_{\sigma(Q)};Y\bigm|Q,\sigma,S_{\sigma(<Q)},X_{\mathrm{all}},R\big). \]
Once $Q$ and $\sigma(<Q)$ are fixed, $Y$ is determined by the input and $R$, and does not depend on $\sigma(Q)$. So, as in the proof of \cref{lem:direct-sum}, the right side is at most $2H(Y)/m$. Finally, $H(Y)\le|\Psi^i|+17m't_qw$, since $Y$ has fewer than $m'$ transcripts of at most $17t_qw$ bits each (\cref{clm:step1}(c)).
\end{proof}

For the lower bound, we use that the protocol is too good to be true. Conditioned on a good accepted transcript $z\in\cZ$, $z$ is eligible for the update set with probability at least $7/8$, and then $f_z(P(v,X))>1/2$ (\cref{lem:cover}(a)). For fixed $X$ for which $z$ is eligible, drawing $S\sim\mu_z^S$ gives $\E_{S\sim\mu_z^S}\left[\abs{S\cap P(v,X)}\right]>\ell/2$, so $S$ has at least $\ell/4$ elements in the cover with probability more than $1/3$. The proof below then transfers this event-probability bound from the product of the marginals to the actual joint distribution.

\begin{lemma}[The cover and accepted runs]\label{lem:accepted}
$\Pr[\mathcal E]\ge\rho_i/8$.
\end{lemma}
\begin{proof}
We show that, for every $z\in\cZ$,
\begin{equation}\label{eq:accepted-z}
\Pr\big[\mathcal E\bigm|Z^i=z,\,B^i=1\big]\;\ge\;\frac14,
\end{equation}
where the probability is over the input and the randomness of the protocol. The lemma follows: by \cref{lem:step2}, $\Pr[Z^i\in\cZ,\,B^i=1]\ge\rho_i/2$, so
\[ \Pr[\mathcal E]\;\ge\;\sum_{z\in\cZ}\Pr\big[Z^i=z,\,B^i=1\big]\cdot\Pr\big[\mathcal E\bigm|Z^i=z,\,B^i=1\big]\;\ge\;\frac{\rho_i}2\cdot\frac14\;=\;\frac{\rho_i}8. \]

To prove \eqref{eq:accepted-z}, fix $z=(v,q,\alpha)\in\cZ$. Given $Z^i=z$ and $B^i=1$, the prefix $V$ equals $v$, and $(S,X^{(i)})$ is distributed as $\mu_z$ by the definition of $\mu_z$. So
\begin{equation}\label{eq:accepted-mu}
\Pr\big[\mathcal E\bigm|Z^i=z,\,B^i=1\big]\;=\;\Pr_{(S,X)\sim\mu_z}\big[\abs{S\cap P(v,X)}\ge\ell/4\big].
\end{equation}
We bound the right side in three steps.

\smallskip\noindent\emph{The update side: $z$ is eligible.} Let $X\sim\mu^X_z$. By \eqref{eq:f-small}, $\E_X\left[f_z(X)\right]\le1/(64\ell^2)$. Recall that $z$ is eligible for $X$ if $f_z(X)\le1/(8\ell^2)$. By Markov's inequality,
\[ \Pr_{X\sim\mu^X_z}\big[z\text{ is not eligible for }X\big]\;=\;\Pr_{X\sim\mu^X_z}\Big[f_z(X)>\frac1{8\ell^2}\Big]\;\le\;\frac{1/(64\ell^2)}{1/(8\ell^2)}\;=\;\frac18. \]

\smallskip\noindent\emph{The query side: many elements in the cover.} Fix a set $X$ for which $z$ is eligible, and let $S\sim\mu^S_z$. By \cref{lem:cover}(a), $\E_S\left[\abs{S\cap P(v,X)}\right]>\ell/2$. The number $\abs{S\cap P(v,X)}$ is at most $\ell$, since $S$ has $\ell$ elements. We bound it by $\ell$ when it is at least $\ell/4$, and by $\ell/4$ otherwise:
\[ \frac\ell2\;<\;\E_S\left[\abs{S\cap P(v,X)}\right]\;\le\;\ell\cdot\Pr_S\big[\abs{S\cap P(v,X)}\ge\ell/4\big]+\frac\ell4\cdot\Big(1-\Pr_S\big[\abs{S\cap P(v,X)}\ge\ell/4\big]\Big). \]
The right side is $\ell/4+(3\ell/4)\cdot\Pr_S[\abs{S\cap P(v,X)}\ge\ell/4]$, and hence
\[ \Pr_{S\sim\mu^S_z}\big[\abs{S\cap P(v,X)}\ge\ell/4\big]\;>\;\frac13. \]

\smallskip\noindent\emph{From the product to $\mu_z$.} Let $(S,X)\sim\mu^S_z\otimes\mu^X_z$, so that $S$ and $X$ are independent. By the two previous steps,
\[ \Pr_{(S,X)\sim\mu^S_z\otimes\mu^X_z}\big[\abs{S\cap P(v,X)}\ge\ell/4\big]\;\ge\;\Pr_X\big[z\text{ is eligible for }X\big]\cdot\frac13\;\ge\;\frac78\cdot\frac13\;=\;\frac7{24}. \]
Since $v$ is fixed, the cover $P(v,X)$ is a function of $X$, so the pairs $(S,X)$ with $\abs{S\cap P(v,X)}\ge\ell/4$ form a fixed set of pairs. By \cref{lem:step3}, $\mu_z$ is within total variation distance $n^{-1/4}$ of the product $\mu^S_z\otimes\mu^X_z$, so the probabilities of this set under the two distributions differ by at most $n^{-1/4}$. Together with \eqref{eq:accepted-mu},
\[ \Pr\big[\mathcal E\bigm|Z^i=z,\,B^i=1\big]\;\ge\;\frac7{24}-n^{-1/4}\;\ge\;\frac14. \qedhere \]
\end{proof}

\subsection{Completing the proof}\label{sec:main}

\begin{proof}[Proof of \cref{thm:main}]
Recall that we assumed $t_q\le c\ell^2$. By \cref{lem:accepted} and \eqref{eq:pK},
\[ \Pr[\mathcal E]\;\ge\;\frac{\rho_i}8\;\ge\;\frac{p^K}{2^9}\;\ge\;n^{-1/50}. \]
By \cref{lem:rarity},
\[ \Pr[\mathcal E]\;\le\;\Big(\frac{2^{11}e}g\Big)^{\ell/4}+\frac1n+\sqrt{\frac{|\Psi^i|+17m't_qw}m}\;\le\;\Big(\frac n2\Big)^{-1/16}+\frac1n+O\big(n^{-1/20}\log^{3/2}n\big)\;<\;n^{-1/50}. \]
For the first term, $2^{11}e/g\le g^{-1/2}$ since $g\ge w=\Omega(\log n)$, and $g^{2\ell}\ge n/2$ by \cref{clm:params}(a). For the last term, $|\Psi^i|\le n^{1/4}$, $m'=n^{9/10}$, $m=n$ and $t_qw=O(\log^3n)$. This is a contradiction, so $t_q>c\ell^2$. Undoing the fixing of the coins loses only a factor $3$.
\end{proof}

\begin{proof}[Proof of \cref{thm:main-result}]
\emph{Lower bound.} Take the hard distribution of \cref{sec:dist} with $g=\ell^5$; it does not depend on the data structure. By \cref{clm:params}(a), $\log n=\Theta(\ell\log\ell)$, so every query set has $\ell^2=\Theta((\log n/\log\log n)^2)$ elements. If $t_u>\ell^2$, there is nothing to prove. Otherwise $t_uw\le\ell^2\cdot O(\ell\log\ell)\le g$, and \cref{thm:main} gives $t_q=\Omega(\ell^2)$.

\emph{Upper bound.} Store a membership bit for every element of the universe and the list of the $\ell^2$ elements of every query set. An insertion sets one bit, and a query reads the bits of the elements of $S_q$, so $t_u=O(1)$ and $t_q=O(\ell^2)$.
\end{proof}

\section*{AI methodology}

The author developed the proof of \cref{thm:main-result} in collaboration with the AI models Claude Opus 5.5 (Anthropic) and ChatGPT Astra 6.0 (OpenAI). The author subsequently used Claude Fable 5.2 (Anthropic) to polish the manuscript, including the figures.

Direct requests to prove \cref{thm:main-result} did not yield a proof. In these initial attempts, the models produced proofs only for query sets of roughly $\log^3 n$ elements, matching the query-set size in an earlier unpublished draft of the author on Lopsided Inner Product. Matching the trivial upper bound requires handling query sets of roughly $\log^2 n$ elements.

The author resolved the first two of the three obstacles described in \cref{sec:techniques}. For the first, the author showed that accepted transcripts have exactly the distribution of forced-sample transcripts conditioned on the good event $\Gamma_i$, and used this distribution across the epochs (\cref{clm:forced}). This includes the equalizing coin, which the author introduced in this project; ChatGPT Astra 6.0 later used it, from this ongoing project, in the amortized lower bound~\cite[Lemma~3.4]{ko_amortized_2026}. For the second, the author described all forced simulations by few transcripts (\cref{clm:forced-transcripts,lem:direct-sum}), which included identifying how to extract the new random variables needed for the direct sum argument.

Building on the author's resolutions of the first two obstacles, Claude Opus 5.5 developed the argument addressing the third obstacle in the zero-error setting, and ChatGPT Astra 6.0 subsequently extended it to small constant error. The resulting argument, presented in \cref{sec:step4}, replaces the corruption bound with a covering argument adapted from \Patrascu's argument for LSD.

After the main proof was obtained, ChatGPT Astra 6.0 identified tight applications (\cref{app:applications}) and developed the amortized extension of the proof (\cref{app:amortized}). The whole manuscript then went through independent AI audits, and ChatGPT Astra 6.2 generated a Lean~4 formalization of the proof.

The author verified every proof in full and takes full responsibility for the paper.

\bibliographystyle{alpha}
\bibliography{references}

\newpage
\begin{appendices}
\crefalias{section}{appendix}\crefalias{subsection}{subappendix}\crefalias{subsubsection}{subsubappendix}

\section{\texorpdfstring{Amortized insertions}{A: Amortized insertions}}\label{app:amortized}

This appendix proves \cref{thm:amortized-informal}. It reuses the proof of \cref{sec:proof} and changes only what amortization breaks.

The proof of \cref{sec:proof} uses the worst-case insertion time only in Step~1, to bound the numbers of cells written (i)~after epoch $i$, (ii)~during epoch $i$, and (iii)~during the epochs $\max\cI,\dots,1$. These numbers bound the length of Bob's message, the size of Bob's sample, and the length of Merlin's record. With amortized insertion time, the three bounds fail: a data structure that knows when the final query arrives may make almost all of its writes during the last insertion. Four additional ingredients repair this. The first one, a random endpoint, also appears in~\cite{ko_amortized_2026}, following Fredman and Saks~\cite{fredman_cell_1989}; the main difference from~\cite{ko_amortized_2026} is that here the query sets are sparse.

\begin{enumerate}[leftmargin=0pt, itemindent=*, label=\textbf{\arabic*.}, itemsep=\smallskipamount]
\item \textbf{A random endpoint.} The final query arrives after a uniformly random number $T$ of insertions, which is not announced, and the epochs are counted backward from $T$. In expectation over $T$, an epoch then receives only its share of the writes. So for a fixed epoch $i$, the bounds (i) to (iii) hold up to a constant factor, except with some small constant probability (\cref{am:clm:cheap}), and Bob aborts otherwise. Whether the insertions are cheap can depend on the preprocessed family, on the endpoint and on the writes of the insertion prefix, but not on the final within-group index; so his message still does not depend on the query.
\item \textbf{A hard distribution that hides the endpoint.} On a fixed master input, all endpoints $T\ge t$ give the same prefix through insertion $t$. Receiving insertion $t$ reveals $T\ge t$, and nothing else that the data structure receives before the final query depends on $T$. Every endpoint has its own group of query sets, the times take turns among the blocks (\cref{am:fig:dist}), and given $T$, the final within-group index is independent of that history.
\item \textbf{Conditioning on the public part.} Both players know the additional public input $\mathsf H$, which consists of $T$ and the groups of the other endpoints, and Steps~2 to~4 are conditioned on it (\cref{am:sec:steps23,am:sec:step4}).
\item \textbf{Longer epochs and a different update set.} An epoch has $\ell s_i$ insertions, and only the $s_i$ insertions in its blocks form $X^{(i)}$, one uniformly random element for each of their times (\cref{am:fig:dist}(b)). So Bob's message and the cover of Step~4 are larger by the factor $\ell$, and the tail bound follows from the independence of the columns (\cref{am:sec:step4}).
\end{enumerate}
\cref{am:tab:changes} lists the quantities that change.

\begin{table}[!ht]
\centering
\small
\renewcommand{\arraystretch}{1.08}
\begin{tabular}{@{}lll@{}}
\toprule
 & \textbf{\cref{sec:proof}} & \textbf{This appendix} \\
\midrule
Insertion time & worst case & amortized \\
Final query & after all the insertions & after $T$ insertions, $T$ uniform in $\{n/2,\dots,n\}$ \\
Query sets & $m=n$ & $m=n$ per endpoint; $N=(n/2+1)n$ in total \\
Epoch $i$ & $s_i=g^{2i}$ insertions & $\ell s_i$ insertions, $s_i=\ell g^{2i}$ \\
Writes in epoch $i$ & at most $t_us_i$ & at most $2^{10}t_u\ell s_i$, or Bob aborts \\
Additional public input & --- & $\mathsf H=(T,\vS_{\ne T})$ \\
Parameter $g$ & $t_uw\le g$ & $g=\ell^\kappa$ with $\kappa\ge4$, and $2^{13}t_uw\le g$ \\
\begin{tabular}[t]{@{}l@{}}Short component $\Psi^i$\\ of Bob's message\end{tabular} & $|\Psi^i|\le9s_i/g$ & $|\Psi^i|\le9\ell s_i/g$ \\
Proof of \cref{clm:tail} & Maclaurin's inequality & independent columns \\
Cover (\cref{lem:cover}(b)) & \begin{tabular}[t]{@{}l@{}}fewer than $2^9\abs\Omega/g$ elements,\\ with probability\\ at least $1-1/n$\end{tabular} & \begin{tabular}[t]{@{}l@{}}fewer than $2^9\ell\abs\Omega/g$ elements,\\ with probability\\ at least $1-1/n$\end{tabular} \\
First term of \cref{lem:rarity} & $(2^{11}e/g)^{\ell/4}$ & $(2^{11}e\ell/g)^{\ell/4}$ \\
Fixing the coins & factor $3$, $\delta=3\delta_0$ & factor $4$, $\delta=4\delta_0$ \\
\bottomrule
\end{tabular}
\caption{The quantities that change. Everything else is as in \cref{sec:proof}, with every entropy and mutual information conditioned on the public part $\mathsf H$.}\label{am:tab:changes}
\end{table}

\subsection{The statement}\label{am:sec:statement}

The problem is multiphase blocked LSD (\cref{prob:lsd_multiphase}), and the model is that of \cref{sec:problem}, except for the update time. As there, there is one query, the final query, after the last insertion. The number of insertions before it may be arbitrary, and it is not announced in advance. A data structure has \emph{amortized insertion time} $t_u$ if, for every fixed family of query sets and every fixed sequence of $u$ insertions, the insertions probe at most $ut_u$ cells in total, in expectation over the coins; there is no additional allowance depending on the size of the input.

\Needspace{10\baselineskip}
\begin{theorem}[Amortized insertions]\label{am:thm:main}
Fix an integer $\kappa\ge4$. For every sufficiently large integer $\ell$, let
\[ b:=\ell^2,\qquad g:=\ell^\kappa,\qquad n:=4\sum_{i\in[\ell]}bg^{2i},\qquad m:=n,\qquad N:=\Big(\frac n2+1\Big)m. \]
There is a hard distribution for multiphase blocked LSD with $N$ query sets over the universe $[N]$ and $b$ blocks, in which the final query arrives after a uniformly random number $T\in\{n/2,\dots,n\}$ of insertions of distinct elements, such that every randomized cell-probe data structure with error at most $\delta_0$, word size $w=\Theta(\log N)$ and amortized insertion time $t_u\le\ell^{\kappa-2}$ has expected final-query time $\Omega(\ell^2)$ on this distribution, where the expectation is over the input and the coins.
\end{theorem}

\begin{corollary}[Tight maximum operation time]\label{am:cor:max}
For the sizes $N$ of \cref{am:thm:main} with $\kappa=4$, we have $b=\Theta((\log N/\log\log N)^2)$, and every randomized cell-probe data structure with error at most $\delta_0$, word size $w=\Theta(\log N)$, amortized insertion time $t_u$ and expected final-query time $t_q$ on the hard distribution has $\max\{t_u,t_q\}=\Omega(b)$.\footnote{A deterministic data structure has $O(1)$ insertion time and $O(b)$ query time, with $O(Nb)$ words of space.}
\end{corollary}

\begin{corollary}[Polylogarithmic insertion time]\label{am:cor:polylog}
For every fixed $a\ge0$, \cref{am:thm:main} with a fixed integer $\kappa>a+3$ gives $t_q=\Omega(b)$ whenever $t_u\le(\log N)^a$.
\end{corollary}

\noindent \cref{am:cor:max} gives \cref{thm:amortized-informal}. The hard distribution has at most $n=\Theta(N^{1/2})$ insertions.

\subsection{The hard distribution}\label{am:sec:dist}

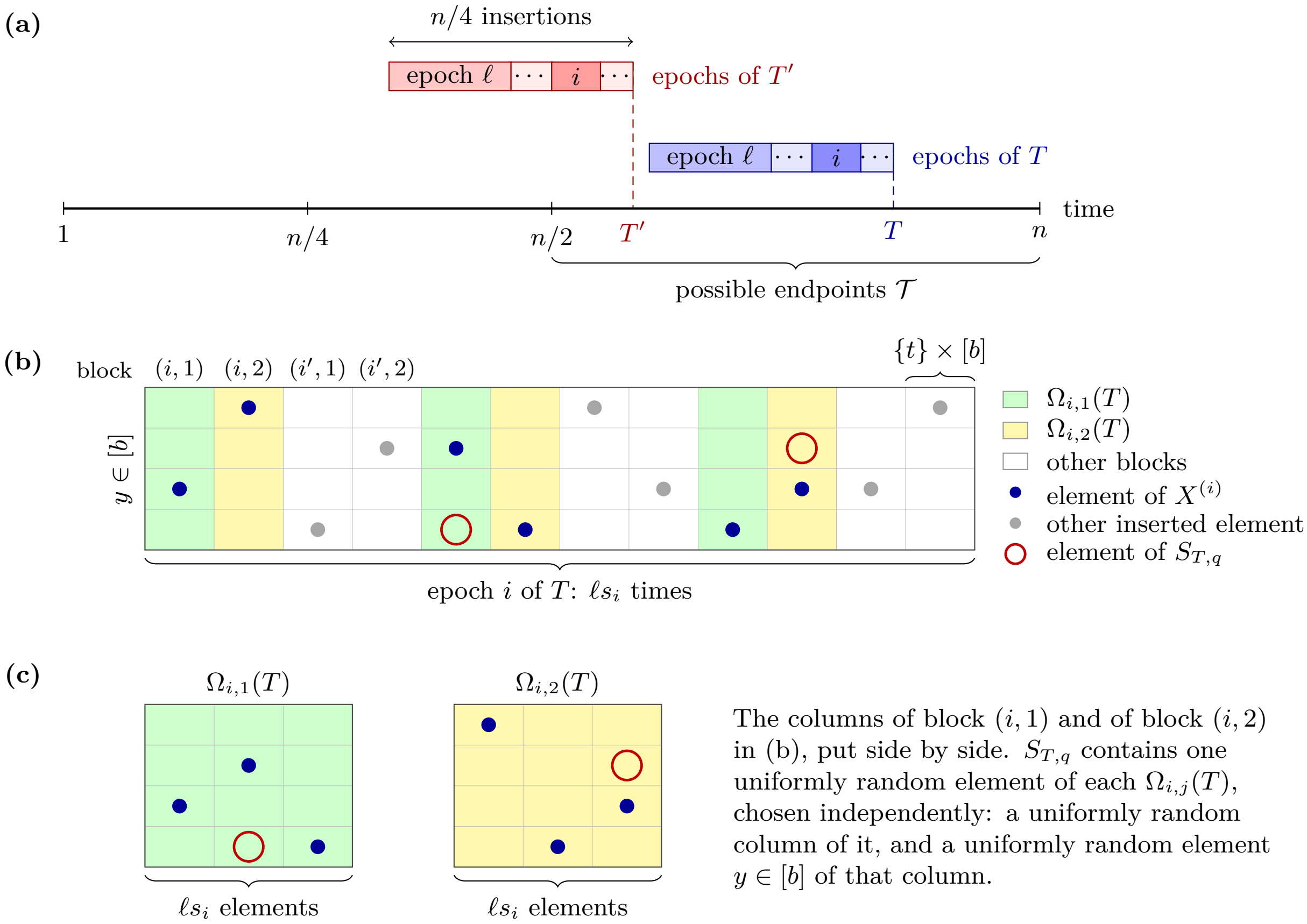
\begin{figure}[!ht]
\centering
\begin{tikzpicture}[x=1cm,y=1cm,font=\footnotesize]
  \node[font=\footnotesize\bfseries] at (-0.5,2.25) {(a)};
  \draw[densely dashed,red!60!black] (7.0,1.8) -- (7.0,0);
  \draw[densely dashed,blue!60!black] (10.2,0.8) -- (10.2,0);
  \draw[thick] (0,0) -- (12,0);
  \foreach \x/\lab in {0/1,3/{n/4},6/{n/2},12/n} {\draw (\x,0.08) -- (\x,-0.08) node[below] {$\lab$};}
  \draw[decorate,decoration={brace,amplitude=4pt,mirror}] (6,-0.6) -- (12,-0.6) node[midway,below=4pt] {possible endpoints $\mathcal T$};
  \node[anchor=west] at (12.15,0) {time};
  \filldraw[fill=blue!25,draw=blue!60!black] (7.2,0.45) rectangle (8.7,0.8);
  \filldraw[fill=blue!10,draw=blue!60!black] (8.7,0.45) rectangle (9.2,0.8);
  \filldraw[fill=blue!45,draw=blue!60!black] (9.2,0.45) rectangle (9.8,0.8);
  \filldraw[fill=blue!10,draw=blue!60!black] (9.8,0.45) rectangle (10.2,0.8);
  \node at (7.95,0.625) {epoch $\ell$};
  \node at (8.95,0.625) {$\cdots$};
  \node at (9.5,0.625) {$i$};
  \node at (10.0,0.625) {$\cdots$};
  \node[below,blue!60!black] at (10.2,-0.02) {$T$};
  \node[anchor=west,blue!60!black] at (10.3,0.625) {epochs of $T$};
  \filldraw[fill=red!22,draw=red!60!black] (4.0,1.45) rectangle (5.5,1.8);
  \filldraw[fill=red!8,draw=red!60!black] (5.5,1.45) rectangle (6.0,1.8);
  \filldraw[fill=red!38,draw=red!60!black] (6.0,1.45) rectangle (6.6,1.8);
  \filldraw[fill=red!8,draw=red!60!black] (6.6,1.45) rectangle (7.0,1.8);
  \node at (4.75,1.625) {epoch $\ell$};
  \node at (5.75,1.625) {$\cdots$};
  \node at (6.3,1.625) {$i$};
  \node at (6.8,1.625) {$\cdots$};
  \node[below,red!60!black] at (7.0,-0.02) {$T'$};
  \node[anchor=west,red!60!black] at (7.1,1.625) {epochs of $T'$};
  \draw[<->] (4.0,2.05) -- (7.0,2.05) node[midway,above] {$n/4$ insertions};
  \node[font=\footnotesize\bfseries] at (-0.5,-1.9) {(b)};
  \begin{scope}[shift={(1.0,-4.2)}]
    \def\cw{0.85}
    \foreach \c in {0,4,8} {\fill[green!20] (\cw*\c,0) rectangle ++(\cw,2);}
    \foreach \c in {1,5,9} {\fill[yellow!40] (\cw*\c,0) rectangle ++(\cw,2);}
    \draw[black!25,line width=0.2pt] (0,0) grid[xstep=\cw,ystep=0.5] (10.2,2);
    \draw[black!70] (0,0) rectangle (10.2,2);
    \foreach \c/\y in {0/2,1/4,4/3,5/1,8/1,9/2} {\fill[blue!60!black] (\cw*\c+\cw/2,0.5*\y-0.25) circle (0.09);}
    \foreach \c/\y in {2/1,3/3,6/4,7/2,10/2,11/4} {\fill[black!35] (\cw*\c+\cw/2,0.5*\y-0.25) circle (0.09);}
    \foreach \c/\y in {4/1,9/3} {\draw[red!75!black,line width=0.9pt] (\cw*\c+\cw/2,0.5*\y-0.25) circle (0.18);}
    \node[rotate=90] at (-0.3,1) {$y\in[b]$};
    \node[anchor=east,font=\scriptsize] at (-0.02,2.22) {block};
    \foreach \c/\lab in {0/{(i,1)},1/{(i,2)},2/{(i',1)},3/{(i',2)}} {\node[font=\scriptsize] at (\cw*\c+\cw/2,2.22) {$\lab$};}
    \draw[decorate,decoration={brace,amplitude=3pt}] (9.35,2.08) -- (10.2,2.08) node[midway,above=2pt] {$\{t\}\times[b]$};
    \draw[decorate,decoration={brace,amplitude=4pt,mirror}] (0,-0.1) -- (10.2,-0.1) node[midway,below=4pt] {epoch $i$ of $T$: $\ell s_i$ times};
  \end{scope}
  \begin{scope}[shift={(11.55,-2.45)}]
    \fill[green!20] (0,0) rectangle (0.3,0.2); \draw[black!40] (0,0) rectangle (0.3,0.2);
    \node[anchor=west] at (0.4,0.1) {$\Omega_{i,1}(T)$};
    \fill[yellow!40] (0,-0.38) rectangle (0.3,-0.18); \draw[black!40] (0,-0.38) rectangle (0.3,-0.18);
    \node[anchor=west] at (0.4,-0.28) {$\Omega_{i,2}(T)$};
    \draw[black!40] (0,-0.76) rectangle (0.3,-0.56);
    \node[anchor=west] at (0.4,-0.66) {other blocks};
    \fill[blue!60!black] (0.15,-1.04) circle (0.07);
    \node[anchor=west] at (0.4,-1.04) {element of $X^{(i)}$};
    \fill[black!35] (0.15,-1.42) circle (0.07);
    \node[anchor=west] at (0.4,-1.42) {other inserted element};
    \draw[red!75!black,line width=0.9pt] (0.15,-1.8) circle (0.12);
    \node[anchor=west] at (0.4,-1.8) {element of $S_{T,q}$};
  \end{scope}
  \node[font=\footnotesize\bfseries] at (-0.5,-5.75) {(c)};
  \foreach \xo/\fillc/\lab/\dots/\ring in {1.0/green!20/{\Omega_{i,1}(T)}/{0/2,1/3,2/1}/{1/1},4.8/yellow!40/{\Omega_{i,2}(T)}/{0/4,1/1,2/2}/{2/3}} {
    \begin{scope}[shift={(\xo,-8.1)}]
      \fill[\fillc] (0,0) rectangle (2.55,2);
      \draw[black!25,line width=0.2pt] (0,0) grid[xstep=0.85,ystep=0.5] (2.55,2);
      \draw[black!70] (0,0) rectangle (2.55,2);
      \foreach \c/\y in \dots {\fill[blue!60!black] (0.85*\c+0.425,0.5*\y-0.25) circle (0.09);}
      \foreach \c/\y in \ring {\draw[red!75!black,line width=0.9pt] (0.85*\c+0.425,0.5*\y-0.25) circle (0.18);}
      \node at (1.275,2.25) {$\lab$};
      \draw[decorate,decoration={brace,amplitude=4pt,mirror}] (0,-0.1) -- (2.55,-0.1) node[midway,below=4pt] {$\ell s_i$ elements};
    \end{scope}
  }
  \node[anchor=north west,text width=6.6cm,align=left,font=\footnotesize\raggedright] at (8.1,-6.0) {The columns of block $(i,1)$ and of block $(i,2)$ in (b), put side by side. $S_{T,q}$ contains one uniformly random element of each $\Omega_{i,j}(T)$, chosen independently: a uniformly random column of it, and a uniformly random element $y\in[b]$ of that column.};
\end{tikzpicture}
\caption{The hard distribution of \cref{app:amortized} (schematic). (a) The epochs of an endpoint end at the endpoint, so the epochs of $T'<T$ are those of $T$, moved by $T-T'$. Every endpoint has its own group of query sets, whose parts lie in its epochs. (b) Epoch $i$ of $T$, for $\ell=2$ and $b=\ell^2=4$; here $i'\ne i$ is the other epoch. Column $t$ is the set $\{t\}\times[b]$, and insertion $t$ inserts one uniformly random element of it. The times take turns among the blocks. $\Omega_{i,j}(T)$ consists of the columns of block $(i,j)$ in this epoch. The elements inserted in these columns form $X^{(i)}$. (c) The query set $S_{T,q}$ chooses one uniformly random element of each $\Omega_{i,j}(T)$, as a query set of \cref{sec:proof} chooses one element of each block of $\Omega_i$.}\label{am:fig:dist}
\end{figure}

The distribution follows \cref{sec:dist}, with the changes listed at the start of this appendix. Let
\[ s_i:=\ell g^{2i}\quad\text{for }i\in[\ell],\qquad s_{<i}:=\sum_{j<i}s_j, \]
so that $n=4\ell\sum_{i\in[\ell]}s_i$. \cref{am:fig:dist} shows the distribution.

\paragraph{Times, columns and blocks.}
There are $n$ times $1,\dots,n$. The \emph{column} of time $t$ is the set $\{t\}\times[b]$ of $b$ elements, and insertion $t$ inserts the element $(t,x_t)$ of its column, where $x_1,\dots,x_n$ are independent and uniform in $[b]$. So the inserted elements are distinct, and they do not depend on the endpoint. The $b=\ell^2$ blocks are indexed by the pairs $(i,j)\in[\ell]^2$. The times are assigned to the blocks cyclically, in a fixed order of the blocks, and the column of a time lies in the block of the time. The columns form $[n]\times[b]$, which we embed in the universe $[N]$; the other elements of $[N]$ are assigned to arbitrary blocks, and they are neither inserted nor contained in a query set.

\paragraph{Endpoints and epochs.}
The \emph{endpoint} $T$ is the number of insertions before the final query, and it is uniform in $\mathcal T:=\{n/2,\dots,n\}$. For $T\in\mathcal T$ and $i\in[\ell+1]$, let $T_i:=T-\ell s_{<i}$. \emph{Epoch $i$ of $T$} consists of the $\ell s_i$ insertions $T_{i+1}+1,\dots,T_i$. So epoch $1$ ends with insertion $T$, and epoch $\ell$ starts after insertion $T-n/4\ge n/4$. Since $\ell s_i$ is a multiple of $b$, epoch $i$ of $T$ contains exactly $s_i/\ell$ times of each block.

\paragraph{The sets $\Omega_{i,j}(T)$.}
In \cref{sec:dist}, the part $\Omega_i$ of the universe consists of the $\ell$ blocks of epoch $i$, of $\ell s_i$ elements each, and its elements can be inserted only in epoch $i$. Here, every block has columns in every epoch. We call $(i,1),\dots,(i,\ell)$ the blocks of epoch $i$, and we take from each of them only its columns in epoch $i$ of $T$: for $j\in[\ell]$, let
\[ \Omega_{i,j}(T):=\big\{(t,y)\ :\ t\text{ is a time of block }(i,j)\text{ in epoch }i\text{ of }T,\ y\in[b]\big\}, \]
and let $\Omega_i(T):=\Omega_{i,1}(T)\cup\dots\cup\Omega_{i,\ell}(T)$. In \cref{am:fig:dist}(b), $\Omega_{i,1}(T)$ and $\Omega_{i,2}(T)$ are the green and the yellow columns. Each $\Omega_{i,j}(T)$ consists of $s_i/\ell$ columns of $\ell^2$ elements, so it has $\ell s_i$ elements, as a block of $\Omega_i$ in \cref{sec:dist}. A \emph{blocked set} in $\Omega_i(T)$ is a set with one element in each $\Omega_{i,j}(T)$, and $\cU_i(T)$ is the uniform distribution on these sets. The update set $X_i(T)$ is the set of the inserted elements of $\Omega_i(T)$. It has one element in each of the $s_i$ columns of $\Omega_i(T)$, and every element of $\Omega_i(T)$ lies in it with probability $1/\ell^2$, as in \cref{sec:dist}. The other $(\ell-1)s_i$ insertions of epoch $i$ of $T$ lie in the blocks of the other epochs.

\paragraph{The query sets.}
Every endpoint $T\in\mathcal T$ has its own \emph{group} of $m$ query sets $S_{T,1},\dots,S_{T,m}$. The query set $S_{T,q}$ has one element in each block: in block $(i,j)$, a uniformly random element of $\Omega_{i,j}(T)$, independently for all $T$, $q$, $i$ and $j$. So the $\ell$ elements of $S_{T,q}$ in the blocks of epoch $i$ lie in epoch $i$ of $T$. They form the part $S^{(i)}_{T,q}:=S_{T,q}\cap\Omega_i(T)$, which is distributed as $\cU_i(T)$; in \cref{am:fig:dist}(b), they are the two ringed elements. In total, there are $\abs{\mathcal T}m=N$ query sets.

\paragraph{The input and the final query.}
The query sets, the choices $x=(x_1,\dots,x_n)$ of the inserted elements, the endpoint $T$ and a uniformly random index $q\in[m]$ are independent; insertion $t$ inserts the element $(t,x_t)$ of the column of $t$. The data structure preprocesses all the $N$ query sets and performs the insertions $1,\dots,T$. Then the final query $(T,q)$ asks whether $S_{T,q}\cap X=\emptyset$, where $X:=\{(t,x_t):t\le T\}$. On a fixed master input, that is, for fixed query sets of all the groups and a fixed $x$, all endpoints $T\ge t$ give the same prefix through insertion $t$. Receiving insertion $t$ reveals $T\ge t$; apart from this, before the final query the data structure sees nothing that depends on $T$. Given $T$, the final within-group index $q$ is independent of that history.

\begin{claim}[Parameters]\label{am:lem:geometry}
\begin{enumerate}[leftmargin=0pt, itemindent=*, label=(\alph*)]
  \item $4\ell^2g^{2\ell}\le n\le8\ell^2g^{2\ell}$, so $\log n=\Theta(\kappa\ell\log\ell)$. Moreover, $N=\Theta(n^2)$, so $\ell=\Theta(\log N/\log\log N)$.
  \item The set $\cI:=\{i\in[\ell]:n^{1/8}\le s_i\le n^{1/4}\}$ has at least $\ell/10$ elements.
  \item $s_{<i}\le2s_i/g^2$ for every $i\in[\ell]$.
  \item For every $T\in\mathcal T$, $q\in[m]$ and $i\in[\ell]$, $\E\left[\abs{S^{(i)}_{T,q}\cap X_i(T)}\right]=1/\ell$, and $S_{T,q}$ contains no inserted element with probability at least $1/4$.
\end{enumerate}
\end{claim}
\begin{proof}
(a) and (c) hold since $n=4\ell^2\sum_{i\in[\ell]}g^{2i}$ and $s_i/s_{i-1}=g^2\ge4$. For (b), by (a), $\cI$ contains every $i$ with $\ell/8\le i\le\ell/4-1$. For (d), an element $(t,y)$ is inserted if and only if $x_t=y$, which has probability $1/b$. The $b$ elements of $S_{T,q}$ have times of different blocks, so they are inserted independently, and $(1-1/b)^b\ge1/4$. Moreover, $S^{(i)}_{T,q}$ has $\ell$ elements, and its inserted elements are those in $X_i(T)$.
\end{proof}

\paragraph{The public part.}
Both players of the protocol know $\mathsf H:=(T,\vS_{\ne T})$, where $\vS_{\ne T}$ consists of the groups of the endpoints other than $T$; the data structure still learns $T$ only from the final query. For the objects of the endpoint $T$, we use the notation of \cref{sec:proof}:
\begin{gather*}
\Omega_i:=\Omega_i(T),\qquad\cU_i:=\cU_i(T),\qquad S_q:=S_{T,q},\qquad S^{(i)}_q:=S_q\cap\Omega_i,\qquad\vS:=(S_1,\dots,S_m),\\
X^{(i)}:=X_i(T),\qquad X^{(\ne i)}:=X\setminus X^{(i)}.
\end{gather*}
Given $\mathsf H$, the query sets $S_1,\dots,S_m$ are independent across the query indices $q\in[m]$; separately, within each query set $S_q$, the epoch parts $S^{(1)}_q,\dots,S^{(\ell)}_q$ are independent; $S^{(i)}_q$ is distributed as $\cU_i$, $\vS$ is independent of $X$, and $X^{(i)}$ is independent of $X^{(\ne i)}$. These are the properties of \cref{sec:dist} that Steps~1 to~4 use, except that $X^{(i)}$ is not a uniformly random set of $s_i$ elements; this matters only for the tail bound (\cref{am:sec:step4}). Below, probabilities and expectations are also over $\mathsf H$, unless $\mathsf H$ is fixed.

\subsection{Assumptions, parameters and cheap epochs}\label{am:sec:windows}

\paragraph{Assumptions.}
As in \cref{sec:dist}, we assume that $t_q\ge1$ and that $\ell$ is larger than a suitable constant, which may depend on $\kappa$. Since $t_u$ only bounds the cost of the insertions from above, we may assume that $t_u=\ell^{\kappa-2}$. Since $w=\Theta(\log N)=O(\ell\log\ell)$ by \cref{am:lem:geometry}(a), we then have
\begin{equation}\label{am:eq:tuw}
2^{13}t_uw\;\le\;g.
\end{equation}

\paragraph{The costs and the error.}
There is one query, the final query, and it comes after insertion $T$. Recall from \cref{am:sec:dist} that, on a fixed master input, all endpoints $T\ge t$ give the same prefix through insertion $t$, and receiving insertion $t$ reveals only $T\ge t$; the data structure learns $T$ itself only from the final query. So insertion $t$ makes the same probes for every endpoint $T\ge t$, when the query sets, $x$ and the coins are fixed. We therefore measure the costs of the insertions on the sequence of all the $n$ insertions, without the query: let $\gamma_t$ be the number of cells probed by insertion $t$ in this sequence. The insertions $1,\dots,T$ of the hard sequence probe $\gamma_1,\dots,\gamma_T$ cells, and by the definition of amortized insertion time, $\E\left[\sum_{t\in[n]}\gamma_t\right]\le t_un$ over the coins, for every input.

Let $\mathsf D$ be the event that the final query answers ``disjoint'', and let $J_i:=\abs{S^{(i)}_q\cap X^{(i)}}$. As in \cref{sec:dist}, $\E\left[J_i\mathbf1_{\mathsf D}\right]\le\delta_0/\ell$ by \cref{am:lem:geometry}(d). Fixing the coins as in \cref{sec:dist}, now with four quantities instead of three, we may assume that the data structure is deterministic and that, with $\delta:=4\delta_0$,
\begin{equation}\label{am:eq:det}
\begin{gathered}
\E\left[\sum_{t\in[n]}\gamma_t\right]\le4t_un,\qquad\E\left[\text{number of cells probed by the final query}\right]\le t_q,\\
\Pr\big[S_q\cap X=\emptyset,\ \neg\mathsf D\big]\le\delta,\qquad\sum_{i\in\cI}\E\left[J_i\mathbf1_{\mathsf D}\right]\le\frac{\delta\abs{\cI}}\ell,
\end{gathered}
\end{equation}
where the probability and the expectations are over the input. From now on, $t_q$ denotes this enlarged fixed-coins query budget, which is at most four times the original expected query time.

\paragraph{Parameters.}
Suppose, for contradiction, that $t_q\le c\ell^2$ for a sufficiently small constant $c>0$, and let
\[ p:=g^{-2},\qquad K:=\frac{48t_q}{\abs{\cI}},\qquad m':=n^{9/10}, \]
as in \cref{sec:dist}. The bounds \eqref{eq:pK} hold as there, by \cref{am:lem:geometry}(a) and (b), and $t_qw=O(\log^3n)$.

\paragraph{Cheap epochs.}
After the coins are fixed, $\gamma_1,\dots,\gamma_n$ are functions of the query sets of all the groups and of $x$; in particular, they are independent of $T$. Let $L:=\ell\sum_{j\le\max\cI}s_j$ be the number of insertions of the epochs $\max\cI,\dots,1$; by \cref{am:lem:geometry}(c), $L\le2\ell n^{1/4}$. The insertions are \emph{cheap for epoch $i$} if
\begin{itemize}[leftmargin=0pt, itemindent=*, itemsep=0pt, topsep=4pt]
  \item the insertions after epoch $i$ make at most $2^{10}t_u\ell s_{<i}$ writes,
  \item the insertions of epoch $i$ make at most $2^{10}t_u\ell s_i$ writes, and
  \item the last $L$ insertions make at most $2^{10}t_uL$ writes.
\end{itemize}

\begin{claim}[Cheap epochs]\label{am:clm:cheap}
Let $s\ge1$ and $s'\ge0$ be integers. Then
\begin{equation}\label{am:eq:windows}
\E\left[\sum_{\substack{t\in[n]\\T-s'-s<t\le T-s'}}\gamma_t\right]\;\le\;8st_u,
\end{equation}
where the expectation is over the input. Consequently, for every fixed $i\in[\ell]$, the insertions fail to be cheap for epoch $i$ with failure probability at most $6/2^8$ over the input.
\end{claim}
\begin{proof}
Every time $t$ satisfies $T-s'-s<t\le T-s'$ for at most $s$ of the at least $n/2$ endpoints $T$, and $T$ is uniform and independent of $\gamma_1,\dots,\gamma_n$. So the left side of \eqref{am:eq:windows} is at most $(2s/n)\E\left[\sum_{t\in[n]}\gamma_t\right]$, which is at most $8st_u$ by \eqref{am:eq:det}.

Epoch $i$ consists of the $\ell s_i$ insertions before the last $\ell s_{<i}$ insertions, and these last insertions are the insertions after epoch $i$. So by \eqref{am:eq:windows}, the insertions after epoch $i$ probe at most $8t_u\ell s_{<i}$ cells in expectation, the insertions of epoch $i$ probe at most $8t_u\ell s_i$ cells in expectation, and the last $L$ insertions probe at most $8t_uL$ cells in expectation. By Markov's inequality, each of the three conditions fails with probability at most $2/2^8$.
\end{proof}

\subsection{Step 1: aborting on expensive epochs}\label{am:sec:protocol}

We use the protocol $G_i$ of \cref{def:game} for the group of $T$: the injection $\sigma:[m']\to[m]$ selects the queries $(T,\sigma(1)),\dots,(T,\sigma(m'))$, and the current query is $(T,\sigma(Q))$. Round~2 is unchanged; the other rounds change as follows.
\begin{itemize}[leftmargin=0pt, itemindent=*]
  \item \emph{Inputs and cells.} Both players know $\mathsf H$. Alice holds $\vS$, Bob holds $X$, and Merlin holds both. $C_j$ is the set of the cells whose last write among the insertions $1,\dots,T$ happens during epoch $j$ of $T$.
  \item \emph{Round 0 (Merlin).} The record $U$ is as in $G_i$, with times in place of epochs, and with the contents after insertion $T-L$ in place of the contents in $M_{>\max\cI}$. But $U:=\bot$ if the last $L$ insertions make more than $2^{10}t_uL$ writes.
  \item \emph{Round 0.5 (Bob).} Bob also aborts if the insertions are not cheap for epoch $i$, which he can tell from $(T,U)$; so his message still does not depend on the query. The threshold for his sample is $2^{11}pt_u\ell s_i$.
  \item \emph{Round 1 (Alice).} Alice starts from the memory after insertion $T_{i+1}$ instead of $M_{>i}$. She computes it from the query sets and $X^{(\ne i)}$, which contains the insertions $1,\dots,T_{i+1}$ with their times.
\end{itemize}
In the analysis, $\mathsf H$ is added to $Z^i$, $\Lambda_i$, $\Lambda^+_i$, $\Lambda'$ and $V$, and $\Atrue_Q$ runs on the memory after insertion $T$. If $U=\bot$, then $F^i_Q:=\emptyset$ and $W_{j,i}:=\{\bot\}$. For the forced sample $\Csam\cup F$, the new reasons to abort are determined by $(T,U,R,F)$. So \cref{clm:forced,clm:forced-transcripts,clm:Lambda-prime} hold with the same proofs.

\begin{claim}[Step 1]\label{am:lem:sim}
\cref{clm:step1} holds for this protocol, with $|\Psi^i|\le9\ell s_i/g$ in part (c).
\end{claim}
\begin{proof}
Part (a) has the same proof: Alice's memory agrees with the memory after insertion $T$ outside $C_i\setminus\Csam$. Part (b) holds since Bob's new reasons to abort are determined by $U$ and $T$.

(c) If Bob does not abort, then the insertions are cheap for epoch $i$. So $\abs{C_{<i}}\le2^{10}t_u\ell s_{<i}\le2^{11}t_u\ell s_i/g^2$ by \cref{am:lem:geometry}(c), and at most $2^{11}pt_u\ell s_i=2^{11}t_u\ell s_i/g^2$ cells are sampled. Each listed cell takes $2w$ bits, so $|\Psi^i|\le2^{13}t_uw\ell s_i/g^2+1\le9\ell s_i/g$ by \eqref{am:eq:tuw}. The record $U$ lists at most $2^{10}t_uL\le2^{11}t_u\ell n^{1/4}$ writes, and as many contents before these epochs, of $O(w)$ bits each, and $t_uw\ell\le g\ell=n^{o(1)}$; so $\abs U\le n^{3/10}$. The bound on the transcripts is unchanged.

(d) Let $\mathsf{Good}$ be the event of the proof of \cref{clm:step1}(d), with the additional requirement that the insertions are cheap for epoch $i$. By \cref{am:clm:cheap}, $\Pr[\mathsf{Good}]\ge1/4-\delta-1/8-1/16-6/2^8\ge1/32$. Fix the input and $(\sigma,Q)$ so that $\mathsf{Good}$ holds. Then $\abs{C_i}\le2^{10}t_u\ell s_i$, so by the Chernoff bound (\cref{fact:chernoff}), $\abs{\Csam}>2^{11}pt_u\ell s_i$ with probability at most $e^{-2^{10}pt_u\ell s_i/3}$, where $pt_u\ell s_i\ge s_i/g^2\ge n^{1/10}$. The rest of the proof is unchanged.
\end{proof}

\subsection{Steps 2 and 3: conditioning on the public part}\label{am:sec:steps23}

The proofs of \cref{lem:one-epoch,lem:direct-sum,lem:S-side,lem:corr,lem:step2,lem:step3} use the hard distribution only through the properties listed in \cref{am:sec:dist}, and the protocol only through \cref{clm:step1,clm:forced,clm:forced-transcripts,clm:Lambda-prime}. So they apply conditioned on $\mathsf H$: every entropy and mutual information is conditioned on $\mathsf H$, and deficits are measured relative to $\cU_i(T)$, for the endpoint $T$ in the transcript. The acceptance probability $\rho_i$ is over $\mathsf H$ as well; this suffices, since the proof uses it only on average over the input. The numbers $\abs U\le n^{3/10}$, $m'=n^{9/10}$ and $m=n$ are those of \cref{sec:proof}, so all the estimates hold as written there. We fix the epoch $i$ of \cref{lem:S-side}, and define $\mu_z$ and $\cZ$ as in \cref{sec:near-rect}, with $\mathsf H$ as a part of $z$.

\subsection{Step 4: longer epochs and a different update set}\label{am:sec:step4}

Only the tail bound, the size of the cover and the comparison with a uniformly random query set change.
\begin{itemize}[leftmargin=0pt, itemindent=*]
  \item \emph{The tail bound.} In \cref{clm:tail} and in the proof of \cref{lem:cover}(b), the random set $X'$ is now distributed as $X^{(i)}$: for each of the $s_i$ times $t$ of $\Omega_i$, it contains one element $(t,y_t)$ of the column $\{t\}\times[b]$, where the $y_t$ are independent and uniform in $[b]$. The statement of \cref{clm:tail} is unchanged, and only the first step of its proof changes. Since $f(X')=\sum_tf(t,y_t)$, the random variable $2^{-f(X')/h}$ is the product of the independent random variables $2^{-f(t,y_t)/h}$, one for each time $t$. So its expectation is the product of their expectations, which is the first equality below; Maclaurin's inequality is not needed. Let $\eta_t:=\sum_{y\in[b]}f(t,y)$ be the mass of $f$ on the column of $t$, so that $\sum_t\eta_t=\norm f_1$. Since $f$ has heights at most $h$, $2^{-x}\le1-x/2$ for $x\in[0,1]$, and $b=\ell^2$,
  \[
   \E_{X'}\left[2^{-f(X')/h}\right]
   \;=\;\prod_t\bigg(\frac1{\ell^2}\sum_{y\in[b]}2^{-f(t,y)/h}\bigg)
   \;\le\;\prod_t\Big(1-\frac{\eta_t}{2\ell^2h}\Big)
   \;\le\;\exp\Big(-\frac{\norm f_1}{2\ell^2h}\Big).
  \]
  This is the bound of the proof of \cref{clm:tail}, and the rest of the proof, Markov's inequality, is the same.
  \item \emph{The comparison in \cref{lem:rarity}.} The support of $\cU_i=\cU_i(T)$ depends on $T$, so the comparison is made conditional on the public input. Given $\mathsf H=(T,\vS_{\ne T})$, draw $S'\sim\cU_i(T)$ independently of the protocol conditional on $\mathsf H$. The Chernoff step applies for every fixed value of $\mathsf H$. For the averaged Pinsker step, $S$ is distributed as $\cU_i(T)$ given every value $\mathsf h$ of $\mathsf H$, so \cref{fact:pinsker}, Jensen's inequality and \cref{fact:kl-mi}, applied conditional on each value of $\mathsf H$, give
  \[
   \E_{(\mathsf h,v,X)\sim(\mathsf H,V,X^{(i)})}\Big[\norm{S|_{\mathsf H=\mathsf h,V=v,X^{(i)}=X}-\cU_i(T)}_{TV}\Big]\;\le\;\sqrt{(\ln2/2)\,I\big(S;V,X^{(i)}\bigm|\mathsf H\big)},
  \]
  and the dilution argument of \cref{lem:rarity}, with every term conditioned on $\mathsf H$, bounds $I(S;V,X^{(i)}\mid\mathsf H)$ by $2(|\Psi^i|+17m't_qw)/m$.
  \item \emph{The size of the cover.} Bob's message is longer by the factor $\ell$ (\cref{am:lem:sim}), so \cref{lem:cover}(b) and \cref{lem:rarity} hold with $g/\ell$ in place of $g$. Indeed, a fixed histogram with heights at most $h$ and mass at least $2^8\ell h\abs\Omega/g$ is under-sampled with probability at most $e^{-32\ell s_i/g}$, and $F_{v,X}$ has $2^{o(\ell s_i/g)}$ possible values, since $\ell s_i/g\ge n^{1/9}$. After $T$, all the query sets, $X^{(\ne i)}$, $\sigma$ and $Q$ are fixed, $X^{(i)}$ is still distributed as $X'$, and the prefix $V$ has at most $2^{9\ell s_i/g}$ possible values. So
  \[
   \Pr\big[\abs{P(V,X^{(i)})}\ge2^9\ell\abs\Omega/g\big]
   \;\le\;2^{9\ell s_i/g}\,2^{o(\ell s_i/g)}\,e^{-32\ell s_i/g}\;\le\;\frac1n.
  \]
  In the proof of \cref{lem:rarity}, the set $S'\sim\cU_i(T)$ then has fewer than $2^9\ell^2/g$ elements in the cover in expectation, and the first term becomes $(2^{11}e\ell/g)^{\ell/4}$.
\end{itemize}
So the epoch $i$ of \cref{lem:S-side} has $\rho_i\ge p^K/64$, and the event $\mathcal E$ of \cref{sec:actual} satisfies
\begin{equation}\label{am:eq:two-bounds}
\frac{\rho_i}8\;\le\;\Pr[\mathcal E]\;\le\;\Big(\frac{2^{11}e\ell}g\Big)^{\ell/4}+\frac1n+\sqrt{\frac{|\Psi^i|+17m't_qw}m}.
\end{equation}

\subsection{Proofs of \texorpdfstring{\cref{am:thm:main}}{the theorem} and its corollaries}\label{am:sec:finish}

\begin{proof}[Proof of \cref{am:thm:main}]
By \eqref{am:eq:two-bounds} and \eqref{eq:pK}, $\Pr[\mathcal E]\ge\rho_i/8\ge p^K/2^9\ge n^{-1/50}$. On the other hand, consider the three terms of the upper bound in \eqref{am:eq:two-bounds}. We have $2^{11}e\ell/g=2^{11}e\ell^{1-\kappa}$, and $\ell^\ell=n^{1/(2\kappa)+o(1)}$ by \cref{am:lem:geometry}(a), so the first term is $n^{-(\kappa-1)/(8\kappa)+o(1)}\le n^{-3/32+o(1)}$. The last term is $n^{-1/20+o(1)}$, since $|\Psi^i|\le n^{1/4}$, $m'=n^{9/10}$, $m=n$ and $t_qw=O(\log^3n)$. So $\Pr[\mathcal E]<n^{-1/50}$, a contradiction. Hence $t_q>c\ell^2$. Fixing the coins cost a factor $4$ in $t_q$, so the expected final-query time of the given data structure is $\Omega(\ell^2)$.
\end{proof}

\begin{proof}[Proofs of \cref{am:cor:max,am:cor:polylog}]
Let $\kappa=4$. If $t_u>b=\ell^{\kappa-2}$, then the maximum exceeds $b$; otherwise \cref{am:thm:main} gives $t_q=\Omega(b)$. By \cref{am:lem:geometry}(a), $b=\ell^2=\Theta((\log N/\log\log N)^2)$. For the upper bound, store every query set explicitly and keep a membership bit for every element of $[N]$; an insertion sets one bit, and a query reads the $b$ elements of its set and their bits. For \cref{am:cor:polylog}, $\log N=\Theta(\ell\log\ell)$, so $(\log N)^a\le\ell^{\kappa-2}$ for a fixed $a$ and a fixed integer $\kappa>a+3$, and \cref{am:thm:main} applies.
\end{proof}

\section{\texorpdfstring{Five tight applications}{B: Five tight applications}}\label{app:applications}

This appendix proves the five matching results of \cref{tab:intro-tight}. \cref{app:thm} states them together. Each subsection gives one reduction from multiphase blocked LSD and one matching algorithm.

\paragraph{The model.}
Unless stated otherwise, the lower bounds are for data structures with error at most $\delta_0$ on every input, word size $w=\Theta(\log N)$, amortized update time $t_u$ and expected query time $t_q$. As in \cref{am:sec:statement}, amortized update time $t_u$ means that, for every fixed sequence of $u$ updates after the preprocessing, the updates probe at most $ut_u$ cells in expectation, with no additional allowance depending on the size of the input. The hard sequences have one query, at the end, and the number of updates before it is not announced. The upper bounds are deterministic and worst case, on a word RAM.

\paragraph{The source.}
The reductions start from the hard distribution of \cref{am:thm:main}, with $\kappa=4$ unless stated otherwise. In this appendix, $M$ denotes its number of query sets, which is also the size of its universe $[M]$, and $n$ denotes its number of times; so $M=\Theta(n^2)$. We number all the query sets, of all the groups, as $S_1,\dots,S_M$, and write $\vS$ for this family. Every query set has $b:=\ell^2=\Theta((\log M/\log\log M)^2)$ elements, the inserted elements are distinct, and the final query arrives after $T$ insertions, where $T$ is uniform in $\mathcal T=\{n/2,\dots,n\}$.

The \emph{arboricity} of a graph is the least number of forests that cover its edges. Orienting each tree of $\alpha$ covering forests toward a root gives every vertex at most $\alpha$ out-neighbors. Let $G_{\vS}$ be the bipartite graph with a vertex $u_q$ for every $q\in[M]$, a vertex $v_x$ for every $x\in[M]$, and the edges $\{u_q,v_x\}$ for $x\in S_q$. It has $2M$ vertices and $Mb$ edges. For each block, the edges from every $u_q$ to its element in the block form a forest, so the arboricity of $G_{\vS}$ is at most $b$; and it is at least $Mb/(2M-1)>b/2$, by the number of edges.

\paragraph{Two kinds of reductions.}
For active neighbors and wildcard matching, an insertion is one update and the final query is one query, so a data structure for the target problem is a data structure for multiphase blocked LSD with the same amortized insertion time and the same query time. In the other three reductions, the query of the target problem has no argument. So the final query $q$ first performs one update, which selects the set $S_q$, and then asks the query. With worst-case update time, this update costs at most $t_u$. With amortized update time, a single update may be expensive, and the following lemma bounds its expected cost.

\begin{lemma}[Selecting the queried set by an update]\label{lem:amortized-selector}
Consider a reduction in which every insertion is one update of the target problem, and the final query $q$ is one update, the \emph{selector} of $q$, followed by one query. Suppose that one further update, the \emph{undo}, removes the selector again, and that all these updates keep the instance in the class of the target problem. Then a data structure for the target problem with amortized update time $t_u$ and expected query time $t_q$ gives a data structure for multiphase blocked LSD with the same error, amortized insertion time at most $3t_u$ under the legal-update convention stated in the proof (and at most $3t_u+O(1)$ in general), and expected final-query time at most $6t_u+t_q$ on the hard distribution of \cref{am:thm:main}. In particular, for $\kappa=4$, the target data structure has $t_u+t_q=\Omega(b)$.
\end{lemma}
\begin{proof}
\emph{The data structure.} For every $t\in\mathcal T$, let $r_t$ be a uniformly random index of a query set in the group of the endpoint $t$, independently; for $t\notin\mathcal T$, let $r_t$ be a fixed index. Insertion $t$ performs three updates of the target data structure: for $t>1$, the selector of $r_{t-1}$ and its undo, and then the update of insertion $t$; it draws $r_{t-1}$ itself. On the hard input, insertion $t$ carries the label $(t,x_t)$, so it supplies $t$, which the data structure uses to choose the dummy selector of $r_{t-1}$. The final query $q$ performs the selector of $q$ and then the query. After a selector and its undo, the instance is again the one that encodes the inserted elements, so the answer of the final query is correct whenever the target data structure answers correctly. The indices $r_t$ are independent of the coins of the target data structure, so the error is at most $\delta_0$ for every fixed input.

\emph{The insertion time.} We use the convention that every source insertion maps to a legal update of the target problem, as on the hard distribution, whose inserted elements are distinct. Then the first $u$ insertions perform at most $3u$ updates, which probe at most $3ut_u$ cells in expectation. If source insertions may repeat while a target insertion requires the inserted item to be absent, the data structure also keeps a membership bit for every element and suppresses repeated insertions; this adds $O(1)$ probes per insertion, and the bound becomes $3t_u+O(1)$.

\emph{The final-query time.} Consider the sequence of $3n$ updates that consists, for $t=1,\dots,n$, of the update of insertion $t$, the selector of $r_t$, and its undo. It does not depend on the endpoint $T$. Let $A_t$ be the number of cells that the selector of $r_t$ probes in this sequence. The $3n$ updates probe at most $3nt_u$ cells in expectation, and $\abs{\mathcal T}\ge n/2$, so
\[
 \E\left[A_T\right]\;=\;\frac1{\abs{\mathcal T}}\sum_{t\in\mathcal T}\E\left[A_t\right]\;\le\;\frac2n\cdot3nt_u\;=\;6t_u,
\]
where the expectations are over the input, the indices $r_t$ and the coins. Now consider the final query. After insertion $T$, our data structure has performed exactly the updates of this sequence that come before the selector of $r_T$. Conditional on $T$ and on the history before the selector, that is, on the input other than $q$, the indices $r_t$ with $t<T$ and the coins used so far, the actual index $q$ and the unused dummy $r_T$ have the same distribution: both are uniform in the group of $T$. The number of cells that the selector probes is determined by this history, the selected index and the further coins of the target data structure, which are independent of both indices. So the selector of $q$ probes as many cells in expectation as the selector of $r_T$, that is, at most $6t_u$. The query then probes at most $t_q$ cells in expectation.

\emph{The lower bound.} Let $\kappa=4$. If $3t_u+O(1)>b$, there is nothing to prove. Otherwise \cref{am:thm:main} gives $6t_u+t_q=\Omega(b)$.
\end{proof}

\paragraph{The five results.}
Each problem has a parameter $k$: the arboricity for active neighbors and independent-set testing, the out-degree bound for directed $3$-cycles, the degree bound on the side opposite the root for rooted $4$-cycles, and the number of nonwildcards per text window for wildcard matching.

\begin{theorem}[Five tight applications]\label{app:thm}
For each of the five problems of \cref{tab:intro-tight}, the following hold for infinitely many $N$, with $k=\Theta((\log N/\log\log N)^2)$.
\begin{enumerate}[leftmargin=0pt, itemindent=*, label=(\alph*)]
  \item Every data structure for the instances of size $N$ with parameter $k$ has $t_u+t_q=\Omega(k)$.
  \item For active neighbors and wildcard matching, and every fixed $a\ge0$: every such data structure with $t_u\le(\log N)^a$ has $t_q=\Omega_a(k)$, where the constant in $k$ may depend on $a$.
  \item For the other three problems, with worst-case update time, the bound of (a) holds for sequences of insertions only.
  \item A deterministic data structure has the update and query times of \cref{tab:intro-tight} on the whole class with parameter $k$, for every $k\ge1$, with the space stated in its subsection.
\end{enumerate}
\end{theorem}
\begin{proof}
Each subsection below gives a reduction that encodes the hard distribution of \cref{am:thm:main} as an instance of size $N$ with $M\le N\le M^{O(1)}$, so that $\log N=\Theta(\log M)$, and with parameter $k=\Theta(b)$; so $k=\Theta((\log N/\log\log N)^2)$. For (c), the same holds with the number $n$ of query sets of \cref{sec:dist} in place of $M$.
\begin{itemize}[leftmargin=0pt, itemindent=*]
  \item \emph{(a) and (b) for active neighbors and wildcard matching.} The reduction maps insertions to updates and the final query to a query, so \cref{am:cor:max} gives (a). For (b), use the hard distribution of \cref{am:thm:main} with a fixed integer $\kappa>a+3$. Since $\log N=\Theta_\kappa(\ell\log\ell)$, we have $(\log N)^a\le\ell^{\kappa-2}$, so \cref{am:thm:main} gives $t_q=\Omega(b)$.
  \item \emph{(a) for the other three problems.} The reduction has a selector and an undo, so \cref{lem:amortized-selector} gives $t_u+t_q=\Omega(b)$.
  \item \emph{(c).} Build the same instance from the $n$ query sets of the hard distribution of \cref{sec:dist}, with $g=\ell^5$, and without the undo. The final query performs its selector and then the query, which costs at most $t_u+t_q$, so \cref{thm:main-result} applies.
  \item \emph{(d).} Each subsection gives the algorithm.\qedhere
\end{itemize}
\end{proof}

\subsection{Active-neighbor queries}\label{sec:app-active}

The data structure maintains a set of active vertices of a fixed simple undirected graph under activations, and a query asks whether a given vertex has an active neighbor. Equivalently, for the adjacency matrix $A$ of the graph and the indicator vector $x$ of the active vertices, a query asks for an entry of $Ax$ over the Boolean semiring. Here $k$ is the arboricity $\alpha$.

\paragraph{Reduction.}
Phase~I builds $G_{\vS}$, insertion of $x$ activates $v_x$, and the final query asks whether $u_q$ has an active neighbor, which holds exactly when $S_q\cap X\ne\emptyset$. The graph has $N=2M$ vertices and arboricity $\Theta(b)$.

\paragraph{Upper bound.}
Orient the edges so that every vertex has at most $\alpha$ out-neighbors. For every vertex $u$, keep the number $c(u)$ of active vertices $v$ with an edge oriented from $v$ to $u$. Activating or deactivating $v$ updates $c(u)$ for the at most $\alpha$ out-neighbors $u$ of $v$, and a query $u$ adds to $c(u)$ the number of active out-neighbors of $u$. So $t_u,t_q=O(\alpha)$, also with deactivations and for counting active neighbors, and the space is $O(N+\abs E)$ words.

\paragraph{Related algorithms.}
The orientation-based matrix--vector algorithm is due to Kopelowitz, Krauthgamer, Porat and Solomon~\cite{esparza_orienting_2014} (\href{https://arxiv.org/pdf/1312.1382\#page=16}{Theorem~A.3 of the full version}), who maintain the coordinates of $Ax$ with worst-case bounds under changes to both the matrix and the vector. Chekuri et al.~\cite[Section~8.3 of the full version]{woodruff_adaptive_2024} also maintain entries of a matrix-vector product with an orientation of a changing graph, in which the matrix and the vector can both change and the orientation adapts to the current arboricity. Our lower bound holds already for a fixed bipartite graph with activations on one side.

\subsection{Dynamic independent-set testing}\label{sec:app-independence}

Fix a simple undirected graph $G=(V,E)$ on $N$ vertices. The data structure maintains a subset $A\subseteq V$ under insertions and deletions of single vertices, and a query, without argument, asks whether $A$ is independent. Here $k$ is the arboricity $\alpha$.

\paragraph{Reduction.}
Use $G_{\vS}$, with $N=2M$, and start with $A=\emptyset$. Insertion of $x$ inserts $v_x$ into $A$. The selector of $q$ inserts $u_q$, and its undo deletes $u_q$. With the selector present, $A$ is independent exactly when $S_q\cap X=\emptyset$. In the insertions-only version, built from the $n$ query sets of \cref{sec:dist} with $g=\ell^5$ and $b=\ell^2$, the graph has $(b+1)n$ vertices, and its arboricity is $\Theta(b)$. The blockwise forest decomposition gives the upper bound $b$: for each block, the edges from every $u_q$ to its element in the block form a forest. For the lower bound, retain the $n$ query vertices and their neighbors in the epochs $i<\ell$. By \cref{clm:params}(c), these neighbors lie in $\bigcup_{i<\ell}\Omega_i$, which has at most $\ell^2\cdot2s_\ell/g^2\le2bn/g^2$ elements, so the retained subgraph has $n\ell(\ell-1)$ edges on at most $n+2bn/g^2\le2n$ vertices. So its density, and hence the arboricity of the graph, is at least $\ell(\ell-1)/2=\Omega(b)$.

\paragraph{Upper bound.}
Fix an orientation with out-degree at most $\alpha$. Store the membership bit $a(v)$ of every vertex, the number $c(v)$ of its in-neighbors in $A$, and the number $C$ of edges with both endpoints in $A$. Before changing the membership of $v$, compute its number of neighbors in $A$ as $c(v)+\sum_{v\to u}a(u)$, and add it to $C$ or subtract it from $C$; then update $a(v)$ and the counters $c(u)$ of the out-neighbors $u$ of $v$. Updates take $O(\alpha)$ time, a query tests whether $C=0$, and the space is $O(N+\abs E)$ words.

\paragraph{Related algorithms.}
This upper bound is explicit in Eppstein~\cite{eppstein_all_2009}, in the paragraph after Corollary~1 of the author version, which also gives $O(\sqrt{|E|})$ updates for arbitrary fixed graphs. Our contribution is the matching lower bound.

\subsection{Directed 3-cycles at bounded out-degree}\label{sec:app-directed-cycles}

The data structure maintains a loopless simple directed graph on $N$ vertices under insertions and deletions of arcs that keep every out-degree at most $\Delta$; in-degrees are unrestricted. A query asks whether the graph has a directed $3$-cycle, or how many it has. Here $k=\Delta$.

\paragraph{Reduction.}
Phase~I creates $u_q$ for $q\in[M]$, $v_x$ for $x\in[M]$, a vertex $t$, the arcs $u_q\to v_x$ for $x\in S_q$, and $M(b-1)$ isolated vertices, so $N=(b+1)M+1$. Insertion of $x$ inserts $v_x\to t$. The selector of $q$ inserts $t\to u_q$, and its undo deletes it. With the selector present, the directed $3$-cycles are exactly $t\to u_q\to v_x\to t$ for $x\in S_q\cap X$. The out-degrees are at most $b$, and there are at most $N$ arcs throughout. In the insertions-only version, without the isolated vertices, $N=(b+1)n+1$.

\paragraph{Upper bound.}
Maintain the number $C$ of directed $3$-cycles. The cycles through an arc $u\to v$ are counted by $c(u,v):=\abs{\{z\in N^+(v):u\in N^+(z)\}}$, which a scan of $N^+(v)$ computes. Before inserting or deleting $u\to v$, add $c(u,v)$ to $C$ or subtract it from $C$, and then update $N^+(u)$. A query reads $C$. With an adjacency matrix and out-neighbor lists, updates take $O(\Delta)$ time for every $\Delta\ge1$, with $O(N^2)$ words. For $\Delta=w^{O(1)}$, storing each out-neighborhood in the deterministic dynamic integer-set structure of \Patrascu{} and Thorup~\cite{patrascu_dynamic_2014}, which supports membership, insertion and deletion in constant time for $w^{O(1)}$ keys, gives the same times with $O(N+\abs E)$ words.

\paragraph{Related algorithms.}
For general directed graphs, Eppstein, Goodrich, Strash and Trott~\cite{eppstein_extended_2012} maintain the counts of all induced directed three-vertex subgraphs in $O(h)$ amortized update time with hash tables, where $h$ is the $h$-index. Van den Brand et al.~\cite[Section~5.1 of the full version]{woodruff_dynamic_2024} study directed triangle detection with predicted vertex updates, a different update model.

\subsection{Rooted four-cycles in bipartite graphs}\label{sec:app-rooted-four-cycles}

Fix a bipartition $V=L\mathbin{\dot\cup}R$ of $N$ vertices and a root $t\in R$. The data structure maintains a bipartite graph $G=(L,R,E)$ under insertions and deletions of edges that keep every degree in $L$ at most $\Delta$; degrees in $R$ are unrestricted. A query, without argument, asks whether there is a $4$-cycle through $t$, or how many there are. Here $k=\Delta$.

\paragraph{Reduction.}
Phase~I creates the left vertices $u_q$ for $q\in[M]$ and $a_x$ for $x\in[M]$, the right vertices $v_x$ for $x\in[M]$ and $t$, and the edges $\{u_q,v_x\}$ for $x\in S_q$ and $\{a_x,v_x\}$ for $x\in[M]$. Insertion of $x$ inserts $\{a_x,t\}$. The selector of $q$ inserts $\{u_q,t\}$, and its undo deletes it. With the selector present, the $4$-cycles through $t$ are exactly $t,u_q,v_x,a_x,t$ for $x\in S_q\cap X$. The left degrees are at most $b+1$, $N=3M+1$, and all updates are incident to $t$. In the insertions-only version, $N=(2b+1)n+1$.

\paragraph{Upper bound.}
A $4$-cycle through $t$ consists of a vertex $x\in R\setminus\{t\}$ and two common neighbors of $x$ and $t$. So keep $D(x):=\abs{N(x)\cap N(t)}$ for every $x\in R\setminus\{t\}$, the number $B$ of $x$ with $D(x)\ge2$, and the number $C:=\sum_x\binom{D(x)}2$ of $4$-cycles through $t$; a change of one $D(x)$ by one changes $B$ and $C$ in constant time. Also keep, for every $u\in L$, its neighbor list and the bit $\mathbf1[\{u,t\}\in E]$. An update of $\{u,v\}$ with $v\ne t$ changes $D(v)$ by one if $u$ is adjacent to $t$. An update of $\{u,t\}$ changes $D(x)$ by one for each of the at most $\Delta$ other neighbors $x$ of $u$. So updates take $O(\Delta)$ time, a query reads $B$ or $C$, and with the neighbor lists stored in one array, the space is $O(N+\abs E)$ words.

\paragraph{Related algorithms.}
For general graphs, Hanauer, Henzinger and Hua~\cite[Theorem~20(iii)]{hanauer_fully_2022} maintain the number of $4$-cycles through a fixed vertex in deterministic $O(|E|^{2/3})$ amortized update time, with $O(1)$ query time and $O(N^2)$ space. Henzinger, Lincoln and Saha~\cite{naor_complexity_2022} give an algorithm for uniformly random edge flips, a different update model.

\subsection{Dynamic wildcard matching with sparse text windows}\label{sec:app-wildcards}

The data structure maintains a pattern $P$ of length $m$ and a text $T$ of length $n_T\ge m$, both over $\{0,1,?\}$, under substitutions of single characters; in this subsection, $m$ denotes the pattern length. Two characters are compatible if they are equal or one of them is the wildcard $?$. A query specifies an alignment $i\in[n_T-m+1]$ and asks whether $P[j]$ is compatible with $T[i+j-1]$ for every $j\in[m]$. Let $N:=m+n_T$. Every length-$m$ window of $T$ contains at most $f$ nonwildcards, and $k=f$.

\paragraph{Reduction.}
Let $m:=M$. The text is $C_1\cdots C_M$, where the block $C_q$ has length $M$, $C_q[x]=0$ for $x\in S_q$, and $C_q[x]=?$ otherwise; it does not change. The pattern starts as $0^M$, insertion of $x$ substitutes $P[x]\gets1$, and the final query $q$ asks for the alignment $(q-1)M+1$. The pattern matches there exactly when $P[x]=0$ for all $x\in S_q$, that is, when $S_q\cap X=\emptyset$. Every window meets at most two blocks, so $f:=2b$, and $N=M^2+M$.

\paragraph{Upper bound.}
Partition the text into consecutive blocks of $m$ positions, the last possibly shorter; by the promise, each contains at most $f$ nonwildcards. For each block, keep an unsorted array of its nonwildcard positions, with backpointers. A substitution changes one character and, in the text, appends or removes one array entry, in $O(1)$ time. A query window meets at most two blocks; scan their arrays and test each nonwildcard in the window against the pattern, in $O(f+1)$ time. The space is $O(N)$ words.

\paragraph{Related algorithms.}
For unrestricted wildcard density, Clifford, Gr{\o}nlund, Larsen and Starikovskaya~\cite[Theorem~3 and Lemma~5 of the conference version]{clifford_upper_2018} obtain deterministic $O(\sqrt{m\log m})$ worst-case update and query time, with $O(m)$ space, for texts of length at most $2m$, with substitutions in both strings and the same query. Cole and Hariharan~\cite{cole_verifying_2002} study offline sparse and wildcard matching. Naeini et al.~\cite{naeini_dynamic_2026} update both strings and ask whether the pattern occurs anywhere in the text; their bounds depend on the number of wildcards, or on the number of nonwildcards of the pattern.

\end{appendices}

\end{document}